\documentclass[aps,prd,reprint,superscriptaddress,nofootinbib,floatfix]{revtex4-2}
\pdfoutput=1
\usepackage{amsmath,amssymb}
\usepackage{graphicx}
\usepackage[T1]{fontenc}
\usepackage{xcolor}
\usepackage[colorlinks=true,allcolors=blue]{hyperref}
\usepackage{orcidlink}
\usepackage{journal_macros}

\graphicspath{{figures/}}

\newcommand{\ngal}{n_{\rm g}}
\newcommand{\hMpc}{\,h\,{\rm Mpc}^{-1}}
\newcommand{\Gpch}{\,{\rm Gpc}/h}
\newcommand{\Gpcvol}{\,({\rm Gpc}/h)^3}
\newcommand{\kmax}{k_{\rm max}}
\newcommand{\sab}{\sigma_{\rm ab}}

\definecolor{revorange}{RGB}{204,85,0}

\makeatletter
\newcommand{\num}[1]{\expandafter\ifx\csname num@#1\endcsname\relax
    \GenericError{}{numbers.tex: undefined key `#1'}{}{}\else{\csname num@#1\endcsname}\fi}
\makeatother
\expandafter\def\csname num@emu:R:hidden\endcsname{5}
\expandafter\def\csname num@emu:R:width\endcsname{300}
\expandafter\def\csname num@emu:l0:hidden\endcsname{5}
\expandafter\def\csname num@emu:l0:width\endcsname{300}
\expandafter\def\csname num@emu:l2:hidden\endcsname{7}
\expandafter\def\csname num@emu:l2:width\endcsname{300}
\expandafter\def\csname num@emu:l4:hidden\endcsname{5}
\expandafter\def\csname num@emu:l4:width\endcsname{1000}
\expandafter\def\csname num@emu:l6:hidden\endcsname{5}
\expandafter\def\csname num@emu:l6:width\endcsname{1000}
\expandafter\def\csname num@emu:hidden:min\endcsname{5}
\expandafter\def\csname num@emu:hidden:max\endcsname{7}
\expandafter\def\csname num@emu:width:min\endcsname{300}
\expandafter\def\csname num@emu:width:max\endcsname{1000}
\expandafter\def\csname num@cconv:c2\endcsname{1.83}
\expandafter\def\csname num@cconv:c10\endcsname{2.77}
\expandafter\def\csname num@conc:catmed:min\endcsname{2.11}
\expandafter\def\csname num@conc:catmed:max\endcsname{2.21}
\expandafter\def\csname num@sim:mp\endcsname{2.6}
\expandafter\def\csname num@emu:train:n\endcsname{12400}
\expandafter\def\csname num@emu:train:both\endcsname{10000}
\expandafter\def\csname num@emu:train:one\endcsname{2000}
\expandafter\def\csname num@emu:train:none\endcsname{400}
\expandafter\def\csname num@emu:train:mmin\endcsname{12.0}
\expandafter\def\csname num@emu:train:mmax\endcsname{14.9}
\expandafter\def\csname num@emu:train:cmin\endcsname{1.2}
\expandafter\def\csname num@emu:train:cmax\endcsname{4.2}
\expandafter\def\csname num@emu:demo:top25\endcsname{0.92}
\expandafter\def\csname num@emu:demo:bot25\endcsname{1.20}
\expandafter\def\csname num@emu:oos:n\endcsname{1000}
\expandafter\def\csname num@emu:oos:ref:n\endcsname{100}
\expandafter\def\csname num@emu:oos:med:l0\endcsname{0.102}
\expandafter\def\csname num@emu:oos:med:l2\endcsname{0.085}
\expandafter\def\csname num@emu:ver:l0:low\endcsname{0.8}
\expandafter\def\csname num@emu:ver:l0:mid\endcsname{0.24}
\expandafter\def\csname num@emu:ver:net\endcsname{0.07}
\expandafter\def\csname num@emu:ver:shift:max\endcsname{1.4}
\expandafter\def\csname num@emu:ver:shift:sab\endcsname{0.9}
\expandafter\def\csname num@emu:seed:n\endcsname{52}
\expandafter\def\csname num@emu:seed:npass\endcsname{46}
\expandafter\def\csname num@emu:seed:nfail\endcsname{6}
\expandafter\def\csname num@emu:seed:hod:min\endcsname{1.6}
\expandafter\def\csname num@emu:seed:hod:max\endcsname{2.6}
\expandafter\def\csname num@emu:seed:sab\endcsname{1.4}
\expandafter\def\csname num@emu:seed:sabmed\endcsname{0.096}
\expandafter\def\csname num@emu:seed:extra\endcsname{1800}
\expandafter\def\csname num@emu:seed:mcmc:nrun\endcsname{4}
\expandafter\def\csname num@emu:seed:mcmc:n\endcsname{3}
\expandafter\def\csname num@emu:fail:n\endcsname{8}
\expandafter\def\csname num@emu:fail:nthr\endcsname{9}
\expandafter\def\csname num@emu:fail:lo\endcsname{14}
\expandafter\def\csname num@emu:fail:hi\endcsname{28}
\expandafter\def\csname num@emu:fail:all\endcsname{1.3}
\expandafter\def\csname num@emu:fail:pull\endcsname{0.02}
\expandafter\def\csname num@emu:fail:shift\endcsname{0.02}
\expandafter\def\csname num@emu:fail:pull73\endcsname{0.3}
\expandafter\def\csname num@emu:fail:shift73\endcsname{0.19}
\expandafter\def\csname num@emu:few:logm\endcsname{13.8}
\expandafter\def\csname num@emu:l6:lowk\endcsname{3}
\expandafter\def\csname num@emu:l6:shift:k05\endcsname{0.1}
\expandafter\def\csname num@emu:l6:shift:k101\endcsname{1.3}
\expandafter\def\csname num@main:sab:med\endcsname{0.1030}
\expandafter\def\csname num@main:sab:lo\endcsname{-0.0044}
\expandafter\def\csname num@main:sab:hi\endcsname{+0.0047}
\expandafter\def\csname num@main:sab:ftruth\endcsname{+0.7}
\expandafter\def\csname num@main:hodmax\endcsname{0.7}
\expandafter\def\csname num@scale:k101:sab:med\endcsname{0.1220}
\expandafter\def\csname num@scale:k101:sab:ftruth\endcsname{+8.2}
\expandafter\def\csname num@scale:k101:hodmax\endcsname{12.8}
\expandafter\def\csname num@scale:te:sab:med\endcsname{0.1328}
\expandafter\def\csname num@scale:te:sab:ftruth\endcsname{+3.0}
\expandafter\def\csname num@scale:te:hodmax\endcsname{4.7}
\expandafter\def\csname num@main:chi2\endcsname{44.0}
\expandafter\def\csname num@rea:n1:sab:med\endcsname{0.0961}
\expandafter\def\csname num@rea:n1:sab:lo\endcsname{-0.0009}
\expandafter\def\csname num@rea:n1:sab:hi\endcsname{+0.0010}
\expandafter\def\csname num@rea:n1:sab:ftruth\endcsname{-3.9}
\expandafter\def\csname num@rea:n1:hodmax\endcsname{3.4}
\expandafter\def\csname num@rea:n2:sab:med\endcsname{0.0990}
\expandafter\def\csname num@rea:n2:sab:lo\endcsname{-0.0009}
\expandafter\def\csname num@rea:n2:sab:hi\endcsname{+0.0009}
\expandafter\def\csname num@rea:n2:sab:ftruth\endcsname{-1.0}
\expandafter\def\csname num@rea:n2:hodmax\endcsname{7.6}
\expandafter\def\csname num@rea:d0:sab:med\endcsname{0.1080}
\expandafter\def\csname num@rea:d0:sab:lo\endcsname{-0.0068}
\expandafter\def\csname num@rea:d0:sab:hi\endcsname{+0.0074}
\expandafter\def\csname num@rea:d0:sab:ftruth\endcsname{+1.2}
\expandafter\def\csname num@rea:d0:hodmax\endcsname{1.2}
\expandafter\def\csname num@rea:d0:dsig:med\endcsname{0.10}
\expandafter\def\csname num@rea:d0:dsig:err\endcsname{0.10}
\expandafter\def\csname num@rea:d1:sab:med\endcsname{0.1013}
\expandafter\def\csname num@rea:d1:sab:lo\endcsname{-0.0057}
\expandafter\def\csname num@rea:d1:sab:hi\endcsname{+0.0071}
\expandafter\def\csname num@rea:d1:sab:ftruth\endcsname{+0.2}
\expandafter\def\csname num@rea:d1:hodmax\endcsname{1.3}
\expandafter\def\csname num@rea:d1:dsig:med\endcsname{0.26}
\expandafter\def\csname num@rea:d1:dsig:err\endcsname{0.10}
\expandafter\def\csname num@rea:d2:sab:med\endcsname{0.1009}
\expandafter\def\csname num@rea:d2:sab:lo\endcsname{-0.0049}
\expandafter\def\csname num@rea:d2:sab:hi\endcsname{+0.0075}
\expandafter\def\csname num@rea:d2:sab:ftruth\endcsname{+0.2}
\expandafter\def\csname num@rea:d2:hodmax\endcsname{1.8}
\expandafter\def\csname num@rea:d2:dsig:med\endcsname{0.39}
\expandafter\def\csname num@rea:d2:dsig:err\endcsname{0.09}
\expandafter\def\csname num@rea:dsig:sab:max\endcsname{1.2}
\expandafter\def\csname num@rea:vn1:eps:fzero\endcsname{6.6}
\expandafter\def\csname num@rea:vn1:hodmax\endcsname{4.5}
\expandafter\def\csname num@rea:vd0:eps:fzero\endcsname{1.5}
\expandafter\def\csname num@rea:vd0:hodmax\endcsname{1.6}
\expandafter\def\csname num@rea:vd0:dsig:med\endcsname{0.00}
\expandafter\def\csname num@rea:vd0:dsig:err\endcsname{0.07}
\expandafter\def\csname num@rea:vd1:eps:fzero\endcsname{1.8}
\expandafter\def\csname num@rea:vd1:hodmax\endcsname{1.7}
\expandafter\def\csname num@rea:vd1:dsig:med\endcsname{0.14}
\expandafter\def\csname num@rea:vd1:dsig:err\endcsname{0.08}
\expandafter\def\csname num@rea:vd2:eps:fzero\endcsname{1.6}
\expandafter\def\csname num@rea:vd2:hodmax\endcsname{1.9}
\expandafter\def\csname num@rea:vd2:dsig:med\endcsname{0.23}
\expandafter\def\csname num@rea:vd2:dsig:err\endcsname{0.07}
\expandafter\def\csname num@assume:pool:sab:ftruth\endcsname{+1.7}
\expandafter\def\csname num@assume:step:hodmax\endcsname{1.1}
\expandafter\def\csname num@assume:step:eps:med\endcsname{6.6}
\expandafter\def\csname num@assume:hearin:hodmax\endcsname{1.0}
\expandafter\def\csname num@assume:hearin:eps:med\endcsname{4.4}
\expandafter\def\csname num@post:corr:logMmin\endcsname{-0.73}
\expandafter\def\csname num@post:corr:sigma_sq\endcsname{-0.86}
\expandafter\def\csname num@post:corr:logM1\endcsname{+0.92}
\expandafter\def\csname num@post:corr:alpha\endcsname{+0.94}
\expandafter\def\csname num@post:corr:kappa\endcsname{-0.95}
\expandafter\def\csname num@nogo:ng:eps:med\endcsname{5.2}
\expandafter\def\csname num@nogo:ng:eps:lo\endcsname{-2.7}
\expandafter\def\csname num@nogo:ng:eps:hi\endcsname{+2.1}
\expandafter\def\csname num@nogo:ng:eps:fzero\endcsname{1.9}
\expandafter\def\csname num@hodbias:ap:lmin\endcsname{-10.1}
\expandafter\def\csname num@hodbias:ap:sig2\endcsname{-26.9}
\expandafter\def\csname num@hodbias:ap:aperp\endcsname{-0.6}
\expandafter\def\csname num@hodbias:ap:apara\endcsname{-0.1}
\expandafter\def\csname num@hodbias:win:chi2\endcsname{2019}
\expandafter\def\csname num@nogo:ng:chi2\endcsname{35.9}
\expandafter\def\csname num@nogo:p:eps:med\endcsname{8.4}
\expandafter\def\csname num@nogo:p:eps:lo\endcsname{-3.8}
\expandafter\def\csname num@nogo:p:eps:hi\endcsname{+14.1}
\expandafter\def\csname num@nogo:p:ntau\endcsname{31}
\expandafter\def\csname num@nogo:ng:ntau\endcsname{101}
\expandafter\def\csname num@mass:req:dex\endcsname{0.0035}
\expandafter\def\csname num@mass:req:pct\endcsname{0.8}
\expandafter\def\csname num@mass:ng:d\endcsname{+0.049}
\expandafter\def\csname num@mass:ap:d\endcsname{+0.090}
\expandafter\def\csname num@lit:des:sys\endcsname{4.3}
\expandafter\def\csname num@lit:des:ratio\endcsname{5}
\expandafter\def\csname num@lit:gg:lo\endcsname{5}
\expandafter\def\csname num@lit:gg:hi\endcsname{10}
\expandafter\def\csname num@lit:gg:ratio:lo\endcsname{9}
\expandafter\def\csname num@lit:gg:ratio:hi\endcsname{18}
\expandafter\def\csname num@al:n0:perp\endcsname{-0.26}
\expandafter\def\csname num@al:n0:perp:err\endcsname{0.41}
\expandafter\def\csname num@al:n0:perp:ft\endcsname{-0.6}
\expandafter\def\csname num@al:n0:para\endcsname{-0.11}
\expandafter\def\csname num@al:n0:para:err\endcsname{0.89}
\expandafter\def\csname num@al:n0:para:ft\endcsname{-0.1}
\expandafter\def\csname num@al:n0:hodmax\endcsname{27}
\expandafter\def\csname num@al:n1:perp\endcsname{-0.20}
\expandafter\def\csname num@al:n1:perp:err\endcsname{0.58}
\expandafter\def\csname num@al:n1:perp:ft\endcsname{-0.3}
\expandafter\def\csname num@al:n1:para\endcsname{-0.82}
\expandafter\def\csname num@al:n1:para:err\endcsname{1.03}
\expandafter\def\csname num@al:n1:para:ft\endcsname{-0.8}
\expandafter\def\csname num@al:n1:hodmax\endcsname{24}
\expandafter\def\csname num@al:n2:perp\endcsname{-0.83}
\expandafter\def\csname num@al:n2:perp:err\endcsname{0.53}
\expandafter\def\csname num@al:n2:perp:ft\endcsname{-1.6}
\expandafter\def\csname num@al:n2:para\endcsname{-1.07}
\expandafter\def\csname num@al:n2:para:err\endcsname{0.92}
\expandafter\def\csname num@al:n2:para:ft\endcsname{-1.2}
\expandafter\def\csname num@al:n2:hodmax\endcsname{23}
\expandafter\def\csname num@al:d0:perp\endcsname{-0.51}
\expandafter\def\csname num@al:d0:perp:err\endcsname{0.49}
\expandafter\def\csname num@al:d0:perp:ft\endcsname{-1.0}
\expandafter\def\csname num@al:d0:para\endcsname{-0.66}
\expandafter\def\csname num@al:d0:para:err\endcsname{1.02}
\expandafter\def\csname num@al:d0:para:ft\endcsname{-0.6}
\expandafter\def\csname num@al:d0:hodmax\endcsname{12}
\expandafter\def\csname num@al:d1:perp\endcsname{-0.65}
\expandafter\def\csname num@al:d1:perp:err\endcsname{0.61}
\expandafter\def\csname num@al:d1:perp:ft\endcsname{-1.0}
\expandafter\def\csname num@al:d1:para\endcsname{-1.64}
\expandafter\def\csname num@al:d1:para:err\endcsname{1.14}
\expandafter\def\csname num@al:d1:para:ft\endcsname{-1.4}
\expandafter\def\csname num@al:d1:hodmax\endcsname{13}
\expandafter\def\csname num@al:d2:perp\endcsname{-1.04}
\expandafter\def\csname num@al:d2:perp:err\endcsname{0.57}
\expandafter\def\csname num@al:d2:perp:ft\endcsname{-1.8}
\expandafter\def\csname num@al:d2:para\endcsname{-1.41}
\expandafter\def\csname num@al:d2:para:err\endcsname{1.02}
\expandafter\def\csname num@al:d2:para:ft\endcsname{-1.4}
\expandafter\def\csname num@al:d2:hodmax\endcsname{12}
\expandafter\def\csname num@al:v0:perp\endcsname{-0.10}
\expandafter\def\csname num@al:v0:perp:err\endcsname{0.46}
\expandafter\def\csname num@al:v0:perp:ft\endcsname{-0.2}
\expandafter\def\csname num@al:v0:para\endcsname{-0.57}
\expandafter\def\csname num@al:v0:para:err\endcsname{0.84}
\expandafter\def\csname num@al:v0:para:ft\endcsname{-0.7}
\expandafter\def\csname num@al:v0:hodmax\endcsname{1.0}
\expandafter\def\csname num@al:v1:perp\endcsname{-0.44}
\expandafter\def\csname num@al:v1:perp:err\endcsname{0.39}
\expandafter\def\csname num@al:v1:perp:ft\endcsname{-1.2}
\expandafter\def\csname num@al:v1:para\endcsname{-1.26}
\expandafter\def\csname num@al:v1:para:err\endcsname{0.88}
\expandafter\def\csname num@al:v1:para:ft\endcsname{-1.4}
\expandafter\def\csname num@al:v1:hodmax\endcsname{2.2}
\expandafter\def\csname num@al:v2:perp\endcsname{-0.96}
\expandafter\def\csname num@al:v2:perp:err\endcsname{0.39}
\expandafter\def\csname num@al:v2:perp:ft\endcsname{-2.6}
\expandafter\def\csname num@al:v2:para\endcsname{-1.16}
\expandafter\def\csname num@al:v2:para:err\endcsname{0.81}
\expandafter\def\csname num@al:v2:para:ft\endcsname{-1.4}
\expandafter\def\csname num@al:v2:hodmax\endcsname{1.9}
\expandafter\def\csname num@al:diff:perp\endcsname{+0.07}
\expandafter\def\csname num@al:diff:para\endcsname{+0.33}
\expandafter\def\csname num@al:diff:dsig:perp\endcsname{-0.37}
\expandafter\def\csname num@al:diff:dsig:para\endcsname{-0.61}
\expandafter\def\csname num@al:w0:perp\endcsname{-0.22}
\expandafter\def\csname num@al:w0:perp:err\endcsname{0.50}
\expandafter\def\csname num@al:w0:perp:ft\endcsname{-0.4}
\expandafter\def\csname num@al:w0:para\endcsname{-0.72}
\expandafter\def\csname num@al:w0:para:err\endcsname{1.02}
\expandafter\def\csname num@al:w0:para:ft\endcsname{-0.7}
\expandafter\def\csname num@al:w0:hodmax\endcsname{1.1}
\expandafter\def\csname num@al:w1:perp\endcsname{-0.31}
\expandafter\def\csname num@al:w1:perp:err\endcsname{0.61}
\expandafter\def\csname num@al:w1:perp:ft\endcsname{-0.5}
\expandafter\def\csname num@al:w1:para\endcsname{-0.91}
\expandafter\def\csname num@al:w1:para:err\endcsname{1.27}
\expandafter\def\csname num@al:w1:para:ft\endcsname{-0.7}
\expandafter\def\csname num@al:w1:hodmax\endcsname{1.3}
\expandafter\def\csname num@al:w2:perp\endcsname{-0.55}
\expandafter\def\csname num@al:w2:perp:err\endcsname{0.57}
\expandafter\def\csname num@al:w2:perp:ft\endcsname{-1.0}
\expandafter\def\csname num@al:w2:para\endcsname{-0.24}
\expandafter\def\csname num@al:w2:para:err\endcsname{1.14}
\expandafter\def\csname num@al:w2:para:ft\endcsname{-0.2}
\expandafter\def\csname num@al:w2:hodmax\endcsname{1.2}
\expandafter\def\csname num@al:f0:perp:err\endcsname{0.42}
\expandafter\def\csname num@al:f0:para:err\endcsname{0.88}
\expandafter\def\csname num@al:f0:eps:med\endcsname{5.8}
\expandafter\def\csname num@seed:rnn:p0:lo\endcsname{0.27}
\expandafter\def\csname num@seed:rnn:p0:hi\endcsname{0.66}
\expandafter\def\csname num@seed:rnn:lowk\endcsname{0.85}
\expandafter\def\csname num@assume:step:eps:lo\endcsname{-0.4}
\expandafter\def\csname num@assume:step:eps:hi\endcsname{+0.3}
\expandafter\def\csname num@assume:step:eps:fzero\endcsname{17}
\expandafter\def\csname num@assume:step:chi2\endcsname{44.2}
\expandafter\def\csname num@assume:hearin:eps:lo\endcsname{-0.4}
\expandafter\def\csname num@assume:hearin:eps:hi\endcsname{+0.3}
\expandafter\def\csname num@assume:hearin:eps:fzero\endcsname{12}
\expandafter\def\csname num@assume:hearin:chi2\endcsname{38.2}
\expandafter\def\csname num@dbeff:abr010\endcsname{0.92}
\expandafter\def\csname num@dbeff:abstep4\endcsname{0.97}
\expandafter\def\csname num@dbeff:hearin\endcsname{0.98}
\expandafter\def\csname num@dbeff:width:abr010\endcsname{5}
\expandafter\def\csname num@dbeff:width:abstep4\endcsname{6}
\expandafter\def\csname num@dbeff:width:hearin\endcsname{9}
\expandafter\def\csname num@scale:band:tot\endcsname{8.9}
\expandafter\def\csname num@scale:band:p0hi\endcsname{6.8}
\expandafter\def\csname num@valid:hod5:max\endcsname{1.1}
\expandafter\def\csname num@valid:hod5:chi2\endcsname{36.0}
\expandafter\def\csname num@valid:ab:hi\endcsname{9}
\expandafter\def\csname num@valid:ab:relhi\endcsname{2.6}
\expandafter\def\csname num@valid:base:v0\endcsname{2.1}
\expandafter\def\csname num@valid:base:v2\endcsname{0.6}
\expandafter\def\csname num@valid:base:a0\endcsname{3.0}
\expandafter\def\csname num@valid:base:a2\endcsname{1.3}
\expandafter\def\csname num@valid:abfx:min\endcsname{7}
\expandafter\def\csname num@valid:abfx:max\endcsname{13}
\expandafter\def\csname num@valid:reg:1h\endcsname{0.04}
\expandafter\def\csname num@valid:reg:2h:min\endcsname{0.30}
\expandafter\def\csname num@valid:reg:2h:max\endcsname{0.32}
\expandafter\def\csname num@mpair:k05:span\endcsname{66}
\expandafter\def\csname num@nogoF:k05:surv:none\endcsname{3}
\expandafter\def\csname num@nogoF:k05:surv:ng\endcsname{4}
\expandafter\def\csname num@nogoF:k05:surv:win\endcsname{17}
\expandafter\def\csname num@nogoF:winratio\endcsname{1.8}
\expandafter\def\csname num@mocks:ng\endcsname{4.26}
\expandafter\def\csname num@cov:fill:p2\endcsname{28}
\expandafter\def\csname num@cov:rnn:min\endcsname{0.83}
\expandafter\def\csname num@cov:rnn:max\endcsname{0.95}
\expandafter\def\csname num@cov:n1:vanilla:2\endcsname{0.50}
\expandafter\def\csname num@cov:n1:abr010:2\endcsname{0.55}
\expandafter\def\csname num@cov:under:abr010\endcsname{21}
\expandafter\def\csname num@cov:relwin:min\endcsname{4}
\expandafter\def\csname num@cov:relwin:max\endcsname{62}
\expandafter\def\csname num@cov:reltot:min\endcsname{4.7}
\expandafter\def\csname num@cov:reltot:max\endcsname{5.9}
\expandafter\def\csname num@cov:left:maxdev\endcsname{7}
\expandafter\def\csname num@cov:ratio:k0004\endcsname{0.34}
\expandafter\def\csname num@cov:winrea:max\endcsname{8.5}
\expandafter\def\csname num@main:sab:map\endcsname{0.1037}
\expandafter\def\csname num@nogo:ng:eps:map\endcsname{4.8}
\expandafter\def\csname num@nogo:ng:eps:plo\endcsname{1.3}
\expandafter\def\csname num@nogo:ng:eps:phi\endcsname{7.0}
\expandafter\def\csname num@assume:step:eps:map\endcsname{6.5}
\expandafter\def\csname num@assume:hearin:eps:map\endcsname{4.3}
\expandafter\def\csname num@main:sab:map3\endcsname{0.104}
\expandafter\def\csname num@abs:sab:med\endcsname{0.103}
\expandafter\def\csname num@abs:sab:err\endcsname{0.005}
\expandafter\def\csname num@nogo:p:eps:map\endcsname{15.9}
\expandafter\def\csname num@nogo:p:eps:plo\endcsname{3.7}
\expandafter\def\csname num@nogo:p:dchi0\endcsname{2.3}
\expandafter\def\csname num@rea:vel:s12:r1:lo\endcsname{0.9}
\expandafter\def\csname num@rea:vel:s12:r2:hi\endcsname{2.0}
\expandafter\def\csname num@vol:V\endcsname{1.155}
\expandafter\def\csname num@vol:ngrel\endcsname{1}
\expandafter\def\csname num@vol:sig\endcsname{2.6}
\expandafter\def\csname num@vol:zlo\endcsname{0.43}
\expandafter\def\csname num@vol:zhi\endcsname{0.55}
\expandafter\def\csname num@vol:area\endcsname{8300}
\expandafter\def\csname num@vol:n:sig2:fmap\endcsname{-9.0}
\expandafter\def\csname num@vol:n:al:fmap\endcsname{0.3}
\expandafter\def\csname num@vol:f:fmap:max\endcsname{1.5}
\expandafter\def\csname num@vol:dchi2:ab\endcsname{0.17}
\expandafter\def\csname num@vol:dchi2:dsig\endcsname{0.01}
\expandafter\def\csname num@vol:f:eps:map\endcsname{5.5}
\expandafter\def\csname num@vol:n:chi2map\endcsname{3.629}
\expandafter\def\csname num@vol:n:lmin:fmap\endcsname{-3.3}
\expandafter\def\csname num@vol:n:perp:fmap\endcsname{-0.3}
\expandafter\def\csname num@vol:n:para:fmap\endcsname{-0.2}
\expandafter\def\csname num@vol:n:perp:w\endcsname{2.9}
\expandafter\def\csname num@vol:n:para:w\endcsname{5.6}
\expandafter\def\csname num@vol:f:chi2map\endcsname{3.464}
\expandafter\def\csname num@vol:f:lmin:fmap\endcsname{-1.4}
\expandafter\def\csname num@vol:f:sig2:fmap\endcsname{-1.4}
\expandafter\def\csname num@vol:f:perp:fmap\endcsname{-0.5}
\expandafter\def\csname num@vol:f:para:fmap\endcsname{-0.4}
\expandafter\def\csname num@vol:f:eps:fmap\endcsname{-1.5}
\expandafter\def\csname num@vol:f:perp:w\endcsname{3.0}
\expandafter\def\csname num@vol:f:para:w\endcsname{5.7}
\expandafter\def\csname num@vol:n1:chi2map\endcsname{3.092}
\expandafter\def\csname num@vol:n1:lmin:fmap\endcsname{-3.8}
\expandafter\def\csname num@vol:n1:sig2:fmap\endcsname{-11.8}
\expandafter\def\csname num@vol:n1:perp:fmap\endcsname{-0.1}
\expandafter\def\csname num@vol:n1:para:fmap\endcsname{+0.1}
\expandafter\def\csname num@vol:n1:perp:w\endcsname{1.8}
\expandafter\def\csname num@vol:n1:para:w\endcsname{3.9}
\expandafter\def\csname num@vol:f1:chi2map\endcsname{3.091}
\expandafter\def\csname num@vol:f1:lmin:fmap\endcsname{-3.3}
\expandafter\def\csname num@vol:f1:sig2:fmap\endcsname{-4.8}
\expandafter\def\csname num@vol:f1:perp:fmap\endcsname{-0.1}
\expandafter\def\csname num@vol:f1:para:fmap\endcsname{+0.1}
\expandafter\def\csname num@vol:f1:eps:fmap\endcsname{-5.6}
\expandafter\def\csname num@vol:f1:perp:w\endcsname{1.9}
\expandafter\def\csname num@vol:f1:para:w\endcsname{3.9}
\expandafter\def\csname num@vol:f1:eps:map\endcsname{0.0}
\expandafter\def\csname num@vol:al4:fmap:max\endcsname{0.5}
\expandafter\def\csname num@vol:nbar:ratio\endcsname{5.7}
\expandafter\def\csname num@fin:fix:perp:pct\endcsname{-2.4}
\expandafter\def\csname num@fin:fix:para:pct\endcsname{-3.0}
\expandafter\def\csname num@fin:fix:chi2\endcsname{28.6}
\expandafter\def\csname num@fin:free:chi2\endcsname{3.1}
\expandafter\def\csname num@al:a6:sab:med\endcsname{0.148}
\expandafter\def\csname num@al:a6:sab:ft\endcsname{+2.5}
\expandafter\def\csname num@al:a6:para:ft\endcsname{-3.0}
\expandafter\def\csname num@al:a6:hodmax\endcsname{3.6}
\expandafter\def\csname num@al:a6:corr:para\endcsname{-0.79}
\expandafter\def\csname num@valid:hod5:ndata\endcsname{83}
\expandafter\def\csname num@valid:lowk:r000\endcsname{-1.2}
\expandafter\def\csname num@valid:lowk:r001\endcsname{+0.6}
\expandafter\def\csname num@valid:lowk:r002\endcsname{+0.2}
\expandafter\def\csname num@valid:lowk:n\endcsname{15}
\expandafter\def\csname num@hodbias:ap:ndata\endcsname{81}
\expandafter\def\csname num@hodbias:ap:chi2map\endcsname{36.4}
\expandafter\def\csname num@hodbias:f0:chi2map\endcsname{33.9}
\expandafter\def\csname num@hodbias:dchi2map\endcsname{2.5}
\expandafter\def\csname num@nogo:ng:dchi0\endcsname{1.5}
\expandafter\def\csname num@nogo:p:pflat:end\endcsname{46}
\expandafter\def\csname num@main:ndata\endcsname{83}
\expandafter\def\csname num@model:node:dR\endcsname{2}
\expandafter\def\csname num@win:resp:minmax\endcsname{6}
\expandafter\def\csname num@scale:gnconv:k05\endcsname{0.8}
\expandafter\def\csname num@scale:gnconv:k06\endcsname{3.8}

\expandafter\def\csname num@thesis:truth:kv\endcsname{0.18}
\expandafter\def\csname num@thesis:truth:ka\endcsname{0.49}
\expandafter\def\csname num@thesis:truth:hiv\endcsname{1.0}

\expandafter\def\csname num@nogo:ng:ndata\endcsname{81}
\expandafter\def\csname num@rab:diff:abr010\endcsname{0.6}
\expandafter\def\csname num@rab:mock:abr010\endcsname{7.8}
\expandafter\def\csname num@rab:mock:abstep4\endcsname{5.3}
\expandafter\def\csname num@rab:mock:hearin\endcsname{3.5}
\expandafter\def\csname num@rab:total\endcsname{0.42}

\begin{document}

\title{An emulator-based halo model for galaxy assembly bias}

\author{Keitaro Ishikawa\,\orcidlink{0009-0001-9304-6395}}
\email{keitaro.ishikawa@nagoya-u.jp}
\affiliation{Division of Physics and Astrophysical Science, Graduate School of Science, Nagoya University, Nagoya, Aichi 464-8602, Japan}
\author{Satoshi Tanaka\,\orcidlink{0000-0003-2442-8784}}
\affiliation{Center for Information and Communication Technology, Hitotsubashi University, Kunitachi, Tokyo 186-8601, Japan}
\author{Yosuke Kobayashi\,\orcidlink{0000-0002-6633-5036}}
\affiliation{Department of Astrophysics and Atmospheric Sciences, Faculty of Science, Kyoto Sangyo University, Kyoto 603-8555, Japan}
\author{Hironao Miyatake\,\orcidlink{0000-0001-7964-9766}}
\email{hironao.miyatake@nagoya-u.jp}
\affiliation{Kobayashi-Maskawa Institute for the Origin of Particles and the Universe (KMI), Nagoya University, Nagoya, Aichi 464-8602, Japan}
\affiliation{Institute for Advanced Research, Nagoya University, Nagoya, Aichi 464-8601, Japan}
\affiliation{Kavli Institute for the Physics and Mathematics of the Universe (WPI), University of Tokyo, Kashiwa, Chiba 277-8583, Japan}
\author{Takahiro Nishimichi\,\orcidlink{0000-0002-9664-0760}}
\email{nishimichi@cc.kyoto-su.ac.jp}
\affiliation{Department of Astrophysics and Atmospheric Sciences, Faculty of Science, Kyoto Sangyo University, Kyoto 603-8555, Japan}
\affiliation{Kavli Institute for the Physics and Mathematics of the Universe (WPI), University of Tokyo, Kashiwa, Chiba 277-8583, Japan}
\affiliation{Center for Gravitational Physics and Quantum Information, Yukawa Institute for Theoretical Physics, Kyoto University, Kyoto 606-8502, Japan}
\affiliation{RIKEN Center for Advanced Intelligence Project, Chuo-ku, Tokyo, 103-0027, Japan}

\begin{abstract}
Galaxy assembly bias, the dependence of the galaxy--halo connection on halo
properties other than mass, is a potential systematic in cosmological analyses
of galaxy clustering, yet halo models built on emulators of $N$-body simulations
usually describe both halo clustering and galaxy occupation as functions of mass
alone. Using the Dark Quest II simulations,
we emulate the halo power spectrum in real and redshift space as a function of mass and concentration, at a single cosmology.
On this emulator we build a halo model of the galaxy power spectrum in which centrals are reordered by concentration at fixed mass, with the mean halo occupation unchanged and with the strength of the assembly bias set by
a single parameter, $\sab$.
We fit the model to the monopole and quadrupole of the power spectrum and the number density of simulation-based galaxy mocks built on the same halos with a known $\sab$.
Ignoring the assembly bias leaves the fit good and the Alcock--Paczy\'nski (AP) parameters unbiased, but shifts the halo occupation distribution (HOD) parameters by up to
$\num{al:n0:hodmax}\sigma$ from their inputs.
With the total number density, $\sab$ is not determined: most of the assembly-bias signal can be mimicked by a change
in
the HOD parameters.
When we split number densities by host mass and fit the model without varying the AP parameters,
we obtain
$\sab = \num{abs:sab:med} \pm \num{abs:sab:err}$, consistent with the input value of $0.10$, and every
HOD
parameter within
$\num{main:hodmax}\sigma$ of its input.
Smaller scales bias $\sab$ through the accuracy of the model rather than the
data, and freeing the AP parameters breaks the recovery.
In a survey-like volume
with $k \leq 0.5\hMpc$, the assembly bias is not detected,
but including it in the model still returns every parameter within $\num{vol:f:fmap:max}\sigma$ of its input at the maximum of the posterior
without deteriorating
the precision of the AP parameters.
Measuring this assembly bias requires both a constraint on the
HOD
that is blind to it and a model accurate to the level of the data.

\end{abstract}

\maketitle

\section{Introduction}
\label{sec:intro}

Cosmological analyses of large-scale structure increasingly rely on emulators: fast surrogate models, trained on a suite of $N$-body simulations, that return a statistic as a smooth function of the cosmological parameters, so that no simulation has to be run at each point of a likelihood analysis.
Emulators of the nonlinear matter power spectrum reach percent-level accuracy well into the nonlinear regime, where perturbation theory no longer applies~\cite{Heitmann+2009,Lawrence+2017,EuclidCollaboration+2019,EuclidCollaboration+2021,Angulo+2021,Moran+2023,Tanaka+2026}.
Galaxy clustering additionally requires a model of how galaxies populate halos.
One approach emulates the galaxy statistics themselves, measured from mocks populated with a halo occupation distribution (HOD) over grids of cosmological and occupation parameters~\cite{Zhai+2023,Yuan+2022b,Kwan+2023,StoreyFisher+2024}.
The other emulates the statistics of the halos and adds the occupation analytically through the halo model~\cite{Nishimichi+2019,Kobayashi+2020b}; we refer to the latter as emulator-based halo models.

Emulator-based halo models have been used in cosmological analyses of the redshift-space power spectrum of BOSS galaxies~\cite{Kobayashi+2022} and of HSC weak lensing combined with BOSS
clustering~\cite{Miyatake+2022b,Miyatake+2023}, and an emulator of the real-space correlation function has been tested on mock catalogs~\cite{CuestaLazaro+2023}.
In this approach, the halo statistics are functions of mass alone, and the occupation is also taken to depend on mass alone.
The large-scale bias of the galaxies is then set by the distribution of the masses of their host halos.

Assembly bias
can break
this assumption.
Halos of the same mass cluster with different strengths depending on their formation time or their concentration~\cite{Gao+2005,Wechsler+2006}, an effect known as halo assembly bias.
If the occupation of galaxies also depends on such properties of the halos (galaxy assembly bias), the large-scale bias of the galaxies is no longer fixed by the halo mass alone.
Weak-lensing analyses at low redshift, alone~\cite{Dalal+2023,Li+2023} or combined with galaxy clustering~\cite{Heymans+2021,Miyatake+2023,DESCollaboration+2026}, have found values of $S_8$ lower than those from the CMB~\cite{PlanckCollaboration+2020} by about 2--3$\sigma$, although the final KiDS cosmic-shear analysis finds agreement~\cite{Wright+2025}.
Whether such differences point to new physics depends on the systematic uncertainties of the models, and in analyses that use galaxy clustering, assembly bias is one of them~\cite{Miyatake+2022a,Amon+2023}.

When data are analyzed with a model that ignores assembly bias, its effect appears as a shift in either the cosmological or the HOD parameters, and which set shifts depends on the observables and the scales used~\cite{CuestaLazaro+2023}.
Miyatake et al.~\cite{Miyatake+2022a} built mocks in which centrals were placed preferentially in halos with low values of a concentration proxy, while the mean occupation in each mass bin was kept unchanged.
When these mocks were analyzed, the cosmological parameters shifted beyond their credible intervals, toward low values of $\sigma_8$ and $S_8$ (their Fig.~17).
Although they noted that this setup is more extreme than expected in reality, they identified assembly bias as the most serious of the systematic effects they examined.
By contrast, in the mock validation of Kobayashi et al.~\cite{Kobayashi+2022}, who analyzed the redshift-space power spectrum of BOSS with a model of the same family, the cosmological parameters were not significantly biased for the mock with assembly bias; instead, its effect was absorbed into shifts of the HOD parameters.

Assembly bias should therefore be included in the model as a free parameter, since its strength for a given sample cannot be fixed in advance.
Galaxy formation models do predict galaxy assembly bias, but its strength depends on how the sample is selected~\cite{Croton+2007,Contreras+2021} and varies from model to model~\cite{Contreras+2021}.
Observations have not settled its strength either, as reviewed in the next paragraph.
Fixing it at any value, including zero, would leave a shift of unknown size in the cosmological or HOD parameters, a systematic error that becomes harder to neglect as statistical errors shrink.
In a cosmological analysis, it should instead be marginalized over as a nuisance parameter; its measured strength is, in turn, a clue to galaxy formation.

Observational evidence for assembly bias varies with the sample and the method.
Assembly bias has been reported in analyses that raise the sensitivity, either with small-scale redshift-space information~\cite{Yuan+2021} or with statistics beyond the two-point function~\cite{Wang+2022,Pearl+2024,Alam+2024}.
It has also been reported when a sample is split by a property tied to halo formation and the large-scale bias is compared after correcting for the difference in halo mass, as for brightest cluster galaxies (BCGs) split by luminosity~\cite{Liu+2026}.
An earlier claim of this kind, from galaxy clusters split by the spatial distribution of their member galaxies~\cite{Miyatake+2016,More+2016}, was later attributed to projection effects~\cite{Zu+2017,Busch_White2017,Sunayama_More2019}, which also boost the large-scale clustering of optically selected clusters as a whole~\cite{Sunayama+2020}.
Fits to the number density and the projected correlation function favor assembly bias in some samples but not in others~\cite{Zentner+2019,Vakili_Hahn2019}, and Lange et al.~\cite{Lange+2023} find that two-point statistics constrain it only weakly, even at fixed cosmology.
Several analyses find no significant assembly bias, either from redshift-space clustering down to small scales~\cite{Yuan+2024} or from statistics sensitive to the density around galaxies~\cite{Walsh_Tinker2019,Salcedo+2022}.

Two main approaches have been used to incorporate the dependence of halo clustering on secondary properties, such as the concentration, into a model.
One populates the halos of a simulation with galaxies and measures the galaxy statistics directly.
The decorated HOD~\cite{Hearin+2016}, for example, divides the halos of fixed mass at the median of a secondary property and moves galaxies between the two halves, so that the dependence on this property comes directly from the simulation.
To speed up the calculation, halo clustering can be tabulated in bins of mass and of the secondary property~\cite{Lange+2023,Lange+2025}, which, as Yuan et al.~\cite{Yuan+2022} point out, ties the model to bins chosen in advance.
The other is the analytic halo model, which approximates the two-point function of halos by the product of the nonlinear two-point function of matter and linear biases that depend on mass and a secondary property, with a correction for their scale dependence~\cite{Pahwa_Paranjape2017}.
This model captures the trends of the assembly-bias signal in mocks only qualitatively, with discrepancies of about 30 percent in the blue--red clustering difference at large scales for the faintest galaxies.

So far, emulators have included assembly bias only by emulating the galaxy statistics themselves with additional parameters for it~\cite{Zhai+2023}.
Contreras et al.~\cite{Contreras+2023b}, for example, built such an emulator on subhalo abundance matching with an assembly bias tied to the large-scale environment, and recovered the assembly-bias signal of galaxies in the MillenniumTNG hydrodynamic simulation and in a semi-analytic model to within about $1\sigma$ with the projected correlation function alone; adding the multipoles left differences of up to $1.5\sigma$ at the two lowest number densities.
To our knowledge, in emulator-based halo models, the halo statistics have so far been functions of mass alone; Cuesta-Lazaro et al.~\cite{CuestaLazaro+2023} list the two-point functions of halos split by environment as future work.

In this paper, we use $N$-body simulations to emulate the halo power spectrum in real space and its multipoles in redshift space, both as functions of mass and concentration (Sec.~\ref{sec:emu}), and use the resulting emulator to incorporate assembly bias into the halo model.
The cosmology is fixed at the fiducial point of Dark Quest II~\cite{Nishimichi+2026}, and only the snapshot at $z = 0.5157$ is used.
This choice is supported in part by the finding that the strength of the assembly bias of halos selected by concentration or spin changes by less than 0.05 dex over a wide range of cosmologies~\cite{Contreras+2021b}, although that result concerns the large-scale bias rather than the nonlinear scales used here.
Besides the concentration, assembly bias can be tied to the environment of a halo, i.e., the local density around it.
The environment has been reported to carry the stronger signal, both in BOSS galaxies~\cite{Yuan+2022}
(although an earlier analysis of the same CMASS sample found both to be comparably important~\cite{Yuan+2021})
and in a semi-analytic model, in which the smoothed matter density accounts for the full galaxy assembly-bias signal, whereas the concentration accounts for only 20--30 percent of it~\cite{Xu+2021}.
We use the concentration here, following earlier mocks with assembly bias, which were built on the concentration or a proxy of it~\cite{Miyatake+2022a,Kobayashi+2022}, and return to the environment in Sec.~\ref{sec:concl}.

We model galaxy assembly bias by reassigning central galaxies among halos of the same mass according to their concentration (Sec.~\ref{sec:model:ab}).
Following the mocks of Kobayashi et al.~\cite{Kobayashi+2020a} and Miyatake et al.~\cite{Miyatake+2022a}, the halos of fixed mass are ranked by concentration with a Gaussian scatter, and centrals are placed preferentially in the halos of low concentration.
A single parameter, $\sab$, the width of the scatter in $\log_{10} c$, sets the strength of the assembly bias, from a sharp threshold in concentration for $\sab \to 0$ to no assembly bias for $\sab \to \infty$; unlike the steps of the decorated HOD, the occupation varies continuously with concentration.
The mean central occupation is unchanged at each mass, so the assembly bias appears in the clustering but not in the number density, either in total or at any host mass.

This paper asks two questions.
The first is whether the strength of this assembly bias can be estimated together with the HOD from the monopole and quadrupole of the redshift-space power spectrum and the number density.
This is not guaranteed even if the signal is large, because a change in the HOD can mimic much of the effect of the assembly bias on the clustering, as the shifts of the HOD parameters in the mock validations described above suggest.
If the estimation fails, we ask what information is missing.
To this end, we also use the number densities of galaxies split by the mass of their host halos (the split number densities): since this assembly bias preserves the mean occupation at each mass, they do not respond to it and constrain the HOD alone.
Splitting galaxies by host mass in observations requires a proxy of mass, so the split number densities are an idealized quantity.

The second question is whether, with the strength of the assembly bias as a free parameter, the estimation still holds and the HOD and the Alcock--Paczy\'nski (AP) parameters ($\alpha_\perp$, $\alpha_\parallel$)~\cite{Alcock_Paczynski1979} are still recovered when the conditions change.
We change, one at a time, the realization of the halos, whether the AP parameters are free, and the form of the assembly bias in the mock (steps in concentration, as in the decorated HOD).
We also examine a survey-like volume without the split number densities and with the AP parameters free.
We address these questions in a controlled setting in which the answer is known.
The baseline mock is built on the same realization of the halos as the model, and its assembly bias has the form of the model with a known strength.
What this mock tests is therefore the estimation itself, including the accuracy of the emulator and of the model.

The rest of this paper is organized as follows.
Section~\ref{sec:simcat} describes the simulations, the mocks, the measurements, and the likelihood.
Section~\ref{sec:theory} describes the emulator and the occupation model.
Section~\ref{sec:results} presents the results.
Section~\ref{sec:res} first shows what happens when the assembly bias is ignored and then addresses the first question.
The second question is addressed in Sec.~\ref{sec:cond}, where the conditions are changed one at a time, and in Sec.~\ref{sec:towards:survey} for a survey-like volume.
Finally, Sec.~\ref{sec:concl} gives our conclusions and outlook.

\section{Simulations and catalogs}
\label{sec:simcat}

Section~\ref{sec:sims} describes the $N$-body simulation and its halo catalog.
Section~\ref{sec:mocks} builds galaxy mocks on these halos, and Sec.~\ref{sec:data} describes their measurements and the likelihood.

\subsection{The \textit{N}-body simulations and the halo catalogs}
\label{sec:sims}

We use the $N$-body simulations at the fiducial cosmology of the Dark Quest II (DQ2) suite~\cite{Nishimichi+2026}.
Three realizations with different random seeds for the initial conditions are available.
Each realization follows $3000^3$ particles, each of mass $\num{sim:mp}\times10^{10}\,h^{-1}M_\odot$, in a cubic box with a side length of $2 \Gpch$.
The fiducial cosmology is a flat $\Lambda$CDM model consistent with the \textit{Planck} 2015 results: $\omega_{\rm b} = 0.02225$, $\omega_{\rm c} = 0.1198$, $h = 0.6724$, $\Omega_{\rm m} = 0.3156$, $\ln(10^{10}A_{\rm s}) = 3.094$, $n_{\rm s} = 0.9645$, and a total neutrino mass of $0.06\,{\rm eV}$.
We use the snapshot at $z = 0.5157$, a redshift chosen to be representative of the BOSS CMASS sample~\cite{Dawson+2013}.
Unless stated otherwise, we build the mock catalogs on realization 0.
We use realizations 1 and 2 to validate the model on independent realizations of the halos (Sec.~\ref{sec:cond}) and, averaged with realization 0, as nearly noise-free data in a survey-like volume (Sec.~\ref{sec:towards:survey}).

Halos are identified with the public halo finder \textsc{Rockstar}~\cite{Behroozi+2013}.
We remove subhalos and keep only distinct halos.
As the halo mass, we use $M_{200{\rm m}}$, the mass enclosed within the radius $r_{200{\rm m}}$ inside which the mean density is $200$ times the mean matter density of the Universe.
Throughout this paper, we denote $M_{200{\rm m}}$ by $M$ and express it in units of $h^{-1} M_\odot$.

For each halo, the catalog provides a spherically averaged density profile computed from its particles and, from it, the half-mass radius $r_{\rm half}$, the radius enclosing half of $M_{200{\rm m}}$.
The catalog defines the halo concentration as
\begin{equation}
  c \equiv \frac{r_{200{\rm m}}}{r_{\rm half}},
  \label{eq:cdef}
\end{equation}
which differs from the usual definition, $c_{\rm NFW} \equiv r_{200{\rm m}}/r_{\rm s}$, where $r_{\rm s}$ is the scale radius of the Navarro--Frenk--White (NFW) profile~\cite{Navarro+1997}.

\begin{figure*}
\centering
\includegraphics[width=\textwidth]{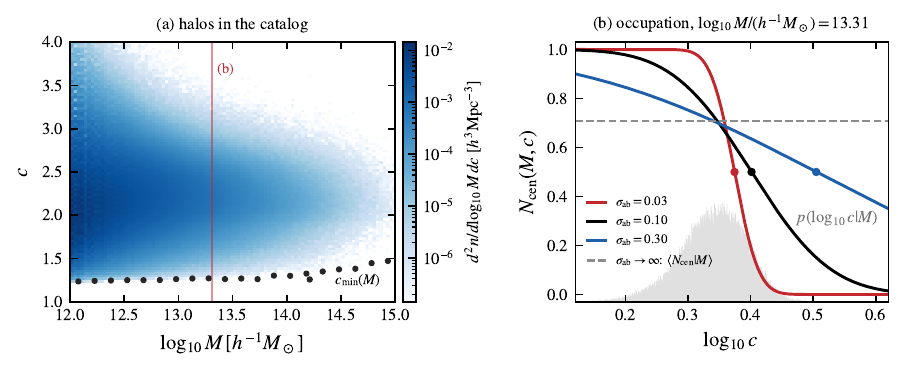}
\caption{
\emph{(a)} The halos of the catalog in the plane of mass and concentration: the number
density per unit $\log_{10}M$ and unit $c$ (color, logarithmic) and the smallest
concentration $c_{\rm min}(M)$ of the catalog at each mass (dots).
The red line marks the mass bin of panel (b), $\log_{10}[M/(h^{-1}M_\odot)] = 13.31$,
which is $0.02$ dex wide.
\emph{(b)} The occupation of Eq.~(\ref{eq:occ}) as a function of concentration in
this bin, for three values of $\sab$; the abr010 mock (Sec.~\ref{sec:mocks:ab},
Table~\ref{tab:mocks}) has $\sab = 0.10$.
The gray histogram is the distribution of concentration of the catalog in the bin, the
dashed line the mean occupation $\langle N_{\rm cen}|M\rangle$, which is the limit
$\sab\to\infty$, and the dots mark where each curve crosses one half, which is its threshold
of concentration $c_q(M)$ (Sec.~\ref{sec:model:ab}).
Averaged over the distribution of concentration, all three curves give
$\langle N_{\rm cen}|M\rangle$.
}
\label{fig:occ}
\end{figure*}

For an NFW profile, the two are related by $g(c_{\rm NFW}/c) = g(c_{\rm NFW})/2$, where $g(y) = \ln(1+y) - y/(1+y)$.
Our $c$ varies much less than $c_{\rm NFW}$: as $c_{\rm NFW}$ increases from $2$ to $10$, $c$ increases only from $\num{cconv:c2}$ to $\num{cconv:c10}$.
The median of $c$ in the catalog (Fig.~\ref{fig:occ}a) is $\num{conc:catmed:min}$--$\num{conc:catmed:max}$ over $\log_{10}M = 12$--$14.5$; if an NFW profile is assumed, these values correspond to $c_{\rm NFW}$ of about $4$--$5$.
Near these values, a small interval in $\log_{10}c$ corresponds to one about four times larger in $\log_{10}c_{\rm NFW}$.
Because this factor changes with $c$, a scatter of constant width in $\log_{10}c$, such as $\sab$, does not have a constant width in $\log_{10}c_{\rm NFW}$, and the two widths cannot be related by a single factor.

Previous mocks with assembly bias used the concentration~\cite{Hearin+2016} or a proxy of it~\cite{Kobayashi+2020a,Miyatake+2022a}.
The strength of the assembly bias in these mocks is not expressed as a width in our $\log_{10}c$, so their parameter values should not be equated with $\sab$.
Within this paper, the mocks (Sec.~\ref{sec:mocks:ab}) and the model (Sec.~\ref{sec:model:ab}) use the same $c$ from the catalog, so the comparison between them is self-consistent whatever definition of the concentration the catalog adopts.

\subsection{Mock catalogs}
\label{sec:mocks}

We use four types of mocks (Table~\ref{tab:mocks}), which share the HOD parameters and differ only in which halos of the same mass host a central.
The vanilla mocks, which have no assembly bias, serve as the reference for the validation in Sec.~\ref{sec:res:valid} and as the control in the comparison of the realizations (Sec.~\ref{sec:cond:rea}).
Most of the results use the abr010 mocks, in which the occupation varies continuously with concentration.
In the abstep4 and Hearin-type mocks, it varies in steps; these mocks test the model on assembly bias of other forms (Sec.~\ref{sec:cond:forms}).
\begin{table*}
\centering
\caption{
The types of mocks used in this work.
All share the HOD parameters of Eqs.~\eqref{eq:ncen} and \eqref{eq:nsat} and differ only in which halos of the same mass host a central.
Each type has $100$ random seeds for the HOD on realization~0, and the vanilla and abr010 mocks also have $20$ on each of realizations 1 and 2.
}
\label{tab:mocks}
\small
\begin{tabular}{|llcc|}
\hline
{}type & centrals & input $\sab$ & realizations \\
\hline
{}vanilla & independent draws, no assembly bias & $\infty$ & $0$--$2$ \\
abr010 & ranking in concentration with a scatter & $0.10$ dex & $0$--$2$ \\
abstep4 & independent draws, four steps at the quartiles of $c$ & --- & $0$ \\
Hearin-type & independent draws, two steps at the median of $c$ & --- & $0$ \\
\hline
\end{tabular}
\end{table*}

\subsubsection{The vanilla HOD mock without assembly bias}
\label{sec:mocks:hod}

In the vanilla mocks, we populate halos with galaxies according to an HOD that depends only on halo mass, in the form of Zheng et al.~\cite{Zheng+2005}.
The mean occupations of central and satellite galaxies are
\begin{align}
  \langle N_{\rm cen}|M\rangle &= \frac{1}{2}\,
    {\rm erfc}\!\left[\frac{\log_{10}(M_{\rm min}/M)}{\sigma_{\log M}}\right],
  \label{eq:ncen}\\
  \langle N_{\rm sat}|M\rangle &= \langle N_{\rm cen}|M\rangle\,\lambda(M),
  \label{eq:nsat}\\
  \lambda(M) &= \left(\frac{M - \kappa M_{\rm min}}{M_1}\right)^{\alpha},
  \nonumber
\end{align}
The input values of the HOD parameters are chosen with luminous red galaxies (LRGs), such as those in BOSS CMASS, in mind,
\begin{align*}
    (\log_{10}M_{\rm min}, \sigma_{\log M}, \log_{10}M_1) &= (13.13, 0.469, 14.21),\\
    (\alpha, \kappa) &= (1.13, 1.25).
\end{align*}
In both the measurements and the model, we include only galaxies in halos with $12 \le \log_{10} M < 15$.
The resulting mean number density of galaxies is $\ngal = \num{mocks:ng} \times 10^{-4}\,(h\,{\rm Mpc}^{-1})^3$.

In the vanilla mocks, each halo independently hosts a central with probability $\langle N_{\rm cen}|M\rangle$.
Central galaxies are placed at the centers of their halos and given the halo velocities.
Satellite galaxies are placed only in halos that host a central, in a number drawn from a Poisson distribution with mean $\lambda(M)$.
Their positions are drawn from an NFW profile truncated at $r_{200{\rm m}}$, whose concentration is taken from the mass--concentration relation of Diemer and Kravtsov~\cite{Diemer_Kravtsov2015} with the corrected parameters of Diemer and Joyce~\cite{Diemer_Joyce2019}, rather than from Eq.~\eqref{eq:cdef}.
Their velocities are the halo velocity plus an isotropic Gaussian random velocity with a one-dimensional dispersion of
\begin{equation}
  \sigma_v^2(M) = \frac{GM}{2\,a\,r_{200{\rm m}}} ,
  \label{eq:sigv}
\end{equation}
where $a$ is the scale factor and $G$ is the gravitational constant.
The model of Sec.~\ref{sec:model:pgg} uses the same satellite profile and velocity dispersion as the mocks, so the mock tests probe the two-halo terms and the treatment of assembly bias, rather than the realism of the satellite distribution.

For each type of mock, we generate $100$ mocks on the same halo catalog with different random seeds for the HOD sampling.
The scatter among these mocks, which arises mainly from the random placement of satellites, is comparable to the Gaussian variance of the power spectrum on small scales, so it cannot be neglected in the covariance (Sec.~\ref{sec:data}).
Except in Sec.~\ref{sec:towards:survey}, each fit uses a single mock, generated with one seed, as the data; the $100$ mocks are used to estimate the covariance, and their average is used for comparisons free of the scatter from the HOD sampling.

\subsubsection{Injecting assembly bias}
\label{sec:mocks:ab}

We introduce assembly bias by changing which halos of a given mass host a central, while keeping the mean number of centrals at that mass unchanged.
We follow the construction of Kobayashi et al.~\cite{Kobayashi+2020a}, who ranked the halos in mass bins of $0.02$ dex by a proxy of their concentration and placed centrals in order of rank, together with the Gaussian scatter added to the ranking by Miyatake et al.~\cite{Miyatake+2022a}.
The only difference is the quantity used for the ranking: these works used the fraction of the mass enclosed within half of $r_{200}$, whereas we use the concentration of Eq.~(\ref{eq:cdef}).
For an NFW profile, the two quantities are in one-to-one correspondence, so without scatter the ranking would be the same; with scatter, the same width in the two logarithms is not exactly equivalent.

In a mass bin of $0.02$ dex containing $n$ halos, we assign each halo $i$ a key
\begin{equation}
  K_i = \log_{10}c_i + \sab\,\eta_i , \qquad \eta_i \sim \mathcal{N}(0,1),
  \label{eq:key}
\end{equation}
and sort the halos in increasing order of $K$.
Defining the rank percentile of the halo at position $r = 0, \dots, n-1$ as $u_i = (r + 1/2)/n$, we place a central in halo $i$ if and only if
\begin{equation}
  u_i < \langle N_{\rm cen}|M_i\rangle .
  \label{eq:cencrit}
\end{equation}
That is, the rank percentile replaces the uniform random number of an ordinary Bernoulli draw, so the halos with low $K$, and hence mostly low concentration, are filled first.
Satellites are then placed in the halos with a central, as in Sec.~\ref{sec:mocks:hod}.
The abr010 mocks are built in this way with $\sab = 0.10$ dex.

This construction has two properties used later.
First, the number of centrals in each mass bin is set by the ranking rather than by random draws, so $\langle N_{\rm cen}|M\rangle$ is nearly preserved bin by bin in every seed; the split number densities of Sec.~\ref{sec:model:win} rely on this.
Second, for many halos per bin, the probability that a halo hosts a central approaches a smooth function of its concentration, which is the occupation of our model (Sec.~\ref{sec:model:ab}; Fig.~\ref{fig:occ}b).
The $\sab$ used to build the abr010 mocks is therefore also the true value of the $\sab$ of the model, against which the fits can be compared.

The mock ranks the halos in mass bins of $0.02$ dex, whereas the model is evaluated in much narrower bins; the systematic uncertainty from this difference, about one standard deviation of $\sab$, is estimated in Appendix~\ref{app:impl}.

\subsubsection{Other forms of assembly bias and other realizations}
\label{sec:mocks:supp}

The abstep4 and Hearin-type mocks have a form of assembly bias different from that of the model.
In both, each halo hosts a central through an independent Bernoulli draw, as in the vanilla mocks.
The probability of the draw, however, is a step function of concentration at fixed mass: it is constant within each of a few ranges of concentration and jumps at their boundaries.
Its average over each mass bin of $0.02$ dex is kept at $\langle N_{\rm cen}|M\rangle$.
In the abstep4 mocks, the ranges are the four intervals bounded by the quartiles of concentration at fixed mass, and the probability in each is the average over that interval of the occupation of our model with $\sab = 0.10$ dex.
The Hearin-type mocks follow the decorated HOD of Hearin et al.~\cite{Hearin+2016}, with two ranges divided at the median concentration.
As in the other types, the lower half has the higher probability, and the two probabilities differ from $\langle N_{\rm cen}|M\rangle$ by half of the largest amount that keeps them between $0$ and $1$.
As in abr010, in both types assembly bias acts directly on the centrals only, and affects the satellites only through them.
Neither type has a true value of $\sab$.

The vanilla and abr010 mocks were also generated on realizations 1 and 2, with $20$ random seeds for the HOD on each.
The model is built entirely from realization 0: the emulator is trained on its halos, and the halo abundances that the model uses (Sec.~\ref{sec:emu:samples}) are counted in its catalog.
The mocks on realizations 1 and 2 therefore test the model on halos it has not seen, as real data would.

\subsection{Analysis of the mocks}
\label{sec:data}

\subsubsection{Measurements and data vector}
\label{sec:data:meas}

The multipoles are obtained from the correlation function rather than by averaging the Fourier modes of the density field in spherical shells in $k$.
To measure the small scales accurately, pairs are counted directly in $230$ logarithmic bins up to $50\,h^{-1}{\rm Mpc}$; at larger separations, where direct counting becomes expensive, the correlation function is computed with fast Fourier transforms (FFTs) of the density field on a grid and evaluated at $21$ separations out to $530\,h^{-1}{\rm Mpc}$.
The two estimates are joined with a cubic spline, multiplied by a window function $w(r)$ that falls smoothly from one to zero around $r_{\rm w} = 400\,h^{-1}{\rm Mpc}$, and transformed into the multipoles of the power spectrum,
\begin{equation}
  \hat P_\ell(k) = 4\pi\,(-i)^\ell \int {\rm d}r\, r^2\, w(r)\,\hat\xi_\ell(r)\,j_\ell(kr) .
  \label{eq:estimator}
\end{equation}
We average the measurements obtained with each of the three axes of the box as the line of sight, which reduces the noise in the multipoles, particularly in the quadrupole.

Because of the window $w(r)$, each point of the measurement is not the power in a shell around $k$ but a weighted sum of the powers of the modes of the box, with a kernel of width $\sim\pi/r_{\rm w}$ around $k$; Appendix~\ref{app:cov} describes how the model accounts for this.

The data are the monopole and quadrupole, $P_0(k_i)$ and $P_2(k_i)$, of a single mock on a logarithmic grid with $\Delta\ln k = 0.13$ in $3\times10^{-3} < k < \kmax$.
We mainly use $\kmax = 0.5\hMpc$ for both multipoles, which gives $40$ points in each; in some analyses (Secs.~\ref{sec:res:scale} and~\ref{sec:towards:survey}), we extend the monopole to $1\hMpc$ ($45$ points) and the quadrupole to $0.6\hMpc$ ($41$ points).

\subsubsection{Covariance}
\label{sec:data:cov}

The data scatter for two reasons: the realization of the initial conditions, which determines the halos, and, for given halos, the random numbers used to populate them with galaxies (the HOD sampling).
By the law of total variance, the covariance of the data vector $\mathbf d$ is the sum of the two contributions,
\begin{equation}
  \mathsf C = {\rm Cov}_{\rm halo}\big[\langle\mathbf d\rangle_{\rm seed}\big]
            + \big\langle{\rm Cov}_{\rm seed}[\mathbf d]\big\rangle_{\rm halo}
            \simeq \mathsf C^{\rm G} + \mathsf C^{\rm seed} ,
  \label{eq:cov}
\end{equation}
where $\langle\cdot\rangle_{\rm seed}$ and ${\rm Cov}_{\rm seed}$ denote the mean and the covariance over the HOD sampling for fixed halos, and the subscript `halo' denotes those over realizations of the halos.

The first term, $\mathsf C^{\rm G}$, is the scatter between realizations of the halos of the data averaged over the HOD sampling.
Because all our mocks are built on the same halos, this term cannot be measured from them.
We instead compute it as the Gaussian covariance of the multipoles~\cite{Grieb+2016}, adapted to our estimator, Eq.~(\ref{eq:estimator}) (Eq.~(\ref{eq:gauss}) in Appendix~\ref{app:cov}).
In this Gaussian covariance, the usual sum of the galaxy power spectrum and the Poisson shot noise, $P_{\rm gg}(k,\mu) + 1/\ngal$, is replaced by the power spectrum averaged over the HOD sampling, which contains only part of the shot noise: the part that would remain even if each halo held a fraction of a galaxy equal to its probability of hosting one, because the halos themselves are discrete.
The other part, which arises from the random choice of which halos actually host galaxies, is in the second term (Eq.~(\ref{eq:twostage})).

At low $k$, neighboring data points are not independent.
Through the kernel of Eq.~(\ref{eq:estimator}), each point contains a range of Fourier modes, and at $k \lesssim 0.06\hMpc$, where the spacing of the points ($\Delta\ln k = 0.13$) is smaller than the kernel width $\pi/r_{\rm w}$, neighboring points share many of the same modes.
In the covariance, adjacent points at $k \lesssim 0.02\hMpc$ are correlated at $\num{cov:rnn:min}$--$\num{cov:rnn:max}$; $\mathsf C^{\rm G}$ includes this correlation because it is computed from the same sum over the modes (Appendix~\ref{app:cov}).

The second term, $\mathsf C^{\rm seed}$, is the scatter due to the HOD sampling for fixed halos, which we measure from the $100$ mocks on realization 0.
We keep only its diagonal and the correlation between the two multipoles at the same $k$.

The data may also include either the total number density $\ngal$ of Eq.~(\ref{eq:ng}) or the number densities of galaxies in three ranges of host mass (the split number densities; Eq.~(\ref{eq:ngwin}) and Sec.~\ref{sec:model:win}).
Their variance likewise has a term from the realization of the halos and a term from the HOD sampling (Appendix~\ref{app:cov}).
The resulting relative uncertainties are $\num{cov:relwin:min}$--$\num{cov:relwin:max}\times10^{-4}$ for the split number densities and $\num{cov:reltot:min}$--$\num{cov:reltot:max}\times10^{-4}$ for the total, far smaller than any survey would provide; we return to this point in Secs.~\ref{sec:towards:survey} and~\ref{sec:concl}.
We neglect the cross-covariance between the power spectrum and the number densities.
This approximation, together with keeping only part of $\mathsf C^{\rm seed}$, changes the parameter uncertainties by at most $\num{cov:left:maxdev}$ percent (Appendix~\ref{app:cov}).

The covariance is computed once from the mocks of the type being fitted, with the input parameters, and is not recomputed as the parameters vary in the fit.
The same covariance is used for all three realizations; Sec.~\ref{sec:towards:survey} uses a different covariance, together with the average of the three realizations as the data.

\subsubsection{Likelihood}
\label{sec:data:like}

The likelihood is Gaussian in the power spectrum $\mathbf d$ and in the number densities,
\begin{equation}
  \chi^2 = (\mathbf d - \mathbf m)^{\sf T}\,\mathsf C^{-1}(\mathbf d - \mathbf m)
    + \sum_t \frac{\left(n_{{\rm g},t} - n^{\rm model}_{{\rm g},t}\right)^2}{\sigma^2(n_{{\rm g},t})} ,
  \label{eq:like}
\end{equation}
where the sum runs over the number densities used (the three split number densities or the total alone) and is absent when the power spectrum is fitted alone.
The priors are flat in all parameters: in $\sab$ in the fits where $\sab$ is reported, and in $\varepsilon = 1/\sab$, with $0 \leq \varepsilon \leq 50$, in those where $\varepsilon$ is reported.
The prior ranges are wide enough not to affect the posteriors, except for $0.3 \leq \kappa \leq 3.0$ and $\sigma^2_{\log M} \geq 0.01$, whose bounds are reached in some fits.
We sample the posteriors with the affine-invariant ensemble sampler \textsc{emcee}~\cite{ForemanMackey+2013} and use only chains longer than $50$ times the autocorrelation time of their slowest parameter; the one exception, the fit to the power spectrum alone, is noted in Appendix~\ref{app:post}.

We report the median of the posterior as the central value and the $16$th and $84$th percentiles as the uncertainty.
We express the deviation of a parameter from its true value in units of its uncertainty, using the upper half-width (the $84$th percentile minus the median) when the true value lies above the median and the lower half-width otherwise.
Where the posterior is asymmetric, we also report the maximum a posteriori (MAP) point and the profile likelihood.

\section{The model}
\label{sec:theory}

The model consists of two parts.
We first emulate the auto and cross power spectra of halo samples selected by thresholds in mass and concentration (Sec.~\ref{sec:emu}).
On this emulator, we then build a halo model of the galaxy power spectrum (Sec.~\ref{sec:model}), in which assembly bias enters through a concentration-dependent occupation of the centrals (Sec.~\ref{sec:model:ab}) and the number densities are split by host mass (Sec.~\ref{sec:model:win}).

\subsection{The halo power spectrum emulator}
\label{sec:emu}

The emulator is built on the Dark Quest II simulations~\cite{Nishimichi+2026}, the successor of the Dark Quest I simulations on which Dark Emulator~\cite{Nishimichi+2019} is based.
In these simulations, we measure the concentration of each halo (Sec.~\ref{sec:sims}) and the power spectra of halo samples.
We learn these power spectra with neural networks, following Kobayashi et al.~\cite{Kobayashi+2020b}, who emulated the halo power spectrum in redshift space.
Our emulator differs from theirs in five respects:
(i)~the inputs include thresholds in concentration;
(ii)~the cosmology and the redshift are fixed;
(iii)~separate networks learn the real-space spectrum and each multipole, whereas Kobayashi et al.\ use a single network for the redshift-space spectrum as a function of $k$ and $\mu$;
(iv)~the networks are trained on the measured spectra down to the lowest $k$, whereas Kobayashi et al.\ switch smoothly to linear theory around $k = 0.03\hMpc$; and
(v)~the architecture and the training settings are selected by Bayesian optimization.

\label{sec:emu:samples}
The two-halo terms of the model require the clustering of halos in bins of mass and concentration.
Bins, however, are poor inputs for an emulator: the power spectrum of a narrow bin is noisy, and the number of bins grows with the required resolution.
We therefore emulate the power spectrum $P^{\rm th}_{hh}(k; >\!M_1,>\!c_1; >\!M_2,>\!c_2)$ between two samples defined by thresholds in mass and concentration, and obtain the bins by taking differences.
Since power spectra are not additive when a sample is split into subsamples, we take the differences of the power spectrum weighted by the number densities of the two threshold samples,
\begin{equation}
  \begin{split}
  &\mathcal{P}_{hh}(k; >\!M_1,>\!c_1; >\!M_2,>\!c_2)\\
  &\quad\equiv n(>\!M_1,>\!c_1)\,n(>\!M_2,>\!c_2)\\
  &\qquad\times P^{\rm th}_{hh}(k; >\!M_1,>\!c_1; >\!M_2,>\!c_2),
  \end{split}
  \label{eq:G}
\end{equation}
which is the quantity in Eq.~(A12) of Terasawa et al.~\cite{Terasawa+2024}, extended to include thresholds in concentration.
If $A(M,c)$ denotes the density field of the halos above both thresholds, weighted by their number density, then $\mathcal{P}_{hh} = \langle A(M_1,c_1)\,A^*(M_2,c_2)\rangle$ is bilinear in these fields.
For a grid of masses $M_I$, the field of the subsample consisting of the halos in bin $I$ ($M_I \le M < M_{I+1}$) with concentration above $c_{I\alpha}$ is therefore
\begin{equation}
  H_{I\alpha} = A(M_I, c_{I\alpha}) - A(M_{I+1}, c_{I\alpha}) .
  \label{eq:shell}
\end{equation}
and the weighted power spectrum between two such subsamples is a double difference of Eq.~(\ref{eq:G}),
\begin{align}
  \mathcal{P}_{hh}(k; I\alpha, J\beta) &\equiv \langle H_{I\alpha} H^*_{J\beta}\rangle \nonumber\\
  &= \mathcal{P}_{hh}(k; >\!M_I,>\!c_{I\alpha}; >\!M_J,>\!c_{J\beta}) \nonumber\\
  &\quad - \mathcal{P}_{hh}(k; >\!M_{I+1},>\!c_{I\alpha}; >\!M_J,>\!c_{J\beta}) \nonumber\\
  &\quad - \mathcal{P}_{hh}(k; >\!M_I,>\!c_{I\alpha}; >\!M_{J+1},>\!c_{J\beta}) \nonumber\\
  &\quad + \mathcal{P}_{hh}(k; >\!M_{I+1},>\!c_{I\alpha}; >\!M_{J+1},>\!c_{J\beta}),
  \label{eq:DDG}
\end{align}
which we abbreviate as $\mathcal{P}_{I\alpha,J\beta}$ in sums; $\alpha = 0$ denotes the subsample without a threshold in concentration.
Whereas Terasawa et al.~\cite{Terasawa+2024} differentiate $\mathcal{P}$ with respect to mass and insert it into the two-halo term through integration by parts (their Eqs.~(A11)--(A12)), we take finite differences.

The training data are taken from the halo catalog of realization 0 at $z = 0.5157$ (Sec.~\ref{sec:sims}).
For $\num{emu:train:n}$ pairs of thresholds, we measured the real-space power spectrum and the redshift-space multipoles ($\ell = 0$, $2$, $4$, and $6$) using the estimator of Sec.~\ref{sec:data:meas} applied to the halos.
For the halos, the measured correlation function is replaced by the smooth large-scale model of the measurement pipeline, the linear power spectrum multiplied by propagators~\cite{Nishimichi+2019} (Appendix~\ref{app:cov}), from just inside the trough below the baryon acoustic peak outwards.
The spectra at low $k$ are therefore given by this propagator method extended to redshift space, which largely suppresses the cosmic variance of realization 0.
Unlike the mock data, which should retain the sample variance of the realization as observed data would, the training data are meant to represent the expected spectra, so their large-scale part is taken from this model rather than from the single realization.
The pairs are of three kinds---both samples have a threshold in concentration, only one does, or neither does---and all three are needed for the differences in Eq.~(\ref{eq:DDG}).
By ``no threshold in concentration,'' we mean a threshold at the minimum concentration in the catalog at each mass, $c_{\rm min}(M)$ (Fig.~\ref{fig:occ}a).
Appendix~\ref{app:emu} gives the numbers and ranges of the pairs, how the thresholds are drawn, the weights used in training, and the grid in $k$.

\label{sec:emu:nn}
We train five fully connected feed-forward neural networks, one for the real-space power spectrum and one for each multipole ($\ell = 0$, $2$, $4$, and $6$).
Each network takes the four thresholds, $(\log_{10}M_1, c_1)$ and $(\log_{10}M_2, c_2)$, as input and returns $kP(k)$, where $P$ is the real-space spectrum $P^{\rm th}_{hh}$ or one of its multipoles, on a grid of $k$ (Appendix~\ref{app:emu}).
The architectures and training settings of the $P_0$, $P_2$, and $P_4$ networks are selected by Bayesian optimization, and those of the real-space and $P_6$ networks are taken from the $P_0$ and $P_4$ networks, respectively.
The networks have $\num{emu:hidden:min}$--$\num{emu:hidden:max}$ hidden layers of width $\num{emu:width:min}$--$\num{emu:width:max}$; Appendix~\ref{app:emu} gives the details.

\begin{figure*}
\centering
\includegraphics[width=\textwidth]{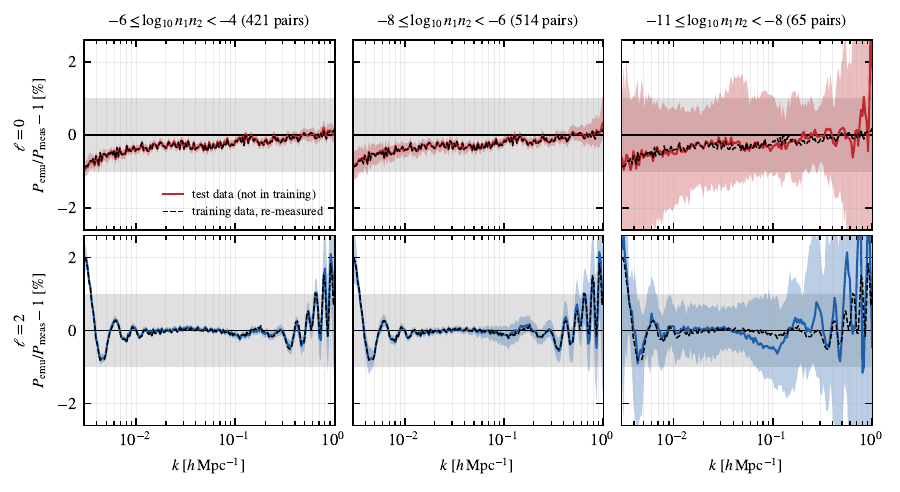}
\caption{The accuracy of the halo power spectrum emulator: $P_{\rm emu}/P_{\rm meas}-1$
for the $\num{emu:oos:n}$ pairs of thresholds of the test data ($P_0$ top, $P_2$ bottom).
The columns are three groups in the product $n_1 n_2$ of the number densities of the two
samples, in $(h\,{\rm Mpc}^{-1})^{6}$; from left to right, the pairs are mainly of
samples with higher mass thresholds.
Solid lines are the medians and bands the $16$th--$84$th percentiles.
The dashed lines are the median for the $\num{emu:oos:ref:n}$ training pairs re-measured with
the current version of the measurement code, as used for the test data.
Since the emulator reproduces its training data closely (Fig.~\ref{fig:codever}), the
dashed lines show mainly the difference between the versions
(Appendix~\ref{app:emu}), and the residuals of the test data relative to them are
approximately the error of the emulator.
The gray band is $\pm1$ percent.}
\label{fig:emutest}
\end{figure*}

\label{sec:emu:acc}
We tested the emulator on $\num{emu:oos:n}$ further pairs of thresholds that were not used in training (the test data), drawn from the same masked autoregressive flow (MAF~\cite{Papamakarios+2017}) as the training thresholds.
The test data were measured with the current version of our measurement code, which counts pairs directly down to smaller separations, whereas the training data were measured with an earlier version (Appendix~\ref{app:emu}).
The comparison therefore includes the difference between the versions.
To separate it, Fig.~\ref{fig:emutest} also compares the emulator with $\num{emu:oos:ref:n}$ training pairs re-measured with the current version (dashed lines); since the emulator reproduces its training data closely (Fig.~\ref{fig:codever}), the dashed lines show mainly the difference between the versions.
Relative to the dashed lines, the residuals of the test data have a median absolute value of $\num{emu:oos:med:l0}$ percent for $P_0$ and $\num{emu:oos:med:l2}$ percent for $P_2$ over the baseline range $0.003 < k < 0.5\hMpc$; these values are approximately the error of the emulator for pairs not used in training.
The median for the test data follows the dashed lines in all three groups of $n_1 n_2$, the product of the number densities of the two samples (Fig.~\ref{fig:emutest}), so the accuracy of the emulator hardly depends on $n_1 n_2$, although the scatter among the pairs grows for small $n_1 n_2$; pairs with large $n_1 n_2$ are mainly pairs of samples with low mass thresholds, and those with small $n_1 n_2$ are mainly pairs of samples with high mass thresholds.

\begin{figure}
\centering
\includegraphics[width=\columnwidth]{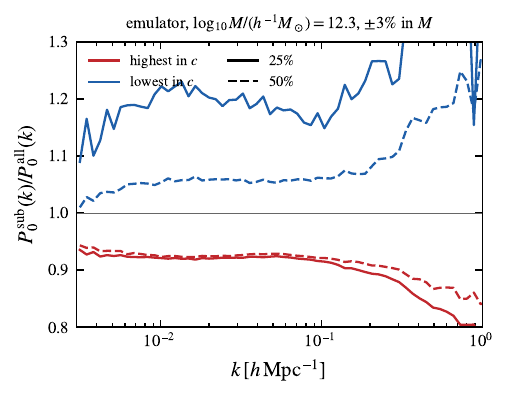}
\caption{The clustering of halos selected by concentration at fixed mass, as returned by the emulator.  Of the halos
with masses $M$ within $\pm3$ percent of $10^{12.3}\,h^{-1}M_\odot$ ($\pm0.013$ dex), the $P_0$ of the highest (red) and lowest (blue) $25$ (solid) and $50$ (dashed) percent in concentration is divided by the $P_0$ of all the halos of that mass.
The subsamples are built by differencing Eq.~(\ref{eq:shell}) also in the direction of concentration, and the grid of the emulator is averaged over groups of three wavenumbers.}
\label{fig:emudemo}
\end{figure}

The emulator also captures how the clustering of halos of the same mass depends on
their concentration (Fig.~\ref{fig:emudemo}).
At $\log_{10}[M/(h^{-1}M_\odot)] = 12.3$ and $0.01 < k < 0.05\hMpc$, the $P_0$ of the
$25$ percent of halos with the highest concentration is $\num{emu:demo:top25}$ times that of
all halos of that mass, and that of the $25$ percent with the lowest concentration is
$\num{emu:demo:bot25}$ times.
The highest $25$ and $50$ percent give nearly the same ratio, so most of the dependence on
concentration comes from the lowest quarter.
The ratios are nearly constant up to $k \approx 0.1\hMpc$; on large scales, concentration
mainly changes the amplitude of the clustering of halos at fixed mass, that is, their bias.
At $k \gtrsim 0.2\hMpc$ the ratios diverge further, rising for the lowest quarter and
falling for the highest, so the emulator also captures a dependence of the shape of the
spectrum on concentration on small scales.

Three limitations of the emulator apply to the rest of the paper.
\begin{enumerate}
\item \emph{A single cosmology and redshift.}  The emulator is trained at one cosmology
  and at $z = 0.5157$, so the cosmology cannot be varied.  The AP parameters of
  Secs.~\ref{sec:cond:alpha} and~\ref{sec:towards:survey} are a dilation applied to a
  fixed model and, strictly, do not change the cosmology.
\item \emph{A single realization.}  The training data are based on realization 0.
  Except at low $k$, where the spectra are given by the propagator method, the emulator
  therefore inherits the sample variance of this realization, part of which cancels for
  mocks built on the same realization; Sec.~\ref{sec:cond:rea} tests the model on the
  other realizations.
\item \emph{Samples with few halos, and $\ell = 6$.}  For pairs of samples with few
  halos, the measurements are noisy and the residuals of the emulator scatter more widely
  (right column of Fig.~\ref{fig:emutest}), and the $\ell = 6$ network is reliable only at
  $k \gtrsim 0.1\hMpc$.  Neither affects the results (Appendix~\ref{app:emu}).
\end{enumerate}

\subsection{The galaxy power spectrum model}
\label{sec:model}

\subsubsection{The halo-model decomposition and the occupation}
\label{sec:model:pgg}

We divide the galaxy power spectrum into five terms according to whether the two galaxies of a pair are in the same
halo (central--satellite, satellite--satellite) or in different halos (central--central, central--satellite,
satellite--satellite),
\begin{equation}
  P_{\rm gg} = P^{1h} + P^{2h}
             = 2P^{1h}_{\rm cs} + P^{1h}_{\rm ss} + P^{2h}_{\rm cc} + 2P^{2h}_{\rm cs} + P^{2h}_{\rm ss},
  \label{eq:total}
\end{equation}
where the factors of two count the two orderings of a pair of unlike galaxies.  Each term is an integral over the halo
mass function ${\rm d}n/{\rm d}M$, of the same form as Eqs.~(20) and~(21) of Kobayashi et al.~\cite{Kobayashi+2020b}.
Here ${\rm d}n/{\rm d}M$ is measured from the halo catalog of realization 0, so the model
uses the same halos as the mocks, without fitting a mass function
(Appendix~\ref{app:impl}).
The occupation follows that of the mocks (Eqs.~(\ref{eq:ncen}) and~(\ref{eq:nsat}) in
Sec.~\ref{sec:mocks:hod}), with five parameters
$(\log_{10}M_{\rm min}, \sigma^2_{\log M}, \log_{10}M_1, \alpha, \kappa)$; in the fits we vary
$\sigma^2_{\log M}$ rather than $\sigma_{\log M}$.

The one-halo terms count pairs within a single halo.  They depend only on the mean
numbers of central--satellite and satellite--satellite pairs per halo,
$\langle N_{\rm sat}|M\rangle$ and $\langle N_{\rm sat}|M\rangle\lambda(M)$, and on the
Fourier transform $u(k|M)$ of the distribution of satellites, the truncated NFW profile of
the mocks (Sec.~\ref{sec:mocks:hod}), normalized to $u(k\to0|M) = 1$.
The random velocities of satellites suppress the clustering along the line of sight by a
Gaussian factor $e^{-q^2\mu^2}$, with
\begin{equation}
  q(k,M) = \frac{k\,\sigma_v(M)}{\sqrt2\,aH(z)} ,
  \label{eq:fog}
\end{equation}
where $\sigma_v$ is the velocity dispersion of Eq.~(\ref{eq:sigv}).
The one-halo terms are
\begin{align}
  P^{1h}_{\rm cs}(k,\mu) &= \frac{1}{\ngal^2}\int {\rm d}M\,\frac{{\rm d}n}{{\rm d}M}\,
     \langle N_{\rm sat}|M\rangle\,u(k|M)\,e^{-q^2\mu^2},
  \label{eq:p1hcs}\\
  P^{1h}_{\rm ss}(k,\mu) &= \frac{1}{\ngal^2}\int {\rm d}M\,\frac{{\rm d}n}{{\rm d}M}\,
     \langle N_{\rm sat}|M\rangle\,\lambda(M) \nonumber\\
     &\quad\times u^2(k|M)\,e^{-2q^2\mu^2}.
  \label{eq:p1hss}
\end{align}
Each satellite in a pair contributes one factor of $u$ and one of the exponential.
The central sits at the center of its halo and moves with it, so it contributes neither;
the bulk motion of the halo is common to both galaxies of a pair and cancels in the
one-halo terms.

The two-halo terms integrate the power spectrum $P_{hh}(k,\mu|M_1,M_2)$ between halos of
masses $M_1$ and $M_2$, weighted by the mean number of galaxies of each type in each halo,
\begin{equation}
  \begin{split}
  P^{2h}_{XY}(k,\mu) = \frac{1}{\ngal^2}
    &\int {\rm d}M_1\,\frac{{\rm d}n}{{\rm d}M_1}\,D^X(k,\mu|M_1)\\
    \times &\int {\rm d}M_2\,\frac{{\rm d}n}{{\rm d}M_2}\,D^Y(k,\mu|M_2)\\
    \times &\,P_{hh}(k,\mu|M_1,M_2),
  \end{split}
  \label{eq:p2h}
\end{equation}
where $XY = {\rm cc}, {\rm cs}, {\rm ss}$ and the weights of each halo are
\begin{equation*}
  D^{\rm c} = \langle N_{\rm cen}|M\rangle,
  \qquad
  D^{\rm s} = \langle N_{\rm sat}|M\rangle\,u(k|M)\,e^{-q^2\mu^2}.
\end{equation*}
For the satellites, the weight includes the profile and the suppression by their random
velocities.
From here on, a superscript, c or s, denotes the type of galaxy, and subscripts denote bins.
So far the occupation depends only on mass; Sec.~\ref{sec:model:ab} extends it to depend on
concentration.

The two-halo terms need $P_{hh}$ at fixed masses $M_1$ and $M_2$, which the emulator
does not return and which would be noisy if measured.
We therefore divide the range of mass into bins $I$.
The integral of $P_{hh}$ over two bins, weighted by the number densities of halos, is
exactly the weighted power spectrum between the two bins, Eq.~(\ref{eq:DDG}) without
thresholds in concentration,
$\int_I\!\int_J {\rm d}M_1\,{\rm d}M_2\,({\rm d}n/{\rm d}M_1)({\rm d}n/{\rm d}M_2)\,P_{hh}
 = \mathcal{P}_{I0,J0}$.
The only approximation is in the weights: within each bin, we replace $D^X(k,\mu|M)$ by its
mean per halo, $\overline{D}^X_I$.
For the occupation, this is the mean
\begin{equation*}
  \overline{W}^{\rm c}_I = \frac{\int_I {\rm d}M\,({\rm d}n/{\rm d}M)\,\langle N_{\rm cen}|M\rangle}{\int_I {\rm d}M\,({\rm d}n/{\rm d}M)}
\end{equation*}
and likewise $\overline{W}^{\rm s}_I$ with $\langle N_{\rm sat}|M\rangle$, while the
profile and the suppression of the satellites are evaluated at a representative mass
$\widetilde{M}_I$ of the bin, so that $\overline{D}^{\rm c}_I = \overline{W}^{\rm c}_I$ and
$\overline{D}^{\rm s}_I = \overline{W}^{\rm s}_I\,u(k|\widetilde{M}_I)\,
e^{-q^2(k,\widetilde{M}_I)\mu^2}$.
Equation~(\ref{eq:p2h}) then becomes
\begin{equation}
  P^{2h}_{XY} = \frac{1}{\ngal^2}\sum_{I,J} \overline{D}^X_I\,\mathcal{P}_{I0,J0}\,\overline{D}^Y_J .
  \label{eq:p2hbin}
\end{equation}
The emulator enters only through $\mathcal{P}_{I0,J0}$ (and, in
Sec.~\ref{sec:model:ab}, $\mathcal{P}_{I\alpha,J\beta}$), which does not depend on the
occupation parameters.
It is therefore computed once before the fits, and each step of a chain only multiplies it
by the weights, without calling the emulator.

Redshift-space distortions enter the model in two ways.
First, the anisotropy of the clustering of halos, caused by their motions, comes from the
emulator, which returns the multipoles of the power spectrum for each pair of threshold
samples.
The model recovers the dependence on $\mu$ by summing them with the Legendre polynomials
$\mathcal{L}_n$,
\begin{equation}
  \mathcal{P}_{I\alpha,J\beta}(k,\mu) = \sum_{n=0,2,4,6}\mathcal{P}^{(n)}_{I\alpha,J\beta}(k)\,\mathcal L_n(\mu),
  \label{eq:phhmu}
\end{equation}
where $\mathcal{P}^{(n)}_{I\alpha,J\beta}$ is obtained from the $n$-th multipole by the
differences of Eq.~(\ref{eq:DDG}).
Truncating the sum at $n = 6$ is the approximation of Eq.~(12) of Kobayashi et
al.~\cite{Kobayashi+2020b}.
No analytic model, such as the Kaiser formula, is used for the motions of halos; their
effect is taken entirely from the simulations.
Second, the random velocities of satellites within their halos enter through the factor
$e^{-q^2\mu^2}$ in the weight $D^{\rm s}$.
The galaxy power spectrum is computed on a grid in $\mu$ and projected onto multipoles at
the end,
\begin{equation}
  P_\ell(k) = (2\ell+1)\int_0^1 {\rm d}\mu\,\mathcal L_\ell(\mu)\,P_{\rm gg}(k,\mu),
  \label{eq:proj}
\end{equation}
using Gauss--Legendre quadrature with $16$ nodes on $0 \le \mu \le 1$.

The AP parameters describe the distortion of the clustering that arises when angles and
redshifts are converted to distances with a reference cosmology that differs from the true
one~\cite{Alcock_Paczynski1979}.
We define them as $\alpha_\perp \equiv D_{\rm A}(z)/D_{\rm A,ref}(z)$ and
$\alpha_\parallel \equiv H_{\rm ref}(z)/H(z)$, where $D_{\rm A}$ is the angular diameter
distance and the subscript ref denotes the reference cosmology.
A value above one means that the true distance is larger than the reference one.
For a wavevector with components $(k_{\perp,{\rm ref}}, k_{\parallel,{\rm ref}})$ in the
reference cosmology, we evaluate the model at $k_\perp = k_{\perp,{\rm ref}}/\alpha_\perp$
and $k_\parallel = k_{\parallel,{\rm ref}}/\alpha_\parallel$ and divide it by
$\alpha_\perp^2\alpha_\parallel$, the ratio of the true volume to the reference one.
Since the model is evaluated as a function of $(k, \mu)$ before the projection onto
multipoles, this transformation requires no further approximation.

The model also predicts the number density of galaxies from the same mass function and
occupation,
\begin{equation}
  \ngal = \int {\rm d}M\,\frac{{\rm d}n}{{\rm d}M}
    \left[\langle N_{\rm cen}|M\rangle + \langle N_{\rm sat}|M\rangle\right],
  \label{eq:ng}
\end{equation}
so it depends on the occupation parameters.
When the AP parameters are varied, the number density, like the power spectrum, is
converted to the reference cosmology before it is compared with the data.
Since the number of galaxies is fixed and the true volume is $\alpha_\perp^2\alpha_\parallel$
times the reference one, $n_{\rm g,ref} = \alpha_\perp^2\alpha_\parallel\,\ngal$; the split
number densities of Sec.~\ref{sec:model:win} are multiplied by the same factor.

\subsubsection{Assembly bias in the occupation}
\label{sec:model:ab}

We introduce assembly bias through a dependence of the central occupation on
concentration at fixed mass,
\begin{equation}
  N_{\rm cen}(M,c) = \Phi\!\left[\frac{\log_{10}\{c_q(M)/c\}}{\sab}\right].
  \label{eq:occ}
\end{equation}
where $\Phi$ is the standard normal cumulative distribution function and $\sab$ is a
width in $\log_{10}c$ (in dex).
At each mass, $N_{\rm cen} = 1/2$ at the threshold $c_q(M)$ (dots in
Fig.~\ref{fig:occ}b): halos with lower concentration host a central with a probability
above one half, and those with higher concentration with a probability below one half, so
centrals go preferentially to halos of low concentration.
We determine $c_q(M)$ by requiring the mean occupation at fixed mass to be unchanged,
\begin{equation}
  \int {\rm d}\log_{10}c\;p(\log_{10}c\,|\,M)\,
    \Phi\!\left[\frac{\log_{10}\{c_q(M)/c\}}{\sab}\right] = \langle N_{\rm cen}|M\rangle ,
  \label{eq:qdef}
\end{equation}
where $p(\log_{10}c\,|\,M)$ is the distribution of $\log_{10}c$ at fixed mass, measured from the catalog; we solve
it numerically in narrow bins of mass and concentration (Appendix~\ref{app:impl}).

For $\sab \to 0$ the occupation becomes a sharp step at $c = c_q(M)$; for
$\sab \to \infty$, $N_{\rm cen} \to \langle N_{\rm cen}|M\rangle$ and there is no assembly
bias.
So that the absence of assembly bias corresponds to a finite value, we also express its
strength by $\varepsilon \equiv 1/\sab$, for which $\varepsilon = 0$ means no assembly bias
(Sec.~\ref{sec:res:nogo}).
Since $c_q$ depends on the occupation parameters through Eq.~(\ref{eq:qdef}), we solve
for it at every point of the parameter space, so the dependence on concentration is set by
$\sab$ together with the five occupation parameters.
Satellites reside only in halos with a central, so their mean number
$N_{\rm cen}(M,c)\,\lambda(M)$ inherits this dependence, while $\lambda(M)$ itself is
unchanged.

When the occupation depends on concentration, the integral of Eq.~(\ref{eq:p2h}) extends over $(M, c)$,
\begin{align}
  P^{2h}_{XY} = \frac{1}{\ngal^2}
    &\int {\rm d}M_1\int {\rm d}\log_{10}c_1\,\frac{{\rm d}n}{{\rm d}M_1}\,p(\log_{10}c_1|M_1)
    \nonumber\\
    \times &\,D^X(M_1,c_1)\int {\rm d}M_2\int {\rm d}\log_{10}c_2\,\frac{{\rm d}n}{{\rm d}M_2}
    \nonumber\\
    \times &\,p(\log_{10}c_2|M_2)\,D^Y(M_2,c_2)
    \nonumber\\
    \times &\,P_{hh}(k,\mu|M_1,c_1;M_2,c_2),
  \label{eq:p2hMc}
\end{align}
with the weights $D^{\rm c} = N_{\rm cen}(M,c)$ and $D^{\rm s} = N_{\rm cen}(M,c)\,\lambda(M)\,u(k|M)\,e^{-q^2\mu^2}$.
We divide mass into bins as in Sec.~\ref{sec:model:pgg}.
Within a bin, however, the weights cannot be replaced by their mean over concentration: the
occupation varies strongly with concentration, and so does the clustering of the halos, and
it is the correlation between the two that produces the assembly bias of the galaxies.
We therefore keep the dependence on concentration within each bin.
Since the emulator returns the clustering only of subsamples above concentration thresholds
$c_{I\alpha}$, we place five thresholds in each mass bin, at the $1$, $4$, $12$, $30$ and
$55$ percent points of its concentration distribution counted from low concentration, where
the centrals go, and interpolate between them as nodes (Eq.~(\ref{eq:spline})).
We chose these positions by the goodness of fit of the model at the input parameters to the
abr010 mock (Sec.~\ref{sec:cond:forms}); adding a node or changing the interpolation
changes the response of the model to the assembly bias at $k \leq 0.5\hMpc$ by up to
$\num{model:node:dR}$ percent.

To interpolate between the thresholds, we label the concentration within bin $I$ by
$t$, the fraction of the halos of the bin above a given concentration: $t = 1$ includes the
whole bin, and $t = 0$ none of it.
The thresholds sit at $t_{I\alpha}$, with $t_{I0} = 1$, and we write $H_I(t)$ for the field
of Eq.~(\ref{eq:shell}) as a function of $t$, so that $H_I(t_{I\alpha}) = H_{I\alpha}$
and $H_I(0) = 0$.
Between these nodes we interpolate the field with a natural cubic spline,
\begin{equation}
  H_I(t) \simeq \sum_\alpha \phi_{I\alpha}(t)\,H_{I\alpha},
  \label{eq:spline}
\end{equation}
where $\phi_{I\alpha}(t)$ are its cardinal basis functions, each equal to one at its own
node $t_{I\alpha}$ and zero at the other nodes and at $t = 0$.
The halos of bin $I$ in a narrow interval $j$ of concentration, between $t_{Ij}$ and
$t_{I,j+1}$, then have the field $H_I(t_{Ij}) - H_I(t_{I,j+1})$, a linear combination of the
$H_{I\alpha}$ with coefficients $\phi_{I\alpha}(t_{Ij}) - \phi_{I\alpha}(t_{I,j+1})$ that do
not depend on the parameters.
Weighting each interval by the mean occupation of its halos and summing over the intervals
gives the field of the centrals in the bin,
\begin{align}
  \delta^{\rm c}_I &= \sum_\alpha C^{\rm c}_{I\alpha}\,H_{I\alpha},
  \nonumber\\
  C^{\rm c}_{I\alpha} &= \sum_j \omega^{\rm c}_{Ij}\left[\phi_{I\alpha}(t_{Ij}) - \phi_{I\alpha}(t_{I,j+1})\right],
  \label{eq:Ceff}
\end{align}
where $\omega^{\rm c}_{Ij}$ is the mean occupation of a halo in interval $j$,

\begin{equation*}
  \omega^{\rm c}_{Ij} = \frac{\int_I {\rm d}M\,({\rm d}n/{\rm d}M)\int_j {\rm d}\log_{10}c\;p(\log_{10}c\,|\,M)\,N_{\rm cen}(M,c)}
    {\int_I {\rm d}M\,({\rm d}n/{\rm d}M)\int_j {\rm d}\log_{10}c\;p(\log_{10}c\,|\,M)} .
\end{equation*}  The satellite weights $C^{\rm s}_{I\alpha}$ follow in the
same way with $N_{\rm cen}\lambda$ in place of $N_{\rm cen}$.  Equation~(\ref{eq:p2hMc}) becomes
\begin{equation}
  P^{2h}_{XY} = \frac{1}{\ngal^2}\sum_{I,J}\sum_{\alpha,\beta}
    \overline{D}^X_{I\alpha}\,\mathcal{P}_{I\alpha,J\beta}\,\overline{D}^Y_{J\beta},
  \label{eq:p2hab}
\end{equation}
with $\overline{D}^{\rm c}_{I\alpha} = C^{\rm c}_{I\alpha}$ and
$\overline{D}^{\rm s}_{I\alpha} = C^{\rm s}_{I\alpha}\,u(k|\widetilde{M}_I)\,e^{-q^2\mu^2}$.
Only the weights $C_{I\alpha}$ depend on the parameters; the emulator enters through
$\mathcal{P}_{I\alpha,J\beta}$, which is computed once.

Without assembly bias, $\omega$ does not depend on $j$, the bracket in
Eq.~(\ref{eq:Ceff}) sums to $\phi_{I\alpha}(1) - \phi_{I\alpha}(0) = \delta_{\alpha0}$,
and Eq.~(\ref{eq:p2hbin}) is recovered.
With piecewise linear $\phi_{I\alpha}$, the halos between two adjacent nodes would enter as a
single subsample with their mean occupation; this is equivalent to a step function in
concentration, as used in much of the literature (Sec.~\ref{sec:cond:forms}).

The distribution of satellites does not depend on concentration, in the model or in the
mocks, so the one-halo terms depend only on the mean numbers of pairs at fixed mass, which
by Eq.~(\ref{eq:qdef}) are unchanged by assembly bias.
In the main result, the model therefore has six parameters: the five occupation parameters
and $\sab$; some fits in Secs.~\ref{sec:cond} and~\ref{sec:towards:survey} add the AP
parameters or $\Delta\sigma^2_{\rm 2h}$.

\subsubsection{Number densities split by host mass}
\label{sec:model:win}

\begin{figure}
\centering
\includegraphics[width=\columnwidth]{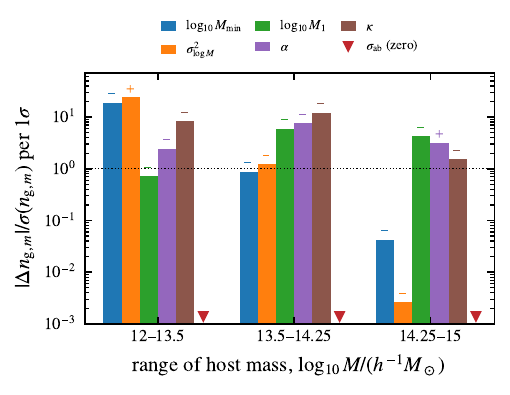}
\caption{The response of the split number densities to the parameters.  For each of
the three ranges of host mass, each bar is the absolute change of the model's
$n_{{\rm g},m}$ when a single parameter is raised from its input value by the $1\sigma$
width of its posterior in the main result (Sec.~\ref{sec:res:main}), in units of the
uncertainty of that number density; the axis is logarithmic.  The sign (+ or $-$)
above each bar is the sign of the change, and the dotted line marks $1\sigma$.  The
triangles mark $\sab$, whose response is zero; they are drawn at the lower edge.}
\label{fig:window}
\end{figure}

Equation~(\ref{eq:qdef}) keeps the mean number of centrals unchanged at every mass, not
only in total, and since $\langle N_{\rm sat}|M\rangle = \langle N_{\rm cen}|M\rangle\lambda(M)$,
the same holds for the satellites.
The number density of galaxies whose host mass lies in a range $\mathcal{M}_m$,
\begin{equation}
  n_{{\rm g},m} = \int_{\mathcal{M}_m} {\rm d}M\,\frac{{\rm d}n}{{\rm d}M}
    \left[\langle N_{\rm cen}|M\rangle + \langle N_{\rm sat}|M\rangle\right],
  \label{eq:ngwin}
\end{equation}
therefore does not depend on $\sab$, both in the mocks and in the model, where
Eq.~(\ref{eq:qdef}) is solved to a precision far below the uncertainties of the
number densities.
Each of the five occupation parameters, on the other hand, changes how galaxies are
distributed over host mass, so the number densities split by host mass carry no signal of
assembly bias and, with the AP parameters fixed, constrain only the occupation.
We use three ranges, with edges at $\log_{10}[M/(h^{-1}M_\odot)] = 12$, $13.5$, $14.25$, and
$15$, and call $n_{{\rm g},m}$ ($m = 1$, $2$, $3$) the split number densities.
The three ranges are sensitive to different parameters (Fig.~\ref{fig:window}): the
lowest mostly to the occupation of the centrals, $\log_{10}M_{\rm min}$ and
$\sigma^2_{\log M}$, and the two higher mostly to that of the satellites, $\log_{10}M_1$,
$\alpha$, and $\kappa$.

The mass of the host halo cannot be observed directly, and we do not propose this split
as a measurement.
The split number densities are a tool for asking what the power spectrum can deliver once
the occupation is fixed by information that is insensitive to assembly bias;
Sec.~\ref{sec:concl} discusses observable substitutes.

\section{Results}
\label{sec:results}

\subsection{Recovery of the assembly bias}
\label{sec:res}

In this section we fit the model of Sec.~\ref{sec:model} to the mocks of
Sec.~\ref{sec:mocks} and address the first question of Sec.~\ref{sec:intro}:
whether the strength of the assembly bias can be estimated together with the HOD from the
monopole, the quadrupole, and the number density.
We first compare the model with the mocks at the input parameters and check that the HOD is
recovered for the mock without assembly bias (Sec.~\ref{sec:res:valid}).
We then ask (1) how the goodness of fit, the HOD, and the AP parameters respond when
assembly bias is ignored in the model (Sec.~\ref{sec:res:hodbias}); (2) whether the
monopole, the quadrupole, and the total number density determine $\sab$ in the model with
assembly bias and (3) what the split number densities add (Sec.~\ref{sec:res:fit});
and (4) what sets the usable range of wavenumbers (Sec.~\ref{sec:res:scale}).
Unless stated otherwise, the data are one occupation seed of a mock, with $P_0$ and $P_2$ to
$\kmax = 0.5\hMpc$, and the AP parameters are fixed at unity, their true values, since the
reference cosmology of the mocks is that of the simulation.
Central values and uncertainties follow the conventions of Sec.~\ref{sec:data}.

\subsubsection{The model and the mocks at the input parameters}
\label{sec:res:valid}

\begin{figure*}
\centering
\includegraphics[width=0.9\textwidth]{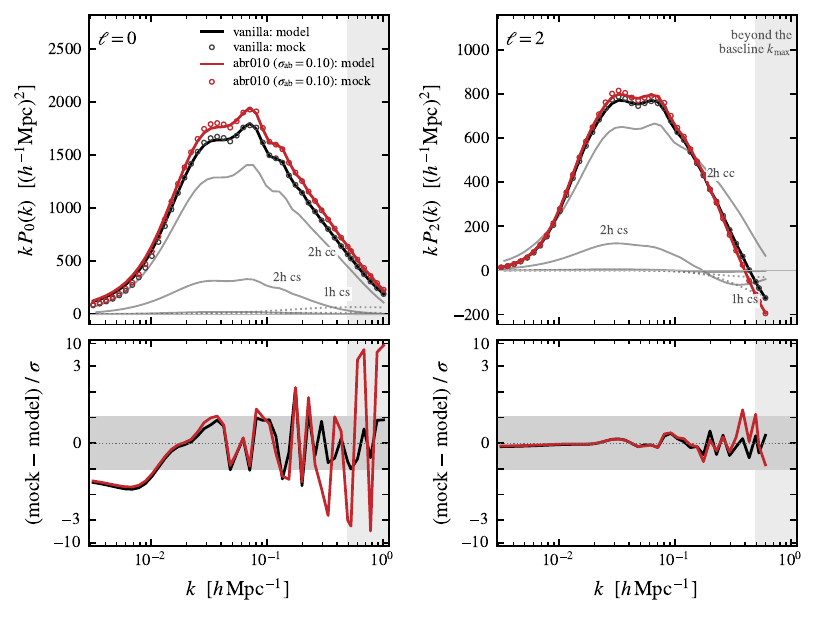}
\caption{The model and the mocks at the input parameters; nothing is fitted.  Left: $P_0$;
right: $P_2$.  \emph{Top:} $kP_\ell$ of the model (lines) and the mean of $100$ occupation
seeds of the mock (circles), for vanilla (black) and abr010 (red; the model has
$\sab = 0.10$); the two mocks have the same occupation parameters.  The thin gray lines
are the five terms of the vanilla model, with the two-halo terms solid and the one-halo
terms dotted (the central--satellite terms include their factor of two).  \emph{Bottom:}
mock minus model in units of the uncertainty of a single mock (gray band: $\pm1\sigma$;
the axis is linear within $\pm3$ and logarithmic beyond).  The shaded range is beyond the
baseline $\kmax$; there the points are those of the fit with $P_0$ to $k = 1\hMpc$ and
$P_2$ to $0.6\hMpc$, and elsewhere those of the baseline.}
\label{fig:truth}
\end{figure*}

We first compare the model with the mock without assembly bias (vanilla) at the input
parameters of the mock (Fig.~\ref{fig:truth}).
For $k \leq 0.5\hMpc$, the mean over the $100$ occupation seeds differs from the model by at
most $\num{valid:base:v0}\sigma$ in the monopole (at $k = \num{thesis:truth:kv}\hMpc$) and
$\num{valid:base:v2}\sigma$ in the quadrupole, where $\sigma$ is the uncertainty of a single
mock.
Below $k = 0.05\hMpc$, the difference arises mainly from the sample variance of the single
realization of the halos shared by the $100$ seeds, rather than from the model
(Appendices~\ref{app:cov} and~\ref{app:impl}).
In particular, the monopole points below zero at $k < 0.02\hMpc$ form a single coherent
fluctuation: adjacent points there are strongly correlated (Sec.~\ref{sec:data}), and
the sign of the difference changes from one realization of the halos to another
(Appendix~\ref{app:cov}).

Next we fit the five occupation parameters to one seed of the same mock.
As in the main result (Sec.~\ref{sec:res:main}), the data are $P_0$, $P_2$, and the
three split number densities.
All five parameters are recovered to within $\num{valid:hod5:max}\sigma$ of their inputs,
and the minimum $\chi^2$ is $\num{valid:hod5:chi2}$ for $\num{valid:hod5:ndata}$ data points.
When $P_0$ and $P_2$ are fitted alone, without any number density, the parameters are also
recovered to within $1\sigma$, both at the baseline $\kmax$ and with $P_0$ to $k = 1\hMpc$
and $P_2$ to $0.6\hMpc$.

Since abr010 and vanilla share the occupation parameters, the difference between the red
and black points and lines in Fig.~\ref{fig:truth} shows the effect of the assembly
bias on the spectra; the red lines are the model of Sec.~\ref{sec:model:ab} at
$\sab = 0.10$.
The assembly bias raises the monopole at every scale, by $\num{valid:abfx:min}$ percent at
the largest scales and by more toward smaller scales, up to $\num{valid:abfx:max}$ percent at
$k \leq 0.5\hMpc$.
At $k < 0.1\hMpc$ the quadrupole rises by about half as much in fractional terms, as linear
theory~\cite{Kaiser1987} predicts when the large-scale bias of the galaxies increases while
their velocities do not change.
Because the assembly bias leaves the one-halo terms unchanged (Sec.~\ref{sec:model:ab}),
the change comes from the two-halo terms, which make up most of both multipoles (gray lines).

The model reproduces this change: for $k \leq 0.5\hMpc$ the mock and the model differ by
at most $\num{valid:base:a0}\sigma$ in the monopole (at the last point,
$k = \num{thesis:truth:ka}\hMpc$) and $\num{valid:base:a2}\sigma$ in the quadrupole, and
below $k = 0.1\hMpc$ the difference is the same as for vanilla.
Beyond $k = 0.5\hMpc$, the difference in the monopole is at most $\num{valid:ab:relhi}$
percent, but it reaches $\num{valid:ab:hi}\sigma$ of a single mock because the data are more
precise there; for vanilla it is at most $\num{thesis:truth:hiv}\sigma$ at
$0.5 < k \lesssim 1\hMpc$.
This difference between the model and abr010 is present in a single seed as well, and it
limits the usable range of $k$ (Sec.~\ref{sec:res:scale}).

\subsubsection{Ignoring assembly bias}
\label{sec:res:hodbias}

We first fit abr010 with the model without assembly bias.
The data are $P_0$, $P_2$, and the total number density, and, as in an analysis of real
data, the AP parameters $\alpha_\perp$ and $\alpha_\parallel$ are also free; the two fits in
this paragraph are the only ones in this section that do not fix them.
The $\chi^2$ at the MAP is $\num{hodbias:ap:chi2map}$ for $\num{hodbias:ap:ndata}$ data
points, while the model with assembly bias reaches $\num{hodbias:f0:chi2map}$; a difference of
$\num{hodbias:dchi2map}$ for one additional parameter ($\varepsilon$) is small, so $\chi^2$
does not reveal the assembly bias.
The recovered occupation, however, is far from the input: $\log_{10}M_{\rm min}$ and
$\sigma^2_{\log M}$ are shifted from their input values by $\num{hodbias:ap:lmin}\sigma$
and $\num{hodbias:ap:sig2}\sigma$.
Since the occupation of the mock without assembly bias is recovered
(Sec.~\ref{sec:res:valid}), these shifts are caused by the assembly bias, not by the
model or the covariance.
Lowering $M_{\rm min}$ adds centrals to low-mass halos, while reducing
$\sigma_{\log M}$ removes them from halos below $M_{\rm min}$; together, the two keep the
number of centrals fixed but change how the centrals are distributed over halo mass, and
hence their large-scale bias.
In this way the occupation mimics the increase in amplitude that the assembly bias
produces; Kobayashi et al.~\cite{Kobayashi+2022} find a similar shift in
$\sigma_{\log M}$ when they fit mocks with assembly bias with an occupation that depends
only on mass.

The AP parameters fitted at the same time are nevertheless unbiased: $\alpha_\perp$ and
$\alpha_\parallel$ are shifted from unity by only $\num{hodbias:ap:aperp}\sigma$ and
$\num{hodbias:ap:apara}\sigma$.
Since the emulator cannot vary the cosmology, the AP parameters are the only cosmological
quantities that this paper examines (Secs.~\ref{sec:cond:alpha}
and~\ref{sec:towards:survey}).

When the total number density is replaced by the three split number densities (with the
AP parameters fixed), this silent bias becomes a visible failure: the same model can no
longer fit the data.
The minimum $\chi^2$ is $\num{hodbias:win:chi2}$ for $\num{valid:hod5:ndata}$ data points,
against $\num{valid:hod5:chi2}$ for the mock without assembly bias, and the occupation
parameters move far from their inputs.
The lower and sharper threshold that imitated the assembly bias puts galaxies into
different ranges of host mass than the mock does, and the split number densities, which do
not respond to the assembly bias of the mock (Sec.~\ref{sec:model:win}), measure this
difference directly.
Earlier studies with mocks with assembly bias have also found that a good $\chi^2$ does not
guarantee a correct occupation.
With an occupation that depends only on mass, all but one of the mocks of Zentner et
al.~\cite{Zentner+2014} pass a $\chi^2$ test in the projected correlation function, and in
the redshift-space multipoles the occupation absorbs the assembly bias (Kobayashi et
al.~\cite{Kobayashi+2022}; Sec.~\ref{sec:intro}).
Both works also find that the fitted occupation shifts from its input; here the split number
densities make this shift visible.

\subsubsection{Fitting the strength of the assembly bias}
\label{sec:res:fit}

We now fit abr010 with the model that includes assembly bias
(Sec.~\ref{sec:model:ab}), estimating $\sab$ together with the occupation.
We use three data sets: $P_0$ and $P_2$ alone; $P_0$ and $P_2$ with the total number
density; and $P_0$ and $P_2$ with the three split number densities.
The first corresponds to many full-shape analyses, which use the multipoles without the
number density (for example Kobayashi et al.~\cite{Kobayashi+2022}, who also include
$P_4$).
The difficulty in estimating $\sab$ is not that its signal is small: the assembly bias
changes the monopole by $\num{valid:abfx:min}$--$\num{valid:abfx:max}$ percent
(Sec.~\ref{sec:res:valid}).
It is that the occupation can reproduce most of this change.
To quantify this, we split the change of the model, $\Delta\mathbf m$, into the part that a
linear change of the five occupation parameters can produce and the remainder,
$\Delta\mathbf m_\perp$ (Appendix~\ref{app:impl}).
Measured with the covariance of the baseline data vector, $|\Delta\mathbf m_\perp|$ is only
$\num{nogoF:k05:surv:none}$ percent of $|\Delta\mathbf m|$ for the power spectrum alone and
$\num{nogoF:k05:surv:ng}$ percent with the total number density.
It is similarly small in every range of $k$, so no range of scales gives the assembly bias a
shape of its own.

\begin{figure}
\centering
\includegraphics[width=\columnwidth]{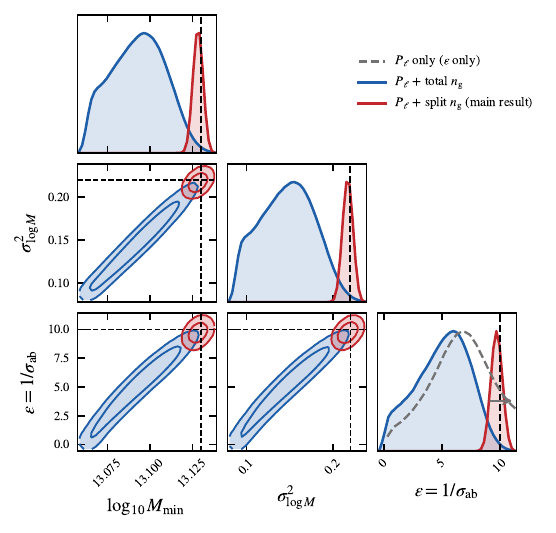}
\caption{The effect of the split number densities on the posterior.  Posteriors of
$\log_{10}M_{\rm min}$, $\sigma^2_{\log M}$, and $\varepsilon = 1/\sab$ from the fits of
$P_0$ and $P_2$ with the total number density (blue) and with the split number densities
(red; the main result), marginalized over the other parameters (68 and 95 percent
contours; dashed lines mark the inputs).  The diagonal panel of $\varepsilon$ also shows
the one-dimensional posterior for the power spectrum alone (gray dashed), whose upper tail
continues beyond the frame (arrow).}
\label{fig:windowcorner}
\end{figure}

\label{sec:res:nogo}
Without the split number densities, neither data set determines whether there is
assembly bias (the full results are listed in Appendix~\ref{app:post}).
We vary $\varepsilon$ (Sec.~\ref{sec:model:ab}) with a flat prior, so that the absence
of assembly bias, $\varepsilon = 0$, lies at the lower edge of the prior; the input is
$\varepsilon = 10$.
For the power spectrum alone,
$\varepsilon = \num{nogo:p:eps:med}^{\num{nogo:p:eps:hi}}_{\num{nogo:p:eps:lo}}$: the
interval contains the input, but the upper tail is long (Fig.~\ref{fig:windowcorner},
diagonal; the tail depends on the upper bound of the prior, $\varepsilon \leq 50$).
The profile likelihood does not rise by $\Delta\chi^2 = 1$ at large $\varepsilon$, so no
upper bound is obtained, and it disfavors $\varepsilon = 0$ by only
$\Delta\chi^2 = \num{nogo:p:dchi0}$ (about $1.5\sigma$).
With the total number density,
$\varepsilon = \num{nogo:ng:eps:med}^{\num{nogo:ng:eps:hi}}_{\num{nogo:ng:eps:lo}}$, which is
$\num{nogo:ng:eps:fzero}\sigma$ from zero, and $\varepsilon = 0$ is disfavored by only
$\Delta\chi^2 = \num{nogo:ng:dchi0}$ (about $1.2\sigma$).
The total number density narrows the interval, but around a weaker assembly bias, about
half the input strength; the occupation accounts for the rest of the signal.
In both fits the occupation parameters move by no more than about $2\sigma$ from their
inputs, much less than when the assembly bias is ignored (up to
$\num{al:n0:hodmax}\sigma$).

\label{sec:res:main}
When the total number density is replaced by the three split number densities, both
$\sab$ and the occupation are recovered; this is the main result of the paper.
Fitting the five occupation parameters and $\sab$ together to one seed of abr010, a mock
whose assembly bias varies continuously with concentration, gives
$\sab = \num{main:sab:med}^{\num{main:sab:hi}}_{\num{main:sab:lo}}$,
$\num{main:sab:ftruth}\sigma$ from the input $0.10$, an offset comparable to the scatter
among seeds.
Every occupation parameter is recovered to within $\num{main:hodmax}\sigma$ of its input,
and the minimum $\chi^2$ is $\num{main:chi2}$ for $\num{main:ndata}$ data points.
With the split number densities, the posterior of $\varepsilon$ is tightly concentrated
around the input (Fig.~\ref{fig:windowcorner}).
We refer to this fit as the main result.
It is obtained for the range of scales of Sec.~\ref{sec:res:scale}, with the
realization of the halos, the AP parameters, and the form of the assembly bias fixed;
Sec.~\ref{sec:cond} relaxes these conditions.

The split number densities help because they do not change with $\sab$
(Sec.~\ref{sec:model:win}) but are very sensitive to the occupation: changing any one
occupation parameter by its $1\sigma$ uncertainty in the main result changes at least one
of them by $\num{win:resp:minmax}\sigma$ or more (Fig.~\ref{fig:window}).
They therefore fix the occupation without telling anything about the assembly bias.
Once the occupation is fixed, it can no longer imitate the assembly bias, and a larger part
of the signal can be told apart from a change of the occupation:
$|\Delta\mathbf m_\perp|/|\Delta\mathbf m|$ rises from $\num{nogoF:k05:surv:ng}$ to
$\num{nogoF:k05:surv:win}$ percent.
The degeneracy between $\sab$ and the occupation is still there, and their correlations
remain strong (Appendix~\ref{app:post}), but the split number densities stop the fit
from sliding along it.
Figure~\ref{fig:windowcorner} shows this: with the total number density, the posterior
stretches along a line in $\varepsilon$, $\log_{10}M_{\rm min}$, and $\sigma^2_{\log M}$,
and with the split number densities it shrinks to a small region on that line, at the
input.
Note that $\sab$ is still measured from the power spectrum, not from the number densities;
the result therefore depends on how well the model reproduces the mock
(Sec.~\ref{sec:res:valid}).

\subsubsection{The range of scales}
\label{sec:res:scale}

Extending the fit of Sec.~\ref{sec:res:main} to $P_0$ at $\kmax = 1\hMpc$ and $P_2$ at $0.6\hMpc$, with
everything else unchanged, returns $\sab = \num{scale:k101:sab:med}$,
$\num{scale:k101:sab:ftruth}\sigma$ from the input, and moves the occupation parameters by up to
$\num{scale:k101:hodmax}\sigma$: $\sab$ and the occupation absorb the difference between model and mock at
$k > 0.5\hMpc$ (Sec.~\ref{sec:res:valid}).  Enlarging the covariance instead does not help.  With a term of one percent of $P_0$ added to each multipole,
correlated in $k$ over a width of $0.1\hMpc$ (Appendix~\ref{app:impl}), the fit to $\kmax = 1\hMpc$ gives
$\sab = \num{scale:te:sab:med}$, $\num{scale:te:sab:ftruth}\sigma$ from
the input, with the occupation up to $\num{scale:te:hodmax}\sigma$ away: the difference between model and mock has a
definite shape in $k$, which the parameters can follow.

\begin{figure*}
\centering
\includegraphics[width=\textwidth]{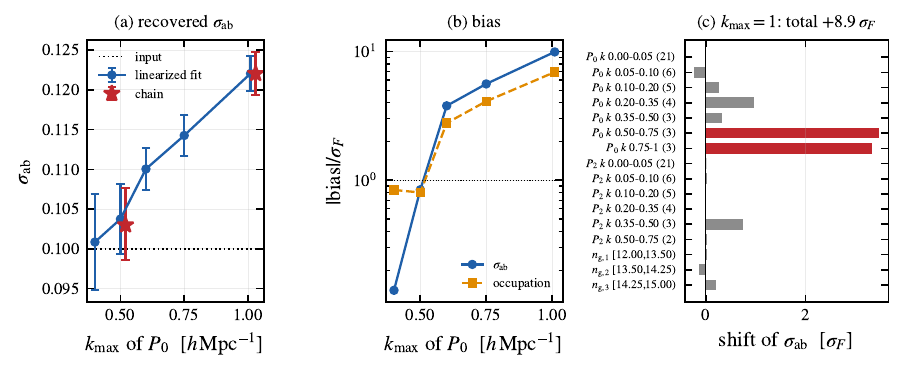}
\caption{Dependence of the fit to abr010 on $\kmax$.  \emph{(a)} $\sab$ from the model linearized about the input
parameters and iterated to convergence (circles, with the Fisher uncertainty), and from the two chains of the text
(stars).  The quadrupole is cut at $0.6\hMpc$ at most.  \emph{(b)} For the fit of (a), the bias of $\sab$ and the largest
bias of the occupation parameters, in units of the Fisher uncertainties.  \emph{(c)} For $\kmax = 1\hMpc$, the shift of
$\sab$ by the first step, split by range of $k$ (number of points in parentheses) and by split number density.  Red: $P_0$ at
$k \geq 0.5\hMpc$.}
\label{fig:kmax}
\end{figure*}

To see which data produce the bias, we split a single Gauss--Newton step from the input into a sum over the data points
(Appendix~\ref{app:impl}).  In units of the Fisher uncertainty $\sigma_F$,
$\num{scale:band:p0hi}$ of the total shift of $\sab$, $\num{scale:band:tot}$ at $\kmax = 1\hMpc$, comes from $P_0$ at
$k \geq 0.5\hMpc$ (Fig.~\ref{fig:kmax}c); none of the other ranges of $P_0$ and $P_2$ and none of the split number densities
contributes as much as $1\sigma_F$.  With $P_0$ cut at $\kmax$, $P_2$ at the smaller of $\kmax$ and $0.6\hMpc$, and
the linearized fit iterated to its minimum (Fig.~\ref{fig:kmax}a), $\sab$ rises steadily with $\kmax$: the fitted assembly bias becomes
weaker as smaller scales are added, and the two chains (stars) agree with the linearized fit.  The bias of $\sab$ is
$\num{scale:gnconv:k05}$ at $\kmax = 0.5\hMpc$ and $\num{scale:gnconv:k06}$ at $0.6\hMpc$ (Fig.~\ref{fig:kmax}b), and
that of the occupation jumps at the same place.  The baseline is the largest cut at which the bias of $\sab$ stays
below its uncertainty.  The usable range of $k$ is set by the accuracy of the model,
not by the data.

\subsection{Conditions of the recovery}
\label{sec:cond}

\begin{figure}
\centering
\includegraphics[width=\columnwidth]{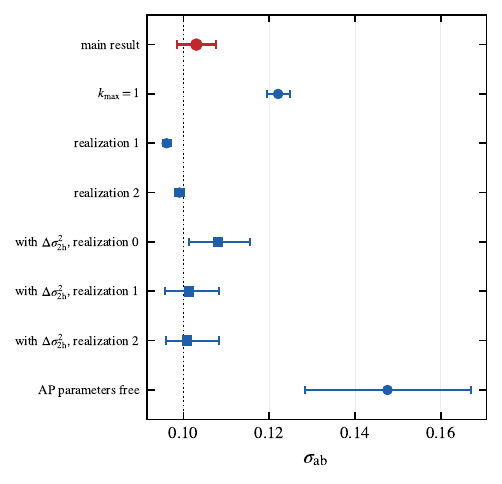}
\caption{$\sab$ from the main result and from fits that change one condition (median and 16th--84th percentiles; the
dotted line is the input $0.10$).  From the top: the main result (red); $\kmax = 1\hMpc$ for $P_0$ and $0.6\hMpc$ for
$P_2$ (Sec.~\ref{sec:res:scale}); realizations 1 and 2; realizations 0, 1 and 2 with the velocity parameter
$\Delta\sigma^2_{\rm 2h}$ (squares); the AP parameters free as well.
Each row is a fit to one occupation seed.}
\label{fig:conditions}
\end{figure}

This section and the next address the second question of Sec.~\ref{sec:intro}.
In this section we change, one at a time, the realization of the halos, the AP parameters and the form of the assembly bias, which were fixed in the main result (Sec.~\ref{sec:res:main}).
The fits for which $\sab$ has an input value are collected with the main result in Fig.~\ref{fig:conditions} (the row with the wider range of scales is the result of Sec.~\ref{sec:res:scale}).
Mocks with assembly bias of another form have no input value of $\sab$, and are compared below through a different quantity.

\subsubsection{Realizations}
\label{sec:cond:rea}

The main fit does not hold outside realization 0, from which the model was built (Sec.~\ref{sec:emu}), and the cause is not the assembly
bias.  The same fit as the main result, applied to abr010 on realizations
1 and 2, moves the occupation up to $\num{rea:n2:hodmax}\sigma$ from its inputs and returns $\sab$ below its input on both
(Fig.~\ref{fig:conditions} and Table~\ref{tab:rea}).  The mock without assembly bias fails in the same way: fitted on realization 1 with the
same model, it places $\varepsilon$ at $\num{rea:vn1:eps:fzero}\sigma$ from zero and moves the occupation away from its
inputs as well (Table~\ref{tab:rea}).  The model reports assembly bias where there is none, a false
positive, so the cause lies outside the assembly bias.

The difference between the realizations lies in the velocities of the halos, and one degree of freedom for them
recovers the fit on all three.  The difference appears mainly in the central--central two-halo term in redshift
space, and the pairwise velocity dispersion of the halos is higher on realizations 1 and 2 by
$\num{rea:vel:s12:r1:lo}$--$\num{rea:vel:s12:r2:hi}$ percent.  The model inherits the velocities of realization 0 through the emulator, and no parameter of the occupation can
change them.
We therefore add one degree of freedom, a factor
\begin{equation}
  \exp\left(-\tfrac{1}{2}\,k^2\mu^2\,\Delta\sigma^2_{\rm 2h}\right)
  \label{eq:dsig}
\end{equation}
on the two-halo terms of Eq.~(\ref{eq:total}), with $\Delta\sigma^2_{\rm 2h} = 0$ the emulator as trained and a flat
prior on $|\Delta\sigma^2_{\rm 2h}| \leq 2\,(h^{-1}{\rm Mpc})^2$.  With it (squares in Fig.~\ref{fig:conditions}), for abr010 $\sab$ is recovered on all three
realizations to within $\num{rea:dsig:sab:max}\sigma$ of the input and the occupation stays within
$\num{rea:d2:hodmax}\sigma$; for the mock without assembly bias $\varepsilon$ is within $\num{rea:vd1:eps:fzero}\sigma$ of zero on all three.  $\Delta\sigma^2_{\rm 2h}$ is consistent with zero on
realization 0 and grows from realization 1 to 2, in the same order for both mocks.

On realization 0, however, where there is no difference in the velocities to absorb, $\Delta\sigma^2_{\rm 2h}$ moves the center of $\sab$ from
$\num{main:sab:ftruth}\sigma$ to $\num{rea:d0:sab:ftruth}\sigma$, and it absorbs part of the residual of the
assembly-bias model as well.  We therefore keep it out of the main result, and treat it as the freedom that a fit needs when the data come
from a realization other than the one from which the model was built.  Because $\Delta\sigma^2_{\rm 2h}$ also absorbs other residuals,
$\chi^2$ cannot be compared between realizations, and we compare the realizations through their parameters (the values are
listed in Appendix~\ref{app:post}).

\subsubsection{The Alcock--Paczy\'nski test}
\label{sec:cond:alpha}

With the AP parameters $\alpha_\perp$ and $\alpha_\parallel$ free as well and only the total number density, the
assembly bias does no harm to them: ignoring it does not bias them, and marginalizing over it does not widen their
uncertainties.  The shape of the spectrum and the growth rate are held fixed, so the uncertainties of $\alpha$
are conditional and are not a forecast for a survey.  When the fit of Sec.~\ref{sec:res:hodbias} (the model
without assembly bias) is repeated on the three realizations of abr010, without and with $\Delta\sigma^2_{\rm 2h}$
(six fits; values in Appendix~\ref{app:post}), the occupation is again far from its inputs, but all twelve
values of $\alpha_\perp$ and $\alpha_\parallel$ are within two standard deviations of unity, the farthest at $\num{al:d2:perp:ft}\sigma$.  With the
model with assembly bias and $\varepsilon$ free, the uncertainties on realization 0 are $\num{al:f0:perp:err}$ and
$\num{al:f0:para:err}$ percent, the same as the $\num{al:n0:perp:err}$ and $\num{al:n0:para:err}$ percent of the model
without assembly bias, and both AP parameters are within one standard deviation of unity, although the assembly bias itself is not recovered ($\varepsilon = \num{al:f0:eps:med}$, against the input of $10$; Sec.~\ref{sec:res:nogo}).

With both the split number densities and the AP parameters, the fit of the model with assembly bias recovers none of them:
$\sab = \num{al:a6:sab:med}$ ($\num{al:a6:sab:ft}\sigma$ from the input; bottom row of Fig.~\ref{fig:conditions}), $\alpha_\parallel$ at
$\num{al:a6:para:ft}\sigma$ from unity and the occupation up to $\num{al:a6:hodmax}\sigma$ from its inputs.  $\sab$ and
$\alpha_\parallel$ are degenerate (correlation $\num{al:a6:corr:para}$); the split number densities, each multiplied by $\alpha_\perp^2\alpha_\parallel$ (Sec.~\ref{sec:model:pgg}), constrain combinations of the occupation and this factor but do not break the degeneracy, and the uncertainty of $\sab$ is much larger than in the main result.  From these data, even with the split number densities, the assembly bias and the AP parameters cannot be determined together.

\subsubsection{Assembly bias of other forms}
\label{sec:cond:forms}

\begin{figure*}
\centering
\includegraphics[width=\textwidth]{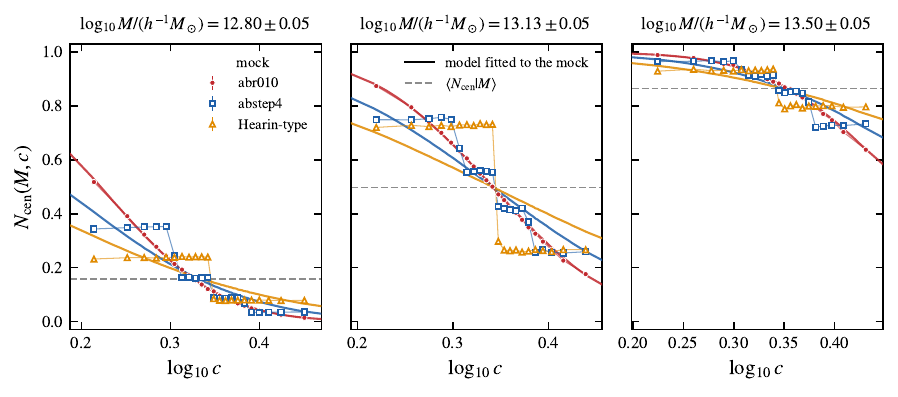}
\caption{The occupation of centrals as a function of concentration in three ranges of host mass, for the three mock
types with assembly bias.  Points: the mean number of centrals per halo counted in one mock of each type, in bins of
equal numbers of halos (the binomial uncertainties are smaller than the symbols), joined by thin lines within each
type.  Thick lines: the occupation of the model
at the median of the posterior of the fit to that mock (Table~\ref{tab:forms}), evaluated on the same halos.  Dashed:
the mean occupation $\langle N_{\rm cen}|M\rangle$ put into the mocks, which all three conserve.}
\label{fig:occforms}
\end{figure*}

The mock of the main result was made with the rule of the model (a ranking in concentration with a Gaussian scatter),
and the nodes in concentration at which the emulator is evaluated were chosen on this mock.  The recovery of $\sab$ is
therefore a result for a model of the right form.  We fit the same model, in the configuration of the main result, to the
two step mocks of Sec.~\ref{sec:mocks:supp}, abstep4 and Hearin-type (Fig.~\ref{fig:occforms}).  All three forms are functions of concentration.

Both fit as well as the main result and recover the occupation to within
$\num{assume:step:hodmax}\sigma$.  Both also detect the assembly bias, with $\varepsilon$ at
$\num{assume:step:eps:fzero}\sigma$ and $\num{assume:hearin:eps:fzero}\sigma$ from zero (Table~\ref{tab:forms}).
The MAP, which is free of the projection effects of the marginalization, is close to the median in both,
so the detection is not
an effect of the marginalization.

The step mocks, however, contain no scatter, and $\varepsilon$ is only the strength of the continuous modulation whose
effect on the data is closest, so it cannot be compared between mocks of different forms.  Figure~\ref{fig:occforms} shows how the model represents a step.  Its occupation is a smooth curve through the steps of
each mock, less steep than that of abr010, which is how an $\varepsilon$ weaker than $10$ appears.  The forms differ least where the mean occupation approaches one (right panel), since there the
ordering of the centrals has little room to act.

The step mocks have no input value of $\varepsilon$, so instead of $\varepsilon$ we use the factor by which the
assembly bias multiplies the monopole on large scales to test whether the model returns the correct strength of the assembly bias.  We call this ratio the large-scale monopole response,
\begin{equation}
  R_{\rm ab} \equiv
  \left\langle
  \frac{P_0^{\rm ab}(k)}{P_0^{\rm no\,ab}(k)}   \right\rangle_{k < 0.05\hMpc}
  \label{eq:rab}
\end{equation}
(the average weighted by inverse variance; how the ratio is taken for the mocks and for the model is given in
Table~\ref{tab:forms}), and compare the change $R_{\rm ab} - 1$ between the model and the mock.
A good fit does not guarantee that the two agree.
The fit directly constrains only the numerator, $P_0^{\rm ab}$; the denominator, $P_0^{\rm no\,ab}$, is set by the occupation, so $R_{\rm ab} - 1$ is shifted if the occupation takes over part of the assembly bias.
Indeed, the fit to abr010 with the total number density (Sec.~\ref{sec:res:nogo}) is good ($\chi^2 = \num{nogo:ng:chi2}$ for $\num{nogo:ng:ndata}$ data points), yet its $R_{\rm ab} - 1$ is only
$\num{rab:total}$ times that of the mock.

With the split number densities, $R_{\rm ab} - 1$ of the model is $\num{dbeff:abstep4}$ and $\num{dbeff:hearin}$ times that of the
mock for the two step mocks, in agreement within the width of the posterior of the model.
The form of the assembly bias in these two mocks differs from that of the model, but the model correctly divides the large-scale amplitude between the assembly bias and the occupation.
For abr010 the ratio is $\num{dbeff:abr010}$, and the difference in $R_{\rm ab}$ amounts to $\num{rab:diff:abr010}$ percent of $P_0$.
$R_{\rm ab}$ is a single number from strongly correlated points at low $k$.

What is lost by a step function, the common way of putting assembly bias into an occupation, can be measured without
the model.  Comparing the responses (the differences from the mock without
assembly bias) of abstep4 and abr010, which differ mainly in how the centrals are distributed within a quartile, with the data covariance, the shape of the response is nearly the same, and the four-bin step of abstep4 carries only
$\num{mpair:k05:span}$ percent of the response of the continuous occupation.

\begin{table*}
\centering
\caption{The model of Sec.~\ref{sec:model:ab} fitted to mocks whose assembly bias has three different forms, in the
configuration of the main result.  Columns: the smallest $\chi^2$; the largest distance of the five occupation
parameters from their inputs; the median of $\varepsilon = 1/\sab$ (with an input value for abr010 only) and its MAP;
$R_{\rm ab} - 1$ of the mock (Eq.~\eqref{eq:rab}; the ratio to the mock without assembly bias with the same seed, averaged over $100$ seeds); the ratio of $R_{\rm ab} - 1$ of the model (the median of the posterior against the same occupation with the assembly bias removed) to that of the mock, with the width of the posterior of the model in brackets.}
\label{tab:forms}
\small
\begin{tabular}{|lcccccc|}
\hline
mock & $\chi^2$ & occupation [$\sigma$] & $\varepsilon$ & MAP & $R_{\rm ab} - 1$ [\%] & model/mock \\
\hline
abr010 & $\num{main:chi2}$ & $\num{main:hodmax}$ & $1/\num{main:sab:med}$ & $1/\num{main:sab:map}$ & $\num{rab:mock:abr010}$ & $\num{dbeff:abr010}$ ($\num{dbeff:width:abr010}$\%) \\
abstep4 & $\num{assume:step:chi2}$ & $\num{assume:step:hodmax}$ & $\num{assume:step:eps:med}^{\num{assume:step:eps:hi}}_{\num{assume:step:eps:lo}}$ & $\num{assume:step:eps:map}$ & $\num{rab:mock:abstep4}$ & $\num{dbeff:abstep4}$ ($\num{dbeff:width:abstep4}$\%) \\
Hearin-type & $\num{assume:hearin:chi2}$ & $\num{assume:hearin:hodmax}$ & $\num{assume:hearin:eps:med}^{\num{assume:hearin:eps:hi}}_{\num{assume:hearin:eps:lo}}$ & $\num{assume:hearin:eps:map}$ & $\num{rab:mock:hearin}$ & $\num{dbeff:hearin}$ ($\num{dbeff:width:hearin}$\%) \\
\hline
\end{tabular}
\end{table*}

\subsection{A final test in a survey-like volume}
\label{sec:towards:survey}

The uncertainties of Secs.~\ref{sec:res} and~\ref{sec:cond} are those of one box of $(2\Gpch)^3$, much smaller than
those of a survey (Sec.~\ref{sec:data}).  Here we ask what happens without the split number densities when the uncertainties are of
the size of a survey.  The data are the average of the measurements of the three realizations and are nearly free of
noise.  The covariance is the Gaussian covariance of the multipoles averaged in disjoint shells~\cite{Grieb+2016}, diagonal in $k$
and with the shot noise included, for a volume of
$\num{vol:V}\Gpcvol$, the comoving volume of the CMASS1 sample (Miyatake et al.~\cite{Miyatake+2023}) between
$z = \num{vol:zlo}$ and $\num{vol:zhi}$ over $\num{vol:area}\,{\rm deg}^2$; the smaller volume alone enlarges the Gaussian
uncertainties by a factor of $\num{vol:sig}$.  Only the volume is that of a survey: the number density of the mock is $\num{vol:nbar:ratio}$ times that
of CMASS1, so that the shot noise is smaller.

The total number density is given to $\num{vol:ngrel}$ percent, and the AP parameters are free.  We
fit the model without assembly bias and the model with it (with $\varepsilon$) to the same data.
The first fit is a test of the form of Kobayashi et al.~\cite{Kobayashi+2022}, whose mock contains assembly bias but whose model does not, although they vary the cosmology and do not use the number density; the second adds assembly bias to the model.
Since $\varepsilon$ runs into the edge of its prior, we compare the fits through the MAP and the profile
likelihood (Table~\ref{tab:final}).

\begin{figure*}
\centering
\includegraphics[width=\textwidth]{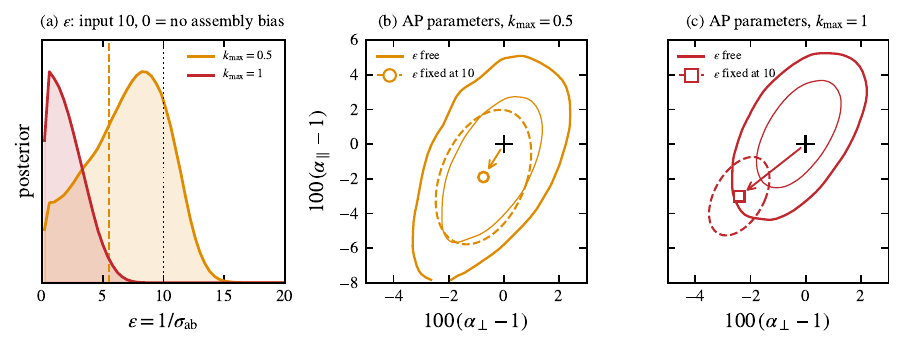}
\caption{The model with assembly bias in a survey-like volume.  \emph{(a)} The posterior of $\varepsilon = 1/\sab$
(orange: $\kmax = 0.5\hMpc$; red: $P_0$ to $1\hMpc$ and $P_2$ to $0.6\hMpc$).  Dashed lines: the MAP; dotted line: the
input $10$; $\varepsilon = 0$ is no assembly bias.  \emph{(b), (c)} $\alpha_\perp$ and $\alpha_\parallel$ at $\kmax =
0.5\hMpc$ (b) and with $P_0$ to $1\hMpc$ (c).  Solid: the posterior with $\varepsilon$ free (68 and 95 percent).  Open
symbol: the minimum with $\varepsilon$ fixed at its input $10$, with the Fisher 68 percent region computed at the
inputs (dashed).  The arrow shows the shift of the minimum from the inputs (cross) when $\varepsilon$ is fixed.}
\label{fig:final}
\end{figure*}

To $\kmax = 0.5\hMpc$, $P_0$, $P_2$ and the total number density do not tell the two models apart at this volume,
and the model with assembly bias costs the AP parameters nothing.  The model without assembly bias behaves as in
Sec.~\ref{sec:res:hodbias}: the occupation absorbs the signal, with $\sigma^2_{\log M}$ at the MAP
$\num{vol:n:sig2:fmap}\sigma$ from its input, while the AP parameters stay within $\num{vol:n:al:fmap}\sigma$ of unity.
With the model that contains assembly bias, every parameter at the MAP is within $\num{vol:f:fmap:max}\sigma$ of its
input (Fig.~\ref{fig:final}a, orange, and b), and the intervals in which the profile likelihoods of the AP parameters
rise by less than one contain unity.  The assembly bias is not detected, however.  The MAP is at
$\varepsilon = \num{vol:f:eps:map}$ (input $10$), along the profile of $\alpha_\perp$ the fit reaches $\varepsilon = 0$
before $\Delta\chi^2$ exceeds one, and the model without assembly bias has a $\chi^2$ at the MAP higher by only
$\num{vol:dchi2:ab}$.  What the split number densities would have added is information on the occupation, which the two
fits place differently.

With $P_0$ to $k = 1\hMpc$ and $P_2$ to $0.6\hMpc$, the MAP of the model with assembly bias is at
$\varepsilon = \num{vol:f1:eps:map}$, with the other parameters at the same point as the MAP of the model without it
(Table~\ref{tab:final}, where the distances differ because the widths of the posteriors differ).  The posterior of $\varepsilon$ also gathers near zero (Fig.~\ref{fig:final}a): the difference
between the model and the mock in $P_0$ at $k > 0.5\hMpc$ of Sec.~\ref{sec:res:scale} acts at these uncertainties too,
and pushes the assembly bias to the weak side.

The AP parameters are nevertheless not biased in any of the four fits.  Their largest distance from unity at the MAP
is $\num{vol:al4:fmap:max}\sigma$, all the profile intervals contain unity, and those with $P_0$ to $k = 1\hMpc$ are narrower than those at
$\kmax = 0.5\hMpc$ (Table~\ref{tab:final}).  To see why, we move the model
from the inputs to the minimum of the same likelihood by a Levenberg--Marquardt iteration and divide the shift by range
of $k$.  The difference of the model in $P_0$ at $k \geq 0.5\hMpc$ is taken up by $\varepsilon$ (toward zero) and by
$\sigma^2_{\log M}$.  With $\varepsilon$ fixed at its input $10$ the difference leaks into the AP parameters: the minimum
moves to $\alpha_\perp - 1 = \num{fin:fix:perp:pct}$ and $\alpha_\parallel - 1 = \num{fin:fix:para:pct}$ percent, and $\chi^2$ rises
from $\num{fin:free:chi2}$ to $\num{fin:fix:chi2}$ (Fig.~\ref{fig:final}c).  Freeing
$\varepsilon$ widens the region allowed for the AP parameters but returns its center to the inputs.  At $\kmax = 0.5\hMpc$ both shifts with $\varepsilon$ fixed are smaller than the Fisher uncertainties at the inputs
(Fig.~\ref{fig:final}b).

The AP parameters thus remain unbiased as long as the model can absorb the difference through a weak or absent
assembly bias, together with the occupation.  An analysis that fixes the strength of the assembly bias from outside (for
instance through a prior from another observable) at a value away from zero, even the correct one, and uses
$k > 0.5\hMpc$ can bias the AP parameters.  The minima with $\varepsilon$ fixed,
however, come from the linearized iteration and have not been checked with a chain.

\begin{table*}
\centering
\caption{The four fits in a survey-like volume.  Distances are those of the MAP from the inputs, in units of the width
of the posterior on the side of the input.  The input of $\varepsilon$ is $10$.  The last column is the width of the
interval in which the profile likelihood of $\alpha_\perp$ or $\alpha_\parallel$ rises by less than one; all intervals
contain unity.  $\chi^2$ is that of nearly noise-free data with an assumed covariance and is not a goodness of fit.
Adding $\Delta\sigma^2_{\rm 2h}$ (Sec.~\ref{sec:cond:rea}) to the model with assembly bias at $\kmax = 0.5$ lowers $\chi^2$ at the MAP by only $\num{vol:dchi2:dsig}$.}
\label{tab:final}
\small\setlength{\tabcolsep}{4pt}
\begin{tabular}{|llccccccc|}
\hline
$\kmax$ & assembly bias & $\chi^2_{\rm MAP}$ & $\varepsilon$ (MAP) & $\log_{10}M_{\rm min}$ & $\sigma^2_{\log M}$ & $\alpha_\perp$ & $\alpha_\parallel$ & width $\alpha_\perp$ / $\alpha_\parallel$ [\%] \\
 & & & & [$\sigma$] & [$\sigma$] & [$\sigma$] & [$\sigma$] & \\
\hline
$0.5$ & none & $\num{vol:n:chi2map}$ & --- & $\num{vol:n:lmin:fmap}$ & $\num{vol:n:sig2:fmap}$ & $\num{vol:n:perp:fmap}$ & $\num{vol:n:para:fmap}$ & $\num{vol:n:perp:w}$ / $\num{vol:n:para:w}$ \\
$0.5$ & free & $\num{vol:f:chi2map}$ & $\num{vol:f:eps:map}$ ($\num{vol:f:eps:fmap}\sigma$) & $\num{vol:f:lmin:fmap}$ & $\num{vol:f:sig2:fmap}$ & $\num{vol:f:perp:fmap}$ & $\num{vol:f:para:fmap}$ & $\num{vol:f:perp:w}$ / $\num{vol:f:para:w}$ \\
$1$ & none & $\num{vol:n1:chi2map}$ & --- & $\num{vol:n1:lmin:fmap}$ & $\num{vol:n1:sig2:fmap}$ & $\num{vol:n1:perp:fmap}$ & $\num{vol:n1:para:fmap}$ & $\num{vol:n1:perp:w}$ / $\num{vol:n1:para:w}$ \\
$1$ & free & $\num{vol:f1:chi2map}$ & $\num{vol:f1:eps:map}$ ($\num{vol:f1:eps:fmap}\sigma$) & $\num{vol:f1:lmin:fmap}$ & $\num{vol:f1:sig2:fmap}$ & $\num{vol:f1:perp:fmap}$ & $\num{vol:f1:para:fmap}$ & $\num{vol:f1:perp:w}$ / $\num{vol:f1:para:w}$ \\
\hline
\end{tabular}
\end{table*}

\section{Conclusions and outlook}
\label{sec:concl}

We have asked whether an assembly bias that reorders centrals by concentration at fixed halo mass, without changing the
mean occupation, can be inferred from the redshift-space power spectrum of galaxies ($P_0$ and $P_2$) and their number
density, in a setting where the answer is known.  The model places an occupation model on an emulator of the power
spectrum of halos selected in mass and concentration, at one fixed cosmology, and describes the strength of the
assembly bias by a single parameter, $\sab$.  Fitting the model to mocks in which assembly bias was
injected into the same halos, we find the following.

\begin{enumerate}
\item \emph{Ignoring the assembly bias does not show in the goodness of fit.}  A model without it, fitted to $P_0$, $P_2$
and the total number density, has a $\chi^2$ at the maximum of the posterior only $\num{hodbias:dchi2map}$ higher than that of the model
that contains it, a difference worth one parameter, yet the occupation moves by
up to $\num{al:n0:hodmax}\sigma$ from its input.  The AP parameters $\alpha_\perp$ and $\alpha_\parallel$ stay within two
standard deviations of unity on all three realizations.  What this paper says about cosmology is limited to the AP
parameters in this way (Secs.~\ref{sec:res:hodbias} and~\ref{sec:cond:alpha}).

\item \emph{The power spectrum and the total number density do not determine $\sab$.}  The assembly bias changes $P_0$
at $k \leq 0.5\hMpc$ by $\num{valid:abfx:min}$--$\num{valid:abfx:max}$ percent, but the part of this change that no
linear change of the occupation can produce is, measured in units of the data uncertainties,
$\num{nogoF:k05:surv:none}$ percent of it with the power spectrum alone and $\num{nogoF:k05:surv:ng}$ percent with the
total number density added.  In the chains with the total number density, $\varepsilon = 1/\sab$ is only
$\num{nogo:ng:eps:fzero}\sigma$ away from zero (Sec.~\ref{sec:res:nogo}).

\item \emph{Replacing the total number density by the number densities split by host mass recovers both $\sab$ and
the occupation.}  We obtain $\sab = \num{main:sab:med}^{\num{main:sab:hi}}_{\num{main:sab:lo}}$ for an input of $0.10$,
with every occupation parameter within $\num{main:hodmax}\sigma$ of its input.  The split number densities do not respond to
$\sab$ and constrain only the occupation, so that they stop the occupation from moving along the direction in which it mimics the assembly bias (Sec.~\ref{sec:res:main}).

\item \emph{In this test, the usable range of scales is set by the accuracy of the model, not by the uncertainties of the
data.}  With $P_0$ to $k = 1\hMpc$, $\sab$ and the occupation absorb the difference between the model and the mock with assembly bias at
$k > 0.5\hMpc$, and $\sab$ is $\num{scale:k101:sab:ftruth}\sigma$ away from its input.  Adding a theory error of one percent of $P_0$
to the covariance still leaves a bias of $\num{scale:te:sab:ftruth}\sigma$ (Sec.~\ref{sec:res:scale}).  The mocks,
however, contain no baryonic effects: if these are not negligible at $k \approx 1\hMpc$, where galaxy formation affects
the matter power spectrum~\cite{vanDaalen+2011}, the test has to be repeated with them included in the data.

\item \emph{The main result holds under conditions} (Sec.~\ref{sec:cond}).  (i) On the realizations other than the
one from which the model was built, the occupation moves by up to $\num{rea:n2:hodmax}\sigma$, and on realization 1 the
fit finds assembly bias at $\num{rea:vn1:eps:fzero}\sigma$ in the mock that has none.  A velocity dispersion
$\Delta\sigma^2_{\rm 2h}$ added to the two-halo term restores the recovery on all three realizations, but this freedom
also absorbs part of the residual of the assembly-bias model.  (ii) With the AP parameters free as well, the split number densities no
longer recover $\sab$ (we obtain $\num{al:a6:sab:med}$).  (iii) For two mocks whose assembly bias is a step function
of concentration, the occupation is recovered within $\num{assume:step:hodmax}\sigma$ of its input.
The step function in
quartiles of abstep4, however, carries only $\num{mpair:k05:span}$ percent of the response of the continuous occupation, so that the amplitudes of models that insert assembly bias as step functions cannot be compared between models with different numbers of bins.
\end{enumerate}

Without the split number densities, with the AP parameters free and with uncertainties for a volume like that of CMASS1
($\num{vol:V}\Gpcvol$) and $k \leq 0.5\hMpc$, the assembly bias is not detected (Sec.~\ref{sec:towards:survey}): the values of $\chi^2$ at
the maximum of the posterior of the models with and without assembly bias differ by $\num{vol:dchi2:ab}$.  The model
that contains it nevertheless recovers every parameter within $\num{vol:f:fmap:max}\sigma$ of its input at the maximum of
the posterior and costs nothing in the precision of the AP parameters.  With $P_0$ to $k = 1\hMpc$, $\varepsilon$ is driven to zero while the AP parameters stay unbiased; with $\varepsilon$
fixed at its input, however, $\alpha_\perp$ is biased by $\num{fin:fix:perp:pct}$ percent (from the iterated linearization,
Sec.~\ref{sec:towards:survey}).

In short, what makes this kind of assembly bias hard to measure from galaxy clustering is not that its signal is
small, but that the occupation can reproduce almost all of it.  Measuring it requires two things: a constraint on the
occupation that does not respond to the assembly bias, and a model of halo clustering that is accurate to the level of
the data over the scales used.

The split number densities are an idealized measurement, since the mass of the host halo is not observed
(Sec.~\ref{sec:model:win}).  The information they add can be condensed into the mean host mass of the centrals,
$\langle\log_{10}M\rangle_{\rm cen}$, which the main fit determines to $\num{mass:req:dex}$ dex ($\num{mass:req:pct}$
percent in mass).  Without them it is $\num{mass:ng:d}$ dex away from the input even for the model with assembly
bias, and $\num{mass:ap:d}$ dex when the assembly bias is ignored.  How precisely it must be known to recover $\sab$ is not determined here ($\num{mass:req:dex}$ dex is a guide
that compresses the three split number densities into one number, for the volume and number density of our mocks).

Kobayashi et al.~\cite{Kobayashi+2022} attribute the shift of the cosmology that Miyatake et al.~\cite{Miyatake+2022a} find when they analyze lensing and projected clustering jointly in mocks with assembly bias to the assembly bias, which disturbs the relation between halo bias and the mean halo mass that lensing constrains.
Their own analysis of the redshift-space power spectrum does not use this mass, and its cosmology is not significantly biased; they argue that the information from the BAO and the redshift-space distortions is unaffected, and suggest that the occupation absorbs the assembly bias (Sec.~\ref{sec:intro}).
We regard the mean host mass of the centrals as the same kind of information.
Our findings (1) and (2) see the same absorption from the side of determining the assembly bias: in a model without assembly bias the information on the mean halo mass shifts the cosmology, and in a model with it, with the cosmology and the AP parameters fixed, the same information determines the assembly bias.

There are two routes to this information in real data, and both are limited at present.
The calibration of halo mass by weak lensing has systematic uncertainties of $\num{lit:des:sys}$ percent for galaxy clusters~\cite{McClintock+2019} and, by a conservative estimate, $\num{lit:gg:lo}$--$\num{lit:gg:hi}$ percent on $\Delta\Sigma$ for a spectroscopic galaxy sample~\cite{Leauthaud+2017}
(converted to mass with $M \propto \Delta\Sigma^{3/2}$), $\num{lit:des:ratio}$ and
$\num{lit:gg:ratio:lo}$--$\num{lit:gg:ratio:hi}$ times the $\num{mass:req:dex}$ dex above; being systematic, they do not
decrease with survey area.  The other route is to use group catalogs.
Conditional luminosity functions are measured by counting galaxies in ranges of group mass~\cite{Wang+2024}.
Cross-correlating groups with galaxies, with halo masses from lensing, has given a direct measurement of how the number of satellites depends on the environment, which is consistent with no dependence~\cite{Shao+2025}.
Masses from abundance matching, however, are biased in mocks between groups with star-forming and passive central galaxies, and the assembly history of the halo can also affect them~\cite{Zhao+2025}.
Number densities split by such a mass may therefore respond to the assembly bias, and a model of the proxy is required.

Within the framework of this paper, four tasks follow.  (1) An emulator that varies cosmology: the response to concentration is to be learned for each
cosmology as well.  (2) A joint analysis with lensing: adding $\Delta\Sigma$ within the same halo-model framework would
supply the mean halo mass in place of the split number densities.  This requires concentration to be added also to the input of an
emulator of the halo--matter cross power spectrum.  (3) The accuracy of the model with assembly bias at $k > 0.5\hMpc$: with the split number densities,
the signal of the assembly bias that survives is $\num{nogoF:winratio}$ times larger at $\kmax = 1\hMpc$ than at
$0.5\hMpc$ ($|\Delta\mathbf m_\perp|$ of
Eq.~(\ref{eq:dmperp})).  (4) The dependence on the realization: training on several realizations, or
including a freedom such as $\Delta\sigma^2_{\rm 2h}$, is a prerequisite for real data (Sec.~\ref{sec:cond:rea}).

Two kinds of assembly bias are absent from our mocks and model.  Neither contains assembly bias of satellites, which would
require the response of the two-halo terms that involve satellites to be modeled as accurately as that of the central
terms, and neither uses the density around a halo (its environment) as the secondary property.  For the environment,
the density within $5\,h^{-1}{\rm Mpc}$ of each halo has been measured in the catalogs, but the environment is tied
to the clustering of the halos themselves, and how to include it in a halo model needs separate
consideration~\cite{CuestaLazaro+2023}.

\acknowledgments
We thank Ryo Terasawa, Ken Osato, Shintaro Nakano, Sunao Sugiyama, Tomomi Sunayama, Zhenjie Liu, Masahiro Takada and Masamune Oguri for useful discussions.
K.I. was supported by JST SPRING, Grant Number JPMJSP2125 and JSPS KAKENHI Grant Numbers 25KJ1440.
K.I. and H.M. were supported by JSPS Core-to-Core Programs JPJSCCA20210003 and JPJSCCA20260002. H.M. was supported by JSPS KAKENHI Grant Numbers JP18H04350, JP19H00677, JP20H01932, JP22K21349, and JP23H00108. T.N. was supported by JSPS KAKENHI Grant Numbers JP22K03634, JP24H00215 and JP26H00402, and JST ARiSE Program Japan Grant Number JPMJAR2638. T.N. and S.T. were supported by JSPS KAKENHI Grant Numbers JP24H00221.
Numerical simulations were carried out on the Cray XC50 and HPE Cray XD2000 at the Center for Computational Astrophysics, National Astronomical Observatory of Japan.
This research was supported by MEXT as “Program for Promoting Researches on the Supercomputer Fugaku” (Multi-wavelength Cosmological Simulations for Next-generation Surveys, JPMXP1020230407, project ID hp230202, hp240200 and hp250219) and used computational resources of supercomputer Fugaku provided by the RIKEN Center for Computational Science.
During the research and the preparation of this manuscript,
The authors used Claude Code (Anthropic) with the models Claude Opus 5, Claude Opus 5.5 and Claude Fable 5.1 for numerical calculations, debugging the analysis code including the code for the figures, and translating and editing the text.
All scientific decisions were made by the authors.
The authors reviewed, validated and critically assessed the outputs of their own use of these tools, and all authors take full responsibility for the content of the manuscript.

\appendix
\section{Details of the emulator}
\label{app:emu}

This appendix supplements Sec.~\ref{sec:emu} with the training data and the settings of the networks, the
uncertainty that comes from the version of the measurement code and from the randomness of the training, and where the
emulator is weak and why this does not affect the results.

Of the $\num{emu:train:n}$ pairs of thresholds of Sec.~\ref{sec:emu:samples}, in $\num{emu:train:both}$ both samples
have a threshold in concentration, within $\num{emu:train:mmin} < \log_{10}M < \num{emu:train:mmax}$ and
$\num{emu:train:cmin} < c < \num{emu:train:cmax}$.  These thresholds are points of a Sobol
sequence~\cite{Sobol1967}, transformed to normal deviates and mapped by an MAF trained on the distribution of $(\log_{10}M, c)$ in the catalog of realization 0, so that
they gather where halos are numerous; the thresholds of the two samples are drawn independently from the same
distribution.  In $\num{emu:train:one}$ only one of the two has one, and the other is the full sample above one of
$20$ masses.  In the remaining $\num{emu:train:none}$ both samples are such full samples.  The model without
assembly bias (Sec.~\ref{sec:model:pgg}) calls the emulator with samples without a threshold in concentration (the
threshold at $c_{\rm min}(M)$, Sec.~\ref{sec:emu:samples}) at every mass, so in training we included each pair of
these two kinds $3$--$8$ times and each pair in which both samples have a threshold $1$--$2$ times.  The power spectra
are measured on a grid of $300$ points spaced logarithmically in $0.0030 < k < 49\hMpc$, with the shot noise subtracted.

The output of each network, $kP(k)$ on the grid of $300$ points, is divided by a constant.  The networks are stacks of linear layers with GELU
activations~\cite{Hendrycks_Gimpel2016}, trained on the root-mean-square error with the LAMB optimizer~\cite{You+2019}
and implemented in PyTorch~\cite{Paszke+2019}.  The Bayesian optimization of Sec.~\ref{sec:emu:nn} uses Optuna~\cite{Akiba+2019}, with the loss of a five-fold
cross-validation as the objective.  The architecture and the training settings of the real-space and $\ell = 6$ networks were set, without a search, from the $P_0$
and $P_4$ networks respectively, whose outputs are similar in amplitude.  Table~\ref{tab:emu} lists the architecture
and the training settings of each network.

\begin{table}
\centering
\caption{The emulator networks.  ``Hidden'' is the number of hidden layers, each a linear layer followed by a GELU
activation; the total number of linear layers is two greater.  The learning-rate schedules are cyclic, polynomial
decay, and reduction when the validation loss stops improving (plateau).}
\label{tab:emu}
\begin{tabular}{lcccc}
\hline
target & hidden & width & schedule & epochs \\
\hline
real space & $\num{emu:R:hidden}$ & $\num{emu:R:width}$ & cyclic & $10^4$ \\
$\ell = 0$ & $\num{emu:l0:hidden}$ & $\num{emu:l0:width}$ & cyclic & $10^4$ \\
$\ell = 2$ & $\num{emu:l2:hidden}$ & $\num{emu:l2:width}$ & polynomial & $4\times10^3$ \\
$\ell = 4$ & $\num{emu:l4:hidden}$ & $\num{emu:l4:width}$ & plateau & $6\times10^3$ \\
$\ell = 6$ & $\num{emu:l6:hidden}$ & $\num{emu:l6:width}$ & cyclic & $6\times10^3$ \\
\hline
\end{tabular}
\end{table}

\begin{figure*}
\centering
\includegraphics[width=\textwidth]{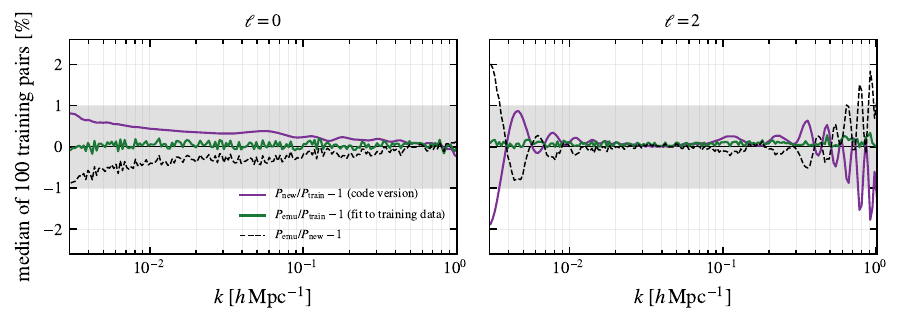}
\caption{The difference between the versions of the measurement code, from the median of the $\num{emu:oos:ref:n}$
training pairs re-measured with the current version: $P_{\rm new}/P_{\rm train}-1$ (the difference between the
versions), $P_{\rm emu}/P_{\rm train}-1$ (the fit of the emulator to the training data) and $P_{\rm emu}/P_{\rm
new}-1$ (the dashed lines of Fig.~\ref{fig:emutest}), for $P_0$ (left) and $P_2$ (right).}
\label{fig:codever}
\end{figure*}

The training data of the emulator were measured with an earlier version of the measurement code, and all other
measurements in this paper, including the mocks, with the current version.  To suppress oscillations in the transform
from the correlation function to the power spectrum, the current version counts pairs directly down to smaller
separations and in finer bins.  Re-measuring $\num{emu:oos:ref:n}$ of the training pairs with the current version shows
that the difference between the two versions is nearly common to all pairs and smooth in $k$.  For $P_0$ it falls from
$\num{emu:ver:l0:low}$ percent at $k = 0.003\hMpc$ through $\num{emu:ver:l0:mid}$ percent at $0.05 < k < 0.2\hMpc$ to
nearly zero at $k \gtrsim 0.5\hMpc$, and for $P_2$ it oscillates at low $k$ and at $k > 0.3\hMpc$
(Fig.~\ref{fig:codever}).  As the same figure shows, the emulator reproduces the training data closely over $k < 1\hMpc$.  The mocks include this difference (the difference in the two-halo term of Appendix~\ref{app:impl} is the same effect), but for the mock
without assembly bias the monopole averaged over bands in $k$ agrees with the model at the true parameters to within $\num{emu:ver:net}$ percent at $0.05 < k < 0.5\hMpc$, and the fits of Sec.~\ref{sec:results}
test whether the true parameters are recovered with this net difference included.  To
linear order, the change of the model that corresponds to retraining the emulator on the current version would move the
parameters of the main result by up to $\num{emu:ver:shift:sab}\sigma_F$ ($\sab$), and those of the fit to the
vanilla mock with the split number densities (Sec.~\ref{sec:res:valid}) by up to
$\num{emu:ver:shift:max}\sigma_F$ ($\sigma^2_{\log M}$), where $\sigma_F$ is the Fisher uncertainty.

The training of a network involves random numbers: the initial weights and the order in which the training data
are split into batches.  We trained $\num{emu:seed:n}$ networks of $P_0$ that differ only in these random numbers, on the
training data re-measured with the current version together with $\num{emu:seed:extra}$ further
pairs, with the networks of the other spectra fixed at averages of networks retrained on the current version.  We discarded the $\num{emu:seed:nfail}$ networks whose residual, averaged over $k$, exceeds $1$ percent
for some pair outside the training set in which neither sample has a threshold in concentration, and found the MAP
point of the main fit with each of the remaining $\num{emu:seed:npass}$.  We call the scatter of these
points $\sigma_{\rm emu}$.  In units of the width of the posterior of the main result, $\sigma_{\rm emu}$ (half the
range between the 16th and 84th percentiles) is $\num{emu:seed:hod:min}$--$\num{emu:seed:hod:max}$ for the five
occupation parameters and $\num{emu:seed:sab}$ for $\sab$.  A few networks lie far out.  The center, which also reflects the new training data and the other networks, is offset as well:
the median of the MAP values of $\sab$ is $\num{emu:seed:sabmed}$, against $\num{main:sab:map3}$ for the network of this
paper and the true value $0.10$.  Of $\num{emu:seed:mcmc:nrun}$ networks chosen from the distribution of the
$\num{emu:seed:npass}$, the $\num{emu:seed:mcmc:n}$ whose MCMC runs converged show that the median of the posterior moves with the MAP point and that the width for $\sab$ hardly changes.
Since the shift from the version is smaller than $\sigma_{\rm emu}$ for every parameter of the main result, we keep the original networks in this paper.
The central 68 percent of the
$\num{emu:seed:npass}$ MAP values contains the true value of every parameter, so the recovery of the main result is not
particular to the network of this paper.  That no bias is seen in the
main result holds only on realization 0, from which the
emulator was built (Sec.~\ref{sec:cond:rea}).  The publicly released emulator is an average of networks retrained
on the current version.

The emulator is weak in two places: samples with few halos, and a region without training pairs.  The first was seen in
Sec.~\ref{sec:emu:acc} (right column of Fig.~\ref{fig:emutest};
Kobayashi et al.~\cite{Kobayashi+2020b} also find the accuracy to degrade for samples of low number
density).  Since both the training pairs and the $\num{emu:oos:n}$ pairs of Sec.~\ref{sec:emu:acc} were drawn to
concentrate where halos are numerous, no pair has both samples above $10^{13.9}\,h^{-1}M_\odot$ with concentration
thresholds.  At each of eight masses we built a sample without a concentration threshold and three samples with one,
and measured the 32 auto-spectra at $k = 0.03\hMpc$.  The emulator agrees with them to within
$\num{emu:fail:all}$ percent at every mass without a concentration threshold, and up to $\log_{10}M = 13.73$ with one,
but at $\log_{10}M \geq 13.99$, $\num{emu:fail:n}$ of the $\num{emu:fail:nthr}$ samples with a concentration threshold
deviate by $\num{emu:fail:lo}$--$\num{emu:fail:hi}$ percent.  For the emulator this region is an extrapolation.

These weaknesses do not affect the results.  Removing the split in concentration from every
mass bin above $\log_{10}M = 13.99$ in the model of Sec.~\ref{sec:model:ab}, so that the emulator is not called with
concentration thresholds there, moves no point of the data vector of the main result at the true parameters by more
than $\num{emu:fail:pull}$ of its uncertainty, and to linear order no parameter by more than $\num{emu:fail:shift}$ of
its uncertainty.  Among the threshold samples that the model calls, those with fewer than $10^5$ halos appear only at
$\log_{10}M \gtrsim \num{emu:few:logm}$, and removing the split from every mass bin above $\log_{10}M = 13.73$ as well
moves no data point by more than $\num{emu:fail:pull73}$ of its uncertainty and $\sab$ by $\num{emu:fail:shift73}$ of
its uncertainty.  Since removing the split also removes the genuine response there, these are upper bounds.

The $\ell = 6$ network is reliable only at $k \gtrsim 0.1\hMpc$; at $k \lesssim 0.05\hMpc$ the multipole is orders
of magnitude below the normalized output of the network and is lost in noise.  The $\ell = 6$ term of
Eq.~(\ref{eq:phhmu}) enters the monopole and quadrupole of the galaxies only through the $\mu$ dependence of the
satellite factor $e^{-q^2\mu^2}$, which is close to unity on large scales, so removing it moves no data point at
$k < 0.1\hMpc$ by as much as $\num{emu:l6:lowk}\times10^{-5}$ of its uncertainty.  At $k > 0.1\hMpc$ the term is
needed: without it the parameters would move by up to $\num{emu:l6:shift:k05}\sigma$ at $\kmax = 0.5\hMpc$ and by up to
$\num{emu:l6:shift:k101}\sigma$ at $\kmax = 1\hMpc$.

\section{The covariance and the occupation-seed scatter}
\label{app:cov}

This appendix gives the two terms of Eq.~(\ref{eq:cov}) and the variance of the number densities in full, and the
size of what the covariance leaves out.

\paragraph{The estimator as a sum over modes.}
Eq.~(\ref{eq:estimator}) is linear in the power of the individual modes of the box,
\begin{equation}
  \hat P_\ell(k) = (2\ell+1)\,\frac{4\pi}{V}\sum_{\mathbf q}\hat P(\mathbf q)\,\mathcal L_\ell(\mu_{\mathbf q})\,K_\ell(k,q) .
  \label{eq:modesum}
\end{equation}
For a correlation function sampled continuously, $K_\ell(k,q) = \int{\rm d}r\,r^2 w(r)\,j_\ell(kr)\,j_\ell(qr)$, a
kernel of width $\sim\pi/r_{\rm w}$; the kernel we use applies the same map to the separations at which the correlation function is measured.  For $k \geq 0.05\hMpc$ the correlation function beyond $r_{\rm w}$ is completed with the large-scale
model of the measurement pipeline (the linear power spectrum multiplied by propagators~\cite{Nishimichi+2019}), which
does not fluctuate with the random numbers of the occupation.
The expectation of the measurement is therefore the convolution of $P_\ell(k)$ with the kernel.
With the completion above, the model can be evaluated directly at the $k$ of the data.
At $k < 0.05\hMpc$ the completion would no longer be a small correction (at $k < 0.02\hMpc$ it supplies $\num{cov:fill:p2}$ percent of $P_2$), so nothing is added to the measurement there, and the model is instead passed through the linear operator of Eq.~(\ref{eq:modesum}) before it is compared with the data.

\paragraph{The Gaussian term.}
Summing the per-mode Gaussian covariance of the multipoles (Eq.~(15) of Grieb et al.~\cite{Grieb+2016}) over the modes
of the box with the weights of Eq.~(\ref{eq:modesum}) gives
\begin{equation}
  \begin{split}
  \mathsf C^{\rm G}_{\ell\ell'}(k,k') = {}& 2\,(2\ell+1)(2\ell'+1)\left(\frac{4\pi}{V}\right)^{2} \\
    & \times \sum_{\mathbf q}\left[P_{\rm c}(q,\mu_{\mathbf q}) + N_1(q,\mu_{\mathbf q})\right]^2 \\
    & \times \mathcal
    L_\ell(\mu_{\mathbf q})\,\mathcal L_{\ell'}(\mu_{\mathbf q})\,K_\ell(k,q)\,K_{\ell'}(k',q) ,
  \end{split}
  \label{eq:gauss}
\end{equation}
where $P_{\rm c} + N_1$, the power spectrum of the galaxy field averaged over the random numbers (defined in the next
paragraph), replaces their $P + 1/\bar n$.
For an estimator that averages the modes in disjoint shells, this reduces to the usual expression, diagonal in $k$ and
inversely proportional to the number of modes in a shell (their Eq.~(16)).  The two differ most at low $k$, where
the spacing of our points falls below the fundamental mode of the box.  The diagonal uncertainty is $\num{cov:ratio:k0004}$ of the
shell value at $k = 0.004\hMpc$, but neighboring points are correlated and together carry the same information as the
modes of the box.  The uncertainties in Fig.~\ref{fig:truth} are the diagonal of the covariance and should be interpreted at low $k$ with the correlation of neighboring points
(Sec.~\ref{sec:data}) in mind.  The Gaussian term is that of a single line of sight, as in a survey, whereas the
data average three.  The scatter of the quadrupole at low $k$ is therefore much smaller than this term, while that of the
monopole hardly changes.  At the input parameters the quadrupole contributes little to $\chi^2$.

\paragraph{Shot noise that does not depend on the occupation draw.}
Write the galaxy density as a continuous field of power $P_{\rm c}$, plus the noise from the discreteness of the
halos, of power $N_1$, plus the noise from the random occupation of those halos, of power $N_2$; the observed shot
noise is $N_1 + N_2$.  In the Gaussian limit and for $N_{\rm mode}$ modes,
\begin{align}
  \sigma^2_{\rm halo} &= \frac{2}{N_{\rm mode}}\left(P_{\rm c} + N_1\right)^2,
  \nonumber\\
  \sigma^2_{\rm seed} &= \frac{2}{N_{\rm mode}}\left[2\left(P_{\rm c} + N_1\right)N_2 + N_2^2\right] ,
  \label{eq:twostage}\\
  A &= P_{\rm c} + N_1 ,
  \nonumber
\end{align}
and the two add up to $(2/N_{\rm mode})(P_{\rm c} + N_1 + N_2)^2$ with every cross-term counted once.
The Gaussian term supplies the first, with $P_{\rm c} + N_1$ and not $P_{\rm c}$ alone, and the scatter over occupation draws measures the second.
A Gaussian term with the full shot noise would count $2(P_{\rm c} + N_1)N_2 + N_2^2$ twice, and one with no shot noise would omit $2P_{\rm c}N_1 + N_1^2$.
The central part of $N_1$ for the draw-averaged field is
\begin{equation}
  N_1^{\rm cen} = \frac{1}{V\ngal^2}\sum_h p_h^2 ,
  \label{eq:N1}
\end{equation}
where $p_h$ is the probability that halo $h$ hosts a central.  It is $\num{cov:n1:vanilla:2}$ times the Poisson value
$1/\ngal$ for the vanilla mock and $\num{cov:n1:abr010:2}$ times for abr010, in which the ranking brings $p_h$ close to
zero or one.  The multipoles of $P_{\rm c} + N_1$ that enter Eq.~(\ref{eq:gauss}) are the means of $P_\ell$ over the $100$ draws, with $N_1^{\rm cen}$ added to the monopole and a small part of the one-halo terms removed; they are estimated from the draws
with $N_1^{\rm cen}$ added to the monopole and a small part of the one-halo terms removed; it is estimated from the draws
themselves, without the occupation parameters or the rule by which assembly bias was put in.
Omitting the shot noise of the centrals
underestimates the error on $P_0$ for abr010 by $\num{cov:under:abr010}$ percent at $k = 0.5\hMpc$.

\paragraph{Number densities.}
The number densities are treated in the same way.  The variance of the split number density $n_{{\rm g},m}$ is
\begin{equation}
  \sigma^2(n_{{\rm g},m}) = \frac{1}{V^2}\sum_{h\in\mathcal{M}_m}\langle N_h\rangle^2 + \sigma^2_{\rm seed}(n_{{\rm g},m}) ,
  \label{eq:ngvar}
\end{equation}
where the first term is the variance of the draw-averaged number of galaxies for a Poisson number of halos.  It exceeds
the scatter over occupation draws in every range of host mass, most for abr010, whose ranking makes the number of
centrals in a mass bin nearly deterministic.  It also accounts
for the differences in the split number densities between the three realizations, which the seed scatter alone misses
by up to $\num{cov:winrea:max}$ standard deviations.

\paragraph{Correlation of the seed term.}
In the correlation matrix of the $100$ seeds over the baseline data vector, at $k \geq
0.1\hMpc$ neighboring points are correlated at $\num{seed:rnn:p0:lo}$--$\num{seed:rnn:p0:hi}$ in both multipoles, well beyond the $\pm0.1$ expected from $100$ uncorrelated draws, and at $k < 0.02\hMpc$, where the
points share modes through the kernel of the estimator, at more than $\num{seed:rnn:lowk}$.  The seed scatter is not
the noise of independent modes, because one draw of the occupation changes the galaxies of every halo at once.
Earlier work describes the noise of the occupation draw with analytic covariances: Donald-McCann et al.~\cite{DonaldMcCann+2022} use a diagonal one, and Findlay et al.~\cite{Findlay+2025} estimate the effect of the shot noise on the parameters from covariances with and without it.
That the noise of the occupation draw is not diagonal in $k$ is measured here.

\paragraph{What is left out.}
Apart from the average over the lines of sight, three things are not in the covariance: the off-diagonal part of the seed term in $k$, the cross-covariance between the
power spectrum and the number densities, which arises through the normalization by the number density, and
non-Gaussian terms.  For the first two we compute, in a linearization about the best fit, the true scatter of each
parameter estimate under a covariance that includes the neglected term, and compare it with the uncertainty that the
likelihood reports.  We do this with the full sample covariance of the $100$ seeds in place of the diagonal seed term, and with the
Poisson term of the halo counts added together with its cross-covariance.  For $\kmax$ from $0.4$ to
$1\hMpc$, with the total number density in place of the split number densities, and with the AP parameters free,
these two terms change the reported uncertainties by at most $\num{cov:left:maxdev}$ percent.  We do not rebuild the likelihood with the full
seed covariance, because at low $k$ it is singular; the diagonal seed term keeps the covariance invertible.  The
non-Gaussian term that matters in practice, the coherent response of the small-scale redshift-space monopole to the
realization of the velocity field, is treated with
$\Delta\sigma^2_{\rm 2h}$ in Sec.~\ref{sec:cond:rea} rather than added to the covariance.

\paragraph{Sample variance at low \texorpdfstring{$k$}{k}.}
Averaged over the $\num{valid:lowk:n}$ points at $k < 0.02\hMpc$, the difference in $P_0$ between the mock without
assembly bias and the model at the true parameters (Sec.~\ref{sec:res:valid}) is $\num{valid:lowk:r000}\sigma$ in the realization on which the emulator was trained and
$\num{valid:lowk:r001}\sigma$ and $\num{valid:lowk:r002}\sigma$ in the other two (each a mean of $20$ seeds): the sign is not common.

\section{Implementation notes}
\label{app:impl}

This appendix collects the equations and definitions to which the main text refers.

\paragraph{Sums over the catalog.}
Every integral over halo mass is evaluated as a direct sum over the catalog: with $\Delta N_i$ the number of halos in
fine mass bin $i$, of width $1/2048$ dex in $\log_{10}M$, and $V$ the volume of the box,
\begin{equation}
  \int {\rm d}M\,\frac{{\rm d}n}{{\rm d}M}\,f(M) \;\to\; \frac{1}{V}\sum_i \Delta N_i\,f(M_i) ,
  \label{eq:sum}
\end{equation}
and the coarse bins of Sec.~\ref{sec:model:pgg} are groups of these fine bins.  In concentration the cumulative
counts above a threshold are used as they are, and no quadrature rule or numerical derivative is applied to the counts.

\paragraph{Conservation of the mean occupation.}
Equation~(\ref{eq:qdef}) is solved in every fine mass bin $i$, on fine bins $j$ of concentration, with the weights $p_{ij}$
taken from the catalog (the fraction of the halos of bin $i$ in concentration bin $j$).  Bins in which the mean
occupation is $0$ or $1$ are given no dependence on concentration, since there is nothing to rearrange.  The small residual of the numerical inversion is subtracted uniformly in $\log_{10}c$, so that
\begin{equation}
  \sum_j p_{ij}\,N_{\rm cen}(M_i,c_j) = \langle N_{\rm cen}|M_i\rangle
  \label{eq:cons}
\end{equation}
holds in every bin to machine precision.

\paragraph{Mass bins of the mocks and of the model.}
The mocks rank the halos within mass bins of $0.02$ dex (Sec.~\ref{sec:mocks:ab}) but compare each rank with the halo's own $\langle N_{\rm cen}|M_i\rangle$, whereas the model solves Eq.~(\ref{eq:qdef}) for the threshold $c_q(M)$ in the fine bins of $1/2048$ dex.
The two agree as long as the occupation and the distribution of concentration vary little across a bin of $0.02$ dex.
To estimate the effect of this difference, we also solved for $c_q(M)$ in the same $0.02$-dex bins as the mocks: the offset of $\sab$ in the main result (Sec.~\ref{sec:res:main}) from its input then changes from $\num{main:sab:ftruth}\sigma$ to $\num{assume:pool:sab:ftruth}\sigma$.
We use the fine bins throughout and regard this change, about one standard deviation of $\sab$, as the systematic uncertainty associated with the binning.

\paragraph{Linear diagnostics.}
The diagnostics of Secs.~\ref{sec:res:nogo} and~\ref{sec:res:scale} linearize the model about the input parameters
$\boldsymbol\theta_0$.
The Jacobian $\mathsf J$ (data points by parameters) is computed by central differences, and the Fisher matrix is $\mathsf F = \mathsf J^{\sf T}\mathsf C^{-1}\mathsf J$, with $\mathsf C$ the covariance of the likelihood.
In this paragraph $\mathsf C$, $\mathbf d$ and $\mathbf m$ also include the number densities, when they are used.
When the rows of the data are grouped into blocks $b$ (bands in $k$ of $P_0$ and $P_2$, and the split number densities), the Gauss--Newton step from the input is a sum of contributions of the blocks,
\begin{equation}
  \begin{split}
  \delta\boldsymbol\theta &= \mathsf F^{-1}\mathsf J^{\sf T}\mathsf C^{-1}\,[\mathbf d - \mathbf m(\boldsymbol\theta_0)]\\
  &= \sum_b \mathsf F^{-1}\mathsf J_b^{\sf T}\,\{\mathsf C^{-1}[\mathbf d - \mathbf m(\boldsymbol\theta_0)]\}_b ,
  \end{split}
  \label{eq:gnstep}
\end{equation}
where $\mathbf d$ is a mock with a single seed.
The part of the assembly-bias signal that the occupation cannot absorb is measured from the response of the model at the input occupation, $\Delta\mathbf m = \mathbf m(\sab = 0.10) - \mathbf m(\text{no assembly bias})$, by removing the component that a linear change of the five occupation parameters produces:
\begin{equation}
  |\Delta\mathbf m_\perp|^2 = \Delta\mathbf m^{\sf T}\mathsf C^{-1}\Delta\mathbf m - \mathbf b^{\sf T}\mathsf F_{\rm h}^{-1}\mathbf b ,
  \qquad \mathbf b = \mathsf J_{\rm h}^{\sf T}\mathsf C^{-1}\Delta\mathbf m ,
  \label{eq:dmperp}
\end{equation}
where $\mathsf J_{\rm h}$ and $\mathsf F_{\rm h} = \mathsf J_{\rm h}^{\sf T}\mathsf C^{-1}\mathsf J_{\rm h}$ are built from the five occupation columns only.
Both quantities are computed for each choice of the data in the likelihood (the power spectrum alone, with the total number
density, with the split number densities), with the covariance of that choice.

\paragraph{Theory-error term.}
The term added to the covariance in Sec.~\ref{sec:res:scale} is
\begin{equation}
  \mathsf
  C_{\rm th}(k_i, k_j) = f_{\rm th}^2\,\bar P_0(k_i)\,\bar P_0(k_j)\,
  \exp\!\left[-\frac{(k_i - k_j)^2}{2\Delta k^2}\right] ,
  \label{eq:cth}
\end{equation}
added only between data points of the same multipole, with $f_{\rm th} = 0.01$ and $\Delta k = 0.1\hMpc$; $\bar P_0$ is the
monopole averaged over the seeds of the mocks, used for the quadrupole as well, which crosses zero.

\paragraph{Accuracy without sample variance.}
To test the model at $k < 0.05\hMpc$ without the sample variance of the one realization (Sec.~\ref{sec:res:valid}), we
compare it with a measurement in which the correlation function at large separations is replaced by the large-scale model of Appendix~\ref{app:cov} (the
hybrid measurement).  In real space at
$k = 0.004$--$0.05\hMpc$, the one-halo terms agree to within $\num{valid:reg:1h}$ percent and the two-halo terms to
$\num{valid:reg:2h:min}$--$\num{valid:reg:2h:max}$ percent, with the mocks above the model.

\section{Results of the individual fits}
\label{app:post}

This appendix gives the results of the fits of which the text quotes only some numbers.  Central values and intervals
follow the convention of Sec.~\ref{sec:data}.

\paragraph{Fits without the split number densities.}
For the fit of Sec.~\ref{sec:res:nogo} with the total number density, $\varepsilon$ at the MAP is $\num{nogo:ng:eps:map}$, the profile likelihood rises by less than one
above its minimum between $\varepsilon = \num{nogo:ng:eps:plo}$ and $\num{nogo:ng:eps:phi}$, and the chain is
$\num{nogo:ng:ntau}$ autocorrelation times long.  The chain for the power spectrum alone is $\num{nogo:p:ntau}$ autocorrelation times long, , and the statistical errors of the median and percentiles of $\varepsilon$ are at most a few percent.
The interval in which the profile rises by less than one starts at $\varepsilon = \num{nogo:p:eps:plo}$ and does not close
within the grid on which the profile was computed, which ends at $\varepsilon = \num{nogo:p:pflat:end}$; the minimum of the
profile, the MAP, is at $\varepsilon = \num{nogo:p:eps:map}$.

\paragraph{The main fit.}
In the posterior of the main fit, the correlation coefficients of $\sab$ are $\num{post:corr:logM1}$, $\num{post:corr:alpha}$ and $\num{post:corr:kappa}$ with the three satellite parameters
$\log_{10}M_1$, $\alpha$ and $\kappa$, and $\num{post:corr:logMmin}$ and $\num{post:corr:sigma_sq}$ with the two central
parameters $\log_{10}M_{\rm min}$ and $\sigma^2_{\log M}$.

\paragraph{Realizations.}
Table~\ref{tab:rea} gives the main fit applied to abr010 and to the mock without assembly bias on the three realizations,
without and with $\Delta\sigma^2_{\rm 2h}$ of Eq.~(\ref{eq:dsig}) (Sec.~\ref{sec:cond:rea}).

\begin{table*}
\centering
\caption{The main fit (Sec.~\ref{sec:res:main}) on the three realizations of the halos, for abr010 and for the mock
without assembly bias, without (top) and with (bottom) the parameter $\Delta\sigma^2_{\rm 2h}$ of
Eq.~(\ref{eq:dsig}).  Realization~0 is the one from which the model was built.  Without $\Delta\sigma^2_{\rm 2h}$, the mock without
assembly bias was fitted on realization~1 only.  For abr010 the third column gives
$\sab$ (input $0.10$) and its distance from the input; for the mock without assembly bias it gives the distance of
$\varepsilon = 1/\sab$ from zero.  The fourth column is the largest distance of the five occupation parameters from
their inputs, in units of their uncertainties, and the last $\Delta\sigma^2_{\rm 2h}$ in $(h^{-1}{\rm Mpc})^2$.
The narrow widths of $\sab$ on realizations 1 and 2 without $\Delta\sigma^2_{\rm 2h}$ do not mean better
measurements: far from the input occupation, $\sab$ is less degenerate with it.}
\label{tab:rea}
\small
\begin{tabular}{llccc}
\hline
mock & realization & $\sab$ or $\varepsilon$ & occupation & $\Delta\sigma^2_{\rm 2h}$ \\
\hline
abr010 & 0 & $\num{main:sab:med}^{\num{main:sab:hi}}_{\num{main:sab:lo}}$, $\num{main:sab:ftruth}\sigma$ & $\num{main:hodmax}$ & --- \\
abr010 & 1 & $\num{rea:n1:sab:med}^{\num{rea:n1:sab:hi}}_{\num{rea:n1:sab:lo}}$, $\num{rea:n1:sab:ftruth}\sigma$ & $\num{rea:n1:hodmax}$ & --- \\
abr010 & 2 & $\num{rea:n2:sab:med}^{\num{rea:n2:sab:hi}}_{\num{rea:n2:sab:lo}}$, $\num{rea:n2:sab:ftruth}\sigma$ & $\num{rea:n2:hodmax}$ & --- \\
vanilla & 1 & $\num{rea:vn1:eps:fzero}\sigma$ from 0 & $\num{rea:vn1:hodmax}$ & --- \\
\hline
abr010 & 0 & $\num{rea:d0:sab:med}^{\num{rea:d0:sab:hi}}_{\num{rea:d0:sab:lo}}$, $\num{rea:d0:sab:ftruth}\sigma$ & $\num{rea:d0:hodmax}$ & $\num{rea:d0:dsig:med} \pm \num{rea:d0:dsig:err}$ \\
abr010 & 1 & $\num{rea:d1:sab:med}^{\num{rea:d1:sab:hi}}_{\num{rea:d1:sab:lo}}$, $\num{rea:d1:sab:ftruth}\sigma$ & $\num{rea:d1:hodmax}$ & $\num{rea:d1:dsig:med} \pm \num{rea:d1:dsig:err}$ \\
abr010 & 2 & $\num{rea:d2:sab:med}^{\num{rea:d2:sab:hi}}_{\num{rea:d2:sab:lo}}$, $\num{rea:d2:sab:ftruth}\sigma$ & $\num{rea:d2:hodmax}$ & $\num{rea:d2:dsig:med} \pm \num{rea:d2:dsig:err}$ \\
vanilla & 0 & $\num{rea:vd0:eps:fzero}\sigma$ from 0 & $\num{rea:vd0:hodmax}$ & $\num{rea:vd0:dsig:med} \pm \num{rea:vd0:dsig:err}$ \\
vanilla & 1 & $\num{rea:vd1:eps:fzero}\sigma$ from 0 & $\num{rea:vd1:hodmax}$ & $\num{rea:vd1:dsig:med} \pm \num{rea:vd1:dsig:err}$ \\
vanilla & 2 & $\num{rea:vd2:eps:fzero}\sigma$ from 0 & $\num{rea:vd2:hodmax}$ & $\num{rea:vd2:dsig:med} \pm \num{rea:vd2:dsig:err}$ \\
\hline
\end{tabular}
\end{table*}

\paragraph{AP parameters.}
Table~\ref{tab:alpha} gives the model without assembly bias with the AP parameters $\alpha_\perp$ and
$\alpha_\parallel$ added, fitted with the total number density on the three realizations (Sec.~\ref{sec:cond:alpha}).
All twelve values of $\alpha$ for abr010 are negative, but so are those for the mock without assembly bias.  Averaged over the three realizations, the difference between the two
mocks, which is what ignoring the assembly bias does, is $\num{al:diff:perp}$ percent in $\alpha_\perp$ and
$\num{al:diff:para}$ percent in $\alpha_\parallel$ without $\Delta\sigma^2_{\rm 2h}$, and $\num{al:diff:dsig:perp}$ and
$\num{al:diff:dsig:para}$ percent with it.  Each is smaller than the uncertainty of a single fit.

\begin{table*}
\centering
\caption{The model without assembly bias with $\alpha_\perp$ and $\alpha_\parallel$ free, fitted to both multipoles to
$\kmax = 0.5\hMpc$ and the total number density on the three realizations.  The first six rows are abr010, whose
assembly bias is thereby ignored, without and with $\Delta\sigma^2_{\rm 2h}$; the last six are the mock without assembly
bias, for comparison.  Deviations from unity are in percent; each is followed by its distance from unity.  The last column is the largest distance of the five occupation parameters from
their inputs.  The deviations are medians of the posterior with half the width between its 16th and 84th percentiles.}
\label{tab:alpha}
\small
\begin{tabular}{lllccccc}
\hline
mock & realization & $\Delta\sigma^2_{\rm 2h}$ & $\alpha_\perp - 1$ [\%] & [$\sigma$] & $\alpha_\parallel - 1$ [\%] & [$\sigma$] & occupation [$\sigma$] \\
\hline
abr010 & 0 & no & $\num{al:n0:perp} \pm \num{al:n0:perp:err}$ & $\num{al:n0:perp:ft}$ & $\num{al:n0:para} \pm \num{al:n0:para:err}$ & $\num{al:n0:para:ft}$ & $\num{al:n0:hodmax}$ \\
abr010 & 1 & no & $\num{al:n1:perp} \pm \num{al:n1:perp:err}$ & $\num{al:n1:perp:ft}$ & $\num{al:n1:para} \pm \num{al:n1:para:err}$ & $\num{al:n1:para:ft}$ & $\num{al:n1:hodmax}$ \\
abr010 & 2 & no & $\num{al:n2:perp} \pm \num{al:n2:perp:err}$ & $\num{al:n2:perp:ft}$ & $\num{al:n2:para} \pm \num{al:n2:para:err}$ & $\num{al:n2:para:ft}$ & $\num{al:n2:hodmax}$ \\
\hline
abr010 & 0 & yes & $\num{al:d0:perp} \pm \num{al:d0:perp:err}$ & $\num{al:d0:perp:ft}$ & $\num{al:d0:para} \pm \num{al:d0:para:err}$ & $\num{al:d0:para:ft}$ & $\num{al:d0:hodmax}$ \\
abr010 & 1 & yes & $\num{al:d1:perp} \pm \num{al:d1:perp:err}$ & $\num{al:d1:perp:ft}$ & $\num{al:d1:para} \pm \num{al:d1:para:err}$ & $\num{al:d1:para:ft}$ & $\num{al:d1:hodmax}$ \\
abr010 & 2 & yes & $\num{al:d2:perp} \pm \num{al:d2:perp:err}$ & $\num{al:d2:perp:ft}$ & $\num{al:d2:para} \pm \num{al:d2:para:err}$ & $\num{al:d2:para:ft}$ & $\num{al:d2:hodmax}$ \\
\hline
vanilla & 0 & no & $\num{al:v0:perp} \pm \num{al:v0:perp:err}$ & $\num{al:v0:perp:ft}$ & $\num{al:v0:para} \pm \num{al:v0:para:err}$ & $\num{al:v0:para:ft}$ & $\num{al:v0:hodmax}$ \\
vanilla & 1 & no & $\num{al:v1:perp} \pm \num{al:v1:perp:err}$ & $\num{al:v1:perp:ft}$ & $\num{al:v1:para} \pm \num{al:v1:para:err}$ & $\num{al:v1:para:ft}$ & $\num{al:v1:hodmax}$ \\
vanilla & 2 & no & $\num{al:v2:perp} \pm \num{al:v2:perp:err}$ & $\num{al:v2:perp:ft}$ & $\num{al:v2:para} \pm \num{al:v2:para:err}$ & $\num{al:v2:para:ft}$ & $\num{al:v2:hodmax}$ \\
\hline
vanilla & 0 & yes & $\num{al:w0:perp} \pm \num{al:w0:perp:err}$ & $\num{al:w0:perp:ft}$ & $\num{al:w0:para} \pm \num{al:w0:para:err}$ & $\num{al:w0:para:ft}$ & $\num{al:w0:hodmax}$ \\
vanilla & 1 & yes & $\num{al:w1:perp} \pm \num{al:w1:perp:err}$ & $\num{al:w1:perp:ft}$ & $\num{al:w1:para} \pm \num{al:w1:para:err}$ & $\num{al:w1:para:ft}$ & $\num{al:w1:hodmax}$ \\
vanilla & 2 & yes & $\num{al:w2:perp} \pm \num{al:w2:perp:err}$ & $\num{al:w2:perp:ft}$ & $\num{al:w2:para} \pm \num{al:w2:para:err}$ & $\num{al:w2:para:ft}$ & $\num{al:w2:hodmax}$ \\
\hline
\end{tabular}
\end{table*}

\bibliographystyle{apsrev4-2}
\bibliography{refs}

@ARTICLE{Nishimichi+2019,
       author = {{Nishimichi}, Takahiro and {Takada}, Masahiro and {Takahashi}, Ryuichi and {Osato}, Ken and {Shirasaki}, Masato and {Oogi}, Taira and {Miyatake}, Hironao and {Oguri}, Masamune and {Murata}, Ryoma and {Kobayashi}, Yosuke and {Yoshida}, Naoki},
        title = "{Dark Quest. I. Fast and Accurate Emulation of Halo Clustering Statistics and Its Application to Galaxy Clustering}",
      journal = {\apj},
         year = 2019,
        month = oct,
       volume = {884},
       number = {1},
          eid = {29},
        pages = {29},
          doi = {10.3847/1538-4357/ab3719},
archivePrefix = {arXiv},
       eprint = {1811.09504},
 primaryClass = {astro-ph.CO},
       adsurl = {https://ui.adsabs.harvard.edu/abs/2019ApJ...884...29N}
}

@ARTICLE{Miyatake+2023,
       author = {{Miyatake}, Hironao and {Sugiyama}, Sunao and {Takada}, Masahiro and {Nishimichi}, Takahiro and {Li}, Xiangchong and {Shirasaki}, Masato and {More}, Surhud and {Kobayashi}, Yosuke and {Nishizawa}, Atsushi J. and {Rau}, Markus M. and {Zhang}, Tianqing and {Takahashi}, Ryuichi and {Dalal}, Roohi and {Mandelbaum}, Rachel and {Strauss}, Michael A. and {Hamana}, Takashi and {Oguri}, Masamune and {Osato}, Ken and {Luo}, Wentao and {Kannawadi}, Arun and {Hsieh}, Bau-Ching and {Armstrong}, Robert and {Bosch}, James and {Komiyama}, Yutaka and {Lupton}, Robert H. and {Lust}, Nate B. and {MacArthur}, Lauren A. and {Miyazaki}, Satoshi and {Murayama}, Hitoshi and {Okura}, Yuki and {Price}, Paul A. and {Sunayama}, Tomomi and {Tait}, Philip J. and {Tanaka}, Masayuki and {Wang}, Shiang-Yu},
        title = "{Hyper Suprime-Cam Year 3 results: Cosmology from galaxy clustering and weak lensing with HSC and SDSS using the emulator based halo model}",
      journal = {\prd},
         year = 2023,
        month = dec,
       volume = {108},
       number = {12},
          eid = {123517},
        pages = {123517},
          doi = {10.1103/PhysRevD.108.123517},
archivePrefix = {arXiv},
       eprint = {2304.00704},
 primaryClass = {astro-ph.CO},
       adsurl = {https://ui.adsabs.harvard.edu/abs/2023PhRvD.108l3517M}
}

@ARTICLE{Miyatake+2022a,
       author = {{Miyatake}, Hironao and {Kobayashi}, Yosuke and {Takada}, Masahiro and {Nishimichi}, Takahiro and {Shirasaki}, Masato and {Sugiyama}, Sunao and {Takahashi}, Ryuichi and {Osato}, Ken and {More}, Surhud and {Park}, Youngsoo},
        title = "{Cosmological inference from an emulator based halo model. I. Validation tests with HSC and SDSS mock catalogs}",
      journal = {\prd},
         year = 2022,
        month = oct,
       volume = {106},
       number = {8},
          eid = {083519},
        pages = {083519},
          doi = {10.1103/PhysRevD.106.083519},
archivePrefix = {arXiv},
       eprint = {2101.00113},
 primaryClass = {astro-ph.CO},
       adsurl = {https://ui.adsabs.harvard.edu/abs/2022PhRvD.106h3519M}
}

@ARTICLE{Tanaka+2026,
       author = {{Tanaka}, Satoshi and {Nishimichi}, Takahiro and {Kobayashi}, Yosuke},
        title = "{Dark Quest II: A Wide-Coverage Neural Network Emulator of the Nonlinear Matter Power Spectrum Across Extended Cosmologies}",
      journal = {arXiv e-prints},
         year = 2026,
        month = may,
          eid = {arXiv:2605.28596},
        pages = {arXiv:2605.28596},
          doi = {10.48550/arXiv.2605.28596},
archivePrefix = {arXiv},
       eprint = {2605.28596},
 primaryClass = {astro-ph.CO},
       adsurl = {https://ui.adsabs.harvard.edu/abs/2026arXiv260528596T}
}

@ARTICLE{Nishimichi+2026,
       author = {{Nishimichi}, Takahiro and {Tanaka}, Satoshi and {Yoshikawa}, Kohji},
        title = "{GINKAKU: Scalable Cosmological Structure Formation Simulation Code and Post-processing Pipeline}",
      journal = {arXiv e-prints},
         year = 2026,
        month = may,
          eid = {arXiv:2605.28581},
        pages = {arXiv:2605.28581},
          doi = {10.48550/arXiv.2605.28581},
archivePrefix = {arXiv},
       eprint = {2605.28581},
 primaryClass = {astro-ph.CO},
       adsurl = {https://ui.adsabs.harvard.edu/abs/2026arXiv260528581N}
}

@ARTICLE{Navarro+1997,
       author = {{Navarro}, Julio F. and {Frenk}, Carlos S. and {White}, Simon D.~M.},
        title = "{A Universal Density Profile from Hierarchical Clustering}",
      journal = {\apj},
         year = 1997,
        month = dec,
       volume = {490},
       number = {2},
        pages = {493-508},
          doi = {10.1086/304888},
archivePrefix = {arXiv},
       eprint = {astro-ph/9611107},
 primaryClass = {astro-ph},
       adsurl = {https://ui.adsabs.harvard.edu/abs/1997ApJ...490..493N}
}

@ARTICLE{Kaiser1987,
       author = {{Kaiser}, Nick},
        title = "{Clustering in real space and in redshift space}",
      journal = {\mnras},
         year = 1987,
        month = jul,
       volume = {227},
        pages = {1-21},
          doi = {10.1093/mnras/227.1.1},
       adsurl = {https://ui.adsabs.harvard.edu/abs/1987MNRAS.227....1K}
}

@ARTICLE{Diemer_Kravtsov2015,
       author = {{Diemer}, Benedikt and {Kravtsov}, Andrey V.},
        title = "{A Universal Model for Halo Concentrations}",
      journal = {\apj},
         year = 2015,
        month = jan,
       volume = {799},
       number = {1},
          eid = {108},
        pages = {108},
          doi = {10.1088/0004-637X/799/1/108},
archivePrefix = {arXiv},
       eprint = {1407.4730},
 primaryClass = {astro-ph.CO},
       adsurl = {https://ui.adsabs.harvard.edu/abs/2015ApJ...799..108D}
}

@ARTICLE{Diemer_Joyce2019,
       author = {{Diemer}, Benedikt and {Joyce}, Michael},
        title = "{An Accurate Physical Model for Halo Concentrations}",
      journal = {\apj},
         year = 2019,
        month = feb,
       volume = {871},
       number = {2},
          eid = {168},
        pages = {168},
          doi = {10.3847/1538-4357/aafad6},
archivePrefix = {arXiv},
       eprint = {1809.07326},
 primaryClass = {astro-ph.CO},
       adsurl = {https://ui.adsabs.harvard.edu/abs/2019ApJ...871..168D}
}

@ARTICLE{Behroozi+2013,
       author = {{Behroozi}, Peter S. and {Wechsler}, Risa H. and {Wu}, Hao-Yi},
        title = "{The ROCKSTAR Phase-space Temporal Halo Finder and the Velocity Offsets of Cluster Cores}",
      journal = {\apj},
         year = 2013,
        month = jan,
       volume = {762},
       number = {2},
          eid = {109},
        pages = {109},
          doi = {10.1088/0004-637X/762/2/109},
archivePrefix = {arXiv},
       eprint = {1110.4372},
 primaryClass = {astro-ph.CO},
       adsurl = {https://ui.adsabs.harvard.edu/abs/2013ApJ...762..109B}
}

@ARTICLE{Zheng+2005,
       author = {{Zheng}, Zheng and {Berlind}, Andreas A. and {Weinberg}, David H. and {Benson}, Andrew J. and {Baugh}, Carlton M. and {Cole}, Shaun and {Dav{\'e}}, Romeel and {Frenk}, Carlos S. and {Katz}, Neal and {Lacey}, Cedric G.},
        title = "{Theoretical Models of the Halo Occupation Distribution: Separating Central and Satellite Galaxies}",
      journal = {\apj},
         year = 2005,
        month = nov,
       volume = {633},
       number = {2},
        pages = {791-809},
          doi = {10.1086/466510},
archivePrefix = {arXiv},
       eprint = {astro-ph/0408564},
 primaryClass = {astro-ph},
       adsurl = {https://ui.adsabs.harvard.edu/abs/2005ApJ...633..791Z}
}

@ARTICLE{Li+2023,
       author = {{Li}, Xiangchong and {Zhang}, Tianqing and {Sugiyama}, Sunao and {Dalal}, Roohi and {Terasawa}, Ryo and {Rau}, Markus M. and {Mandelbaum}, Rachel and {Takada}, Masahiro and {More}, Surhud and {Strauss}, Michael A. and {Miyatake}, Hironao and {Shirasaki}, Masato and {Hamana}, Takashi and {Oguri}, Masamune and {Luo}, Wentao and {Nishizawa}, Atsushi J. and {Takahashi}, Ryuichi and {Nicola}, Andrina and {Osato}, Ken and {Kannawadi}, Arun and {Sunayama}, Tomomi and {Armstrong}, Robert and {Bosch}, James and {Komiyama}, Yutaka and {Lupton}, Robert H. and {Lust}, Nate B. and {MacArthur}, Lauren A. and {Miyazaki}, Satoshi and {Murayama}, Hitoshi and {Nishimichi}, Takahiro and {Okura}, Yuki and {Price}, Paul A. and {Tait}, Philip J. and {Tanaka}, Masayuki and {Wang}, Shiang-Yu},
        title = "{Hyper Suprime-Cam Year 3 results: Cosmology from cosmic shear two-point correlation functions}",
      journal = {\prd},
         year = 2023,
        month = dec,
       volume = {108},
       number = {12},
          eid = {123518},
        pages = {123518},
          doi = {10.1103/PhysRevD.108.123518},
archivePrefix = {arXiv},
       eprint = {2304.00702},
 primaryClass = {astro-ph.CO},
       adsurl = {https://ui.adsabs.harvard.edu/abs/2023PhRvD.108l3518L}
}

@ARTICLE{Dalal+2023,
       author = {{Dalal}, Roohi and {Li}, Xiangchong and {Nicola}, Andrina and {Zuntz}, Joe and {Strauss}, Michael A. and {Sugiyama}, Sunao and {Zhang}, Tianqing and {Rau}, Markus M. and {Mandelbaum}, Rachel and {Takada}, Masahiro and {More}, Surhud and {Miyatake}, Hironao and {Kannawadi}, Arun and {Shirasaki}, Masato and {Taniguchi}, Takanori and {Takahashi}, Ryuichi and {Osato}, Ken and {Hamana}, Takashi and {Oguri}, Masamune and {Nishizawa}, Atsushi J. and {Malag{\'o}n}, Andr{\'e}s A. Plazas and {Sunayama}, Tomomi and {Alonso}, David and {Slosar}, An{\v{z}}e and {Luo}, Wentao and {Armstrong}, Robert and {Bosch}, James and {Hsieh}, Bau-Ching and {Komiyama}, Yutaka and {Lupton}, Robert H. and {Lust}, Nate B. and {MacArthur}, Lauren A. and {Miyazaki}, Satoshi and {Murayama}, Hitoshi and {Nishimichi}, Takahiro and {Okura}, Yuki and {Price}, Paul A. and {Tait}, Philip J. and {Tanaka}, Masayuki and {Wang}, Shiang-Yu},
        title = "{Hyper Suprime-Cam Year 3 results: Cosmology from cosmic shear power spectra}",
      journal = {\prd},
         year = 2023,
        month = dec,
       volume = {108},
       number = {12},
          eid = {123519},
        pages = {123519},
          doi = {10.1103/PhysRevD.108.123519},
archivePrefix = {arXiv},
       eprint = {2304.00701},
 primaryClass = {astro-ph.CO},
       adsurl = {https://ui.adsabs.harvard.edu/abs/2023PhRvD.108l3519D}
}

@ARTICLE{Kobayashi+2020a,
       author = {{Kobayashi}, Yosuke and {Nishimichi}, Takahiro and {Takada}, Masahiro and {Takahashi}, Ryuichi},
        title = "{Cosmological information content in redshift-space power spectrum of SDSS-like galaxies in the quasinonlinear regime up to k =0.3 h Mpc$^{-1}$}",
      journal = {\prd},
         year = 2020,
        month = jan,
       volume = {101},
       number = {2},
          eid = {023510},
        pages = {023510},
          doi = {10.1103/PhysRevD.101.023510},
archivePrefix = {arXiv},
       eprint = {1907.08515},
 primaryClass = {astro-ph.CO},
       adsurl = {https://ui.adsabs.harvard.edu/abs/2020PhRvD.101b3510K}
}

@ARTICLE{Kobayashi+2020b,
       author = {{Kobayashi}, Yosuke and {Nishimichi}, Takahiro and {Takada}, Masahiro and {Takahashi}, Ryuichi and {Osato}, Ken},
        title = "{Accurate emulator for the redshift-space power spectrum of dark matter halos and its application to galaxy power spectrum}",
      journal = {\prd},
         year = 2020,
        month = sep,
       volume = {102},
       number = {6},
          eid = {063504},
        pages = {063504},
          doi = {10.1103/PhysRevD.102.063504},
archivePrefix = {arXiv},
       eprint = {2005.06122},
 primaryClass = {astro-ph.CO},
       adsurl = {https://ui.adsabs.harvard.edu/abs/2020PhRvD.102f3504K}
}

@ARTICLE{PlanckCollaboration+2020,
       author = {{Planck Collaboration}},
        title = "{Planck 2018 results. VI. Cosmological parameters}",
      journal = {\aap},
         year = 2020,
        month = sep,
       volume = {641},
          eid = {A6},
        pages = {A6},
          doi = {10.1051/0004-6361/201833910},
archivePrefix = {arXiv},
       eprint = {1807.06209},
 primaryClass = {astro-ph.CO},
       adsurl = {https://ui.adsabs.harvard.edu/abs/2020A&A...641A...6P}
}

@ARTICLE{Dawson+2013,
       author = {{Dawson}, Kyle S. and {Schlegel}, David J. and {Ahn}, Christopher P. and {Anderson}, Scott F. and {Aubourg}, {\'E}ric and {Bailey}, Stephen and {Barkhouser}, Robert H. and {Bautista}, Julian E. and {Beifiori}, Alessandra and {Berlind}, Andreas A. and {Bhardwaj}, Vaishali and {Bizyaev}, Dmitry and {Blake}, Cullen H. and {Blanton}, Michael R. and {Blomqvist}, Michael and {Bolton}, Adam S. and {Borde}, Arnaud and {Bovy}, Jo and {Brandt}, W.~N. and {Brewington}, Howard and {Brinkmann}, Jon and {Brown}, Peter J. and {Brownstein}, Joel R. and {Bundy}, Kevin and {Busca}, N.~G. and {Carithers}, William and {Carnero}, Aurelio R. and {Carr}, Michael A. and {Chen}, Yanmei and {Comparat}, Johan and {Connolly}, Natalia and {Cope}, Frances and {Croft}, Rupert A.~C. and {Cuesta}, Antonio J. and {da Costa}, Luiz N. and {Davenport}, James R.~A. and {Delubac}, Timoth{\'e}e and {de Putter}, Roland and {Dhital}, Saurav and {Ealet}, Anne and {Ebelke}, Garrett L. and {Eisenstein}, Daniel J. and {Escoffier}, S. and {Fan}, Xiaohui and {Filiz Ak}, N. and {Finley}, Hayley and {Font-Ribera}, Andreu and {G{\'e}nova-Santos}, R. and {Gunn}, James E. and {Guo}, Hong and {Haggard}, Daryl and {Hall}, Patrick B. and {Hamilton}, Jean-Christophe and {Harris}, Ben and {Harris}, David W. and {Ho}, Shirley and {Hogg}, David W. and {Holder}, Diana and {Honscheid}, Klaus and {Huehnerhoff}, Joe and {Jordan}, Beatrice and {Jordan}, Wendell P. and {Kauffmann}, Guinevere and {Kazin}, Eyal A. and {Kirkby}, David and {Klaene}, Mark A. and {Kneib}, Jean-Paul and {Le Goff}, Jean-Marc and {Lee}, Khee-Gan and {Long}, Daniel C. and {Loomis}, Craig P. and {Lundgren}, Britt and {Lupton}, Robert H. and {Maia}, Marcio A.~G. and {Makler}, Martin and {Malanushenko}, Elena and {Malanushenko}, Viktor and {Mandelbaum}, Rachel and {Manera}, Marc and {Maraston}, Claudia and {Margala}, Daniel and {Masters}, Karen L. and {McBride}, Cameron K. and {McDonald}, Patrick and {McGreer}, Ian D. and {McMahon}, Richard G. and {Mena}, Olga and {Miralda-Escud{\'e}}, Jordi and {Montero-Dorta}, Antonio D. and {Montesano}, Francesco and {Muna}, Demitri and {Myers}, Adam D. and {Naugle}, Tracy and {Nichol}, Robert C. and {Noterdaeme}, Pasquier and {Nuza}, Sebasti{\'a}n E. and {Olmstead}, Matthew D. and {Oravetz}, Audrey and {Oravetz}, Daniel J. and {Owen}, Russell and {Padmanabhan}, Nikhil and {Palanque-Delabrouille}, Nathalie and {Pan}, Kaike and {Parejko}, John K. and {P{\^a}ris}, Isabelle and {Percival}, Will J. and {P{\'e}rez-Fournon}, Ismael and {P{\'e}rez-R{\`a}fols}, Ignasi and {Petitjean}, Patrick and {Pfaffenberger}, Robert and {Pforr}, Janine and {Pieri}, Matthew M. and {Prada}, Francisco and {Price-Whelan}, Adrian M. and {Raddick}, M. Jordan and {Rebolo}, Rafael and {Rich}, James and {Richards}, Gordon T. and {Rockosi}, Constance M. and {Roe}, Natalie A. and {Ross}, Ashley J. and {Ross}, Nicholas P. and {Rossi}, Graziano and {Rubi{\~n}o-Martin}, J.~A. and {Samushia}, Lado and {S{\'a}nchez}, Ariel G. and {Sayres}, Conor and {Schmidt}, Sarah J. and {Schneider}, Donald P. and {Sc{\'o}ccola}, C.~G. and {Seo}, Hee-Jong and {Shelden}, Alaina and {Sheldon}, Erin and {Shen}, Yue and {Shu}, Yiping and {Slosar}, An{\v{z}}e and {Smee}, Stephen A. and {Snedden}, Stephanie A. and {Stauffer}, Fritz and {Steele}, Oliver and {Strauss}, Michael A. and {Streblyanska}, Alina and {Suzuki}, Nao and {Swanson}, Molly E.~C. and {Tal}, Tomer and {Tanaka}, Masayuki and {Thomas}, Daniel and {Tinker}, Jeremy L. and {Tojeiro}, Rita and {Tremonti}, Christy A. and {Vargas Maga{\~n}a}, M. and {Verde}, Licia and {Viel}, Matteo and {Wake}, David A. and {Watson}, Mike and {Weaver}, Benjamin A. and {Weinberg}, David H. and {Weiner}, Benjamin J. and {West}, Andrew A. and {White}, Martin and {Wood-Vasey}, W.~M. and {Yeche}, Christophe and {Zehavi}, Idit and {Zhao}, Gong-Bo and {Zheng}, Zheng},
        title = "{The Baryon Oscillation Spectroscopic Survey of SDSS-III}",
      journal = {\aj},
         year = 2013,
        month = jan,
       volume = {145},
       number = {1},
          eid = {10},
        pages = {10},
          doi = {10.1088/0004-6256/145/1/10},
archivePrefix = {arXiv},
       eprint = {1208.0022},
 primaryClass = {astro-ph.CO},
       adsurl = {https://ui.adsabs.harvard.edu/abs/2013AJ....145...10D}
}

@ARTICLE{Wright+2025,
       author = {{Wright}, Angus H. and {St{\"o}lzner}, Benjamin and {Asgari}, Marika and {Bilicki}, Maciej and {Giblin}, Benjamin and {Heymans}, Catherine and {Hildebrandt}, Hendrik and {Hoekstra}, Henk and {Joachimi}, Benjamin and {Kuijken}, Konrad and {Li}, Shun-Sheng and {Reischke}, Robert and {von Wietersheim-Kramsta}, Maximilian and {Yoon}, Mijin and {Burger}, Pierre and {Chisari}, Nora Elisa and {de Jong}, Jelte and {Dvornik}, Andrej and {Georgiou}, Christos and {Harnois-D{\'e}raps}, Joachim and {Jalan}, Priyanka and {William}, Anjitha John and {Joudaki}, Shahab and {Lesci}, Giorgio Francesco and {Linke}, Laila and {Loureiro}, Arthur and {Mahony}, Constance and {Maturi}, Matteo and {Miller}, Lance and {Moscardini}, Lauro and {Napolitano}, Nicola R. and {Porth}, Lucas and {Radovich}, Mario and {Schneider}, Peter and {Tr{\"o}ster}, Tilman and {Valentijn}, Edwin and {Wittje}, Anna and {Yan}, Ziang and {Zhang}, Yun-Hao},
        title = "{KiDS-Legacy: Cosmological constraints from cosmic shear with the complete Kilo-Degree Survey}",
      journal = {\aap},
         year = 2025,
        month = nov,
       volume = {703},
          eid = {A158},
        pages = {A158},
          doi = {10.1051/0004-6361/202554908},
archivePrefix = {arXiv},
       eprint = {2503.19441},
 primaryClass = {astro-ph.CO},
       adsurl = {https://ui.adsabs.harvard.edu/abs/2025A&A...703A.158W}
}

@ARTICLE{Heymans+2021,
       author = {{Heymans}, Catherine and {Tr{\"o}ster}, Tilman and {Asgari}, Marika and {Blake}, Chris and {Hildebrandt}, Hendrik and {Joachimi}, Benjamin and {Kuijken}, Konrad and {Lin}, Chieh-An and {S{\'a}nchez}, Ariel G. and {van den Busch}, Jan Luca and {Wright}, Angus H. and {Amon}, Alexandra and {Bilicki}, Maciej and {de Jong}, Jelte and {Crocce}, Martin and {Dvornik}, Andrej and {Erben}, Thomas and {Fortuna}, Maria Cristina and {Getman}, Fedor and {Giblin}, Benjamin and {Glazebrook}, Karl and {Hoekstra}, Henk and {Joudaki}, Shahab and {Kannawadi}, Arun and {K{\"o}hlinger}, Fabian and {Lidman}, Chris and {Miller}, Lance and {Napolitano}, Nicola R. and {Parkinson}, David and {Schneider}, Peter and {Shan}, HuanYuan and {Valentijn}, Edwin A. and {Verdoes Kleijn}, Gijs and {Wolf}, Christian},
        title = "{KiDS-1000 Cosmology: Multi-probe weak gravitational lensing and spectroscopic galaxy clustering constraints}",
      journal = {\aap},
         year = 2021,
        month = feb,
       volume = {646},
          eid = {A140},
        pages = {A140},
          doi = {10.1051/0004-6361/202039063},
archivePrefix = {arXiv},
       eprint = {2007.15632},
 primaryClass = {astro-ph.CO},
       adsurl = {https://ui.adsabs.harvard.edu/abs/2021A&A...646A.140H}
}

@ARTICLE{Leauthaud+2017,
       author = {{Leauthaud}, Alexie and {Saito}, Shun and {Hilbert}, Stefan and {Barreira}, Alexandre and {More}, Surhud and {White}, Martin and {Alam}, Shadab and {Behroozi}, Peter and {Bundy}, Kevin and {Coupon}, Jean and {Erben}, Thomas and {Heymans}, Catherine and {Hildebrandt}, Hendrik and {Mandelbaum}, Rachel and {Miller}, Lance and {Moraes}, Bruno and {Pereira}, Maria E.~S. and {Rodr{\'\i}guez-Torres}, Sergio A. and {Schmidt}, Fabian and {Shan}, Huan-Yuan and {Viel}, Matteo and {Villaescusa-Navarro}, Francisco},
        title = "{Lensing is low: cosmology, galaxy formation or new physics?}",
      journal = {\mnras},
         year = 2017,
        month = may,
       volume = {467},
       number = {3},
        pages = {3024-3047},
          doi = {10.1093/mnras/stx258},
archivePrefix = {arXiv},
       eprint = {1611.08606},
 primaryClass = {astro-ph.CO},
       adsurl = {https://ui.adsabs.harvard.edu/abs/2017MNRAS.467.3024L}
}

@ARTICLE{Amon+2023,
       author = {{Amon}, A. and {Robertson}, N.~C. and {Miyatake}, H. and {Heymans}, C. and {White}, M. and {DeRose}, J. and {Yuan}, S. and {Wechsler}, R.~H. and {Varga}, T.~N. and {Bocquet}, S. and {Dvornik}, A. and {More}, S. and {Ross}, A.~J. and {Hoekstra}, H. and {Alarcon}, A. and {Asgari}, M. and {Blazek}, J. and {Campos}, A. and {Chen}, R. and {Choi}, A. and {Crocce}, M. and {Diehl}, H.~T. and {Doux}, C. and {Eckert}, K. and {Elvin-Poole}, J. and {Everett}, S. and {Fert{\'e}}, A. and {Gatti}, M. and {Giannini}, G. and {Gruen}, D. and {Gruendl}, R.~A. and {Hartley}, W.~G. and {Herner}, K. and {Hildebrandt}, H. and {Huang}, S. and {Huff}, E.~M. and {Joachimi}, B. and {Lee}, S. and {MacCrann}, N. and {Myles}, J. and {Navarro-Alsina}, A. and {Nishimichi}, T. and {Prat}, J. and {Secco}, L.~F. and {Sevilla-Noarbe}, I. and {Sheldon}, E. and {Shin}, T. and {Tr{\"o}ster}, T. and {Troxel}, M.~A. and {Tutusaus}, I. and {Wright}, A.~H. and {Yin}, B. and {Aguena}, M. and {Allam}, S. and {Annis}, J. and {Bacon}, D. and {Bilicki}, M. and {Brooks}, D. and {Burke}, D.~L. and {Carnero Rosell}, A. and {Carretero}, J. and {Castander}, F.~J. and {Cawthon}, R. and {Costanzi}, M. and {da Costa}, L.~N. and {Pereira}, M.~E.~S. and {de Jong}, J. and {De Vicente}, J. and {Desai}, S. and {Dietrich}, J.~P. and {Doel}, P. and {Ferrero}, I. and {Frieman}, J. and {Garc{\'\i}a-Bellido}, J. and {Gerdes}, D.~W. and {Gschwend}, J. and {Gutierrez}, G. and {Hinton}, S.~R. and {Hollowood}, D.~L. and {Honscheid}, K. and {Huterer}, D. and {Kannawadi}, A. and {Kuehn}, K. and {Kuropatkin}, N. and {Lahav}, O. and {Lima}, M. and {Maia}, M.~A.~G. and {Marshall}, J.~L. and {Menanteau}, F. and {Miquel}, R. and {Mohr}, J.~J. and {Morgan}, R. and {Muir}, J. and {Paz-Chinch{\'o}n}, F. and {Pieres}, A. and {Plazas Malag{\'o}n}, A.~A. and {Porredon}, A. and {Rodriguez-Monroy}, M. and {Roodman}, A. and {Sanchez}, E. and {Serrano}, S. and {Shan}, H. and {Suchyta}, E. and {Swanson}, M.~E.~C. and {Tarle}, G. and {Thomas}, D. and {To}, C. and {Zhang}, Y.},
        title = "{Consistent lensing and clustering in a low-S$_{8}$ Universe with BOSS, DES Year 3, HSC Year 1, and KiDS-1000}",
      journal = {\mnras},
         year = 2023,
        month = jan,
       volume = {518},
       number = {1},
        pages = {477-503},
          doi = {10.1093/mnras/stac2938},
archivePrefix = {arXiv},
       eprint = {2202.07440},
 primaryClass = {astro-ph.CO},
       adsurl = {https://ui.adsabs.harvard.edu/abs/2023MNRAS.518..477A}
}

@ARTICLE{Miyatake+2022b,
       author = {{Miyatake}, Hironao and {Sugiyama}, Sunao and {Takada}, Masahiro and {Nishimichi}, Takahiro and {Shirasaki}, Masato and {Kobayashi}, Yosuke and {Mandelbaum}, Rachel and {More}, Surhud and {Oguri}, Masamune and {Osato}, Ken and {Park}, Youngsoo and {Takahashi}, Ryuichi and {Coupon}, Jean and {Hikage}, Chiaki and {Hsieh}, Bau-Ching and {Komiyama}, Yutaka and {Leauthaud}, Alexie and {Li}, Xiangchong and {Luo}, Wentao and {Lupton}, Robert H. and {Miyazaki}, Satoshi and {Murayama}, Hitoshi and {Nishizawa}, Atsushi J. and {Price}, Paul A. and {Simet}, Melanie and {Speagle}, Joshua S. and {Strauss}, Michael A. and {Tanaka}, Masayuki and {Yoshida}, Naoki},
        title = "{Cosmological inference from an emulator based halo model. II. Joint analysis of galaxy-galaxy weak lensing and galaxy clustering from HSC-Y1 and SDSS}",
      journal = {\prd},
         year = 2022,
        month = oct,
       volume = {106},
       number = {8},
          eid = {083520},
        pages = {083520},
          doi = {10.1103/PhysRevD.106.083520},
archivePrefix = {arXiv},
       eprint = {2111.02419},
 primaryClass = {astro-ph.CO},
       adsurl = {https://ui.adsabs.harvard.edu/abs/2022PhRvD.106h3520M}
}

@ARTICLE{DESCollaboration+2026,
       author = {{DES Collaboration} and {Abbott}, T.~M.~C. and {Adamow}, M. and {Aguena}, M. and {Alarcon}, A. and {Allam}, S.~S. and {Alves}, O. and {Amon}, A. and {Anbajagane}, D. and {Andrade-Oliveira}, F. and {Avila}, S. and {Bacon}, D. and {Baxter}, E.~J. and {Beas-Gonzalez}, J. and {Bechtol}, K. and {Becker}, M.~R. and {Bernstein}, G.~M. and {Bertin}, E. and {Blazek}, J. and {Bocquet}, S. and {Brooks}, D. and {Brout}, D. and {Camacho}, H. and {Camacho-Ciurana}, G. and {Camilleri}, R. and {Campailla}, G. and {Campos}, A. and {Carnero Rosell}, A. and {Carrasco Kind}, M. and {Carretero}, J. and {Carrilho}, P. and {Castander}, F.~J. and {Cawthon}, R. and {Chang}, C. and {Choi}, A. and {Coloma-Nadal}, J.~M. and {Costanzi}, M. and {Crocce}, M. and {d'Assignies}, W. and {da Costa}, L.~N. and {da Silva Pereira}, M.~E. and {Davis}, T.~M. and {De Vicente}, J. and {DeRose}, J. and {Diehl}, H.~T. and {Dodelson}, S. and {Doel}, P. and {Doux}, C. and {Drlica-Wagner}, A. and {Eifler}, T.~F. and {Elvin-Poole}, J. and {Estrada}, J. and {Everett}, S. and {Evrard}, A.~E. and {Fang}, J. and {Farahi}, A. and {Fert{\'e}}, A. and {Flaugher}, B. and {Fosalba}, P. and {Frieman}, J. and {Garc{\'\i}a-Bellido}, J. and {Gatti}, M. and {Gaztanaga}, E. and {Giannini}, G. and {Giles}, P. and {Glazebrook}, K. and {Gorsuch}, M. and {Gruen}, D. and {Gruendl}, R.~A. and {Gschwend}, J. and {Gutierrez}, G. and {Harrison}, I. and {Hartley}, W.~G. and {Henning}, E. and {Herner}, K. and {Hinton}, S.~R. and {Hollowood}, D.~L. and {Honscheid}, K. and {Huff}, E.~M. and {Huterer}, D. and {Jain}, B. and {James}, D.~J. and {Jarvis}, M. and {Jeffrey}, N. and {Jeltema}, T. and {Kacprzak}, T. and {Kent}, S. and {Kovacs}, A. and {Krause}, E. and {Kron}, R. and {Kuehn}, K. and {Lahav}, O. and {Lee}, S. and {Legnani}, E. and {Lidman}, C. and {Lin}, H. and {MacCrann}, N. and {Manera}, M. and {Manning}, T. and {Marshall}, J.~L. and {Mau}, S. and {McCullough}, J. and {Mena-Fern{\'a}ndez}, J. and {Menanteau}, F. and {Miquel}, R. and {Mohr}, J.~J. and {Muir}, J. and {Myles}, J. and {Nichol}, R.~C. and {Nord}, B. and {O'Donnell}, J.~H. and {Ogando}, R.~L.~C. and {Palmese}, A. and {Paterno}, M. and {Peoples}, J. and {Percival}, W.~J. and {Petravick}, D. and {Pieres}, A. and {Plazas Malag{\'o}n}, A.~A. and {Porredon}, A. and {Pourtsidou}, A. and {Prat}, J. and {Preston}, C. and {Raveri}, M. and {Riquelme}, W. and {Rodriguez-Monroy}, M. and {Rogozenski}, P. and {Romer}, A.~K. and {Roodman}, A. and {Rosenfeld}, R. and {Ross}, A.~J. and {Rozo}, E. and {Rykoff}, E.~S. and {Samuroff}, S. and {S{\'a}nchez}, C. and {Sanchez}, E. and {Sanchez Cid}, D. and {Schutt}, T. and {Sevilla-Noarbe}, I. and {Sheldon}, E. and {Sherman}, N. and {Shin}, T. and {Smith}, M. and {Soares-Santos}, M. and {Suchyta}, E. and {Swanson}, M.~E.~C. and {Tabbutt}, M. and {Tarle}, G. and {Thomas}, D. and {To}, C. and {Tong}, A. and {Toribio San Cipriano}, L. and {Troxel}, M.~A. and {Tsedrik}, M. and {Tucker}, D.~L. and {Vikram}, V. and {Walker}, A.~R. and {Weaverdyck}, N. and {Wechsler}, R.~H. and {Weinberg}, D.~H. and {Weller}, J. and {Wetzell}, V. and {Whyley}, A. and {Wilkinson}, R.~D. and {Wiseman}, P. and {Wu}, H.-Y. and {Yamamoto}, M. and {Yanny}, B. and {Yin}, B. and {Zacharegkas}, G. and {Zhang}, Y. and {Zuntz}, J.},
        title = "{Dark Energy Survey Year 6 Results: Cosmological Constraints from Galaxy Clustering and Weak Lensing}",
      journal = {arXiv e-prints},
         year = 2026,
        month = jan,
          eid = {arXiv:2601.14559},
        pages = {arXiv:2601.14559},
          doi = {10.48550/arXiv.2601.14559},
archivePrefix = {arXiv},
       eprint = {2601.14559},
 primaryClass = {astro-ph.CO},
       adsurl = {https://ui.adsabs.harvard.edu/abs/2026arXiv260114559D}
}

@ARTICLE{Zentner+2014,
       author = {{Zentner}, Andrew R. and {Hearin}, Andrew P. and {van den Bosch}, Frank C.},
        title = "{Galaxy assembly bias: a significant source of systematic error in the galaxy-halo relationship}",
      journal = {\mnras},
         year = 2014,
        month = oct,
       volume = {443},
       number = {4},
        pages = {3044-3067},
          doi = {10.1093/mnras/stu1383},
archivePrefix = {arXiv},
       eprint = {1311.1818},
 primaryClass = {astro-ph.CO},
       adsurl = {https://ui.adsabs.harvard.edu/abs/2014MNRAS.443.3044Z}
}

@ARTICLE{Zentner+2019,
       author = {{Zentner}, Andrew R. and {Hearin}, Andrew and {van den Bosch}, Frank C. and {Lange}, Johannes U. and {Villarreal}, Antonia Sierra},
        title = "{Constraints on assembly bias from galaxy clustering}",
      journal = {\mnras},
         year = 2019,
        month = may,
       volume = {485},
       number = {1},
        pages = {1196-1209},
          doi = {10.1093/mnras/stz470},
archivePrefix = {arXiv},
       eprint = {1606.07817},
 primaryClass = {astro-ph.GA},
       adsurl = {https://ui.adsabs.harvard.edu/abs/2019MNRAS.485.1196Z}
}

@ARTICLE{Yuan+2021,
       author = {{Yuan}, Sihan and {Hadzhiyska}, Boryana and {Bose}, Sownak and {Eisenstein}, Daniel J. and {Guo}, Hong},
        title = "{Evidence for galaxy assembly bias in BOSS CMASS redshift-space galaxy correlation function}",
      journal = {\mnras},
         year = 2021,
        month = apr,
       volume = {502},
       number = {3},
        pages = {3582-3598},
          doi = {10.1093/mnras/stab235},
archivePrefix = {arXiv},
       eprint = {2010.04182},
 primaryClass = {astro-ph.CO},
       adsurl = {https://ui.adsabs.harvard.edu/abs/2021MNRAS.502.3582Y}
}

@ARTICLE{Hearin+2016,
       author = {{Hearin}, Andrew P. and {Zentner}, Andrew R. and {van den Bosch}, Frank C. and {Campbell}, Duncan and {Tollerud}, Erik},
        title = "{Introducing decorated HODs: modelling assembly bias in the galaxy-halo connection}",
      journal = {\mnras},
         year = 2016,
        month = aug,
       volume = {460},
       number = {3},
        pages = {2552-2570},
          doi = {10.1093/mnras/stw840},
archivePrefix = {arXiv},
       eprint = {1512.03050},
 primaryClass = {astro-ph.CO},
       adsurl = {https://ui.adsabs.harvard.edu/abs/2016MNRAS.460.2552H}
}

@ARTICLE{McClintock+2019,
       author = {{McClintock}, T. and {Varga}, T.~N. and {Gruen}, D. and {Rozo}, E. and {Rykoff}, E.~S. and {Shin}, T. and {Melchior}, P. and {DeRose}, J. and {Seitz}, S. and {Dietrich}, J.~P. and {Sheldon}, E. and {Zhang}, Y. and {von der Linden}, A. and {Jeltema}, T. and {Mantz}, A.~B. and {Romer}, A.~K. and {Allen}, S. and {Becker}, M.~R. and {Bermeo}, A. and {Bhargava}, S. and {Costanzi}, M. and {Everett}, S. and {Farahi}, A. and {Hamaus}, N. and {Hartley}, W.~G. and {Hollowood}, D.~L. and {Hoyle}, B. and {Israel}, H. and {Li}, P. and {MacCrann}, N. and {Morris}, G. and {Palmese}, A. and {Plazas}, A.~A. and {Pollina}, G. and {Rau}, M.~M. and {Simet}, M. and {Soares-Santos}, M. and {Troxel}, M.~A. and {Vergara Cervantes}, C. and {Wechsler}, R.~H. and {Zuntz}, J. and {Abbott}, T.~M.~C. and {Abdalla}, F.~B. and {Allam}, S. and {Annis}, J. and {Avila}, S. and {Bridle}, S.~L. and {Brooks}, D. and {Burke}, D.~L. and {Carnero Rosell}, A. and {Carrasco Kind}, M. and {Carretero}, J. and {Castander}, F.~J. and {Crocce}, M. and {Cunha}, C.~E. and {D'Andrea}, C.~B. and {da Costa}, L.~N. and {Davis}, C. and {De Vicente}, J. and {Diehl}, H.~T. and {Doel}, P. and {Drlica-Wagner}, A. and {Evrard}, A.~E. and {Flaugher}, B. and {Fosalba}, P. and {Frieman}, J. and {Garc{\'\i}a-Bellido}, J. and {Gaztanaga}, E. and {Gerdes}, D.~W. and {Giannantonio}, T. and {Gruendl}, R.~A. and {Gutierrez}, G. and {Honscheid}, K. and {James}, D.~J. and {Kirk}, D. and {Krause}, E. and {Kuehn}, K. and {Lahav}, O. and {Li}, T.~S. and {Lima}, M. and {March}, M. and {Marshall}, J.~L. and {Menanteau}, F. and {Miquel}, R. and {Mohr}, J.~J. and {Nord}, B. and {Ogando}, R.~L.~C. and {Roodman}, A. and {Sanchez}, E. and {Scarpine}, V. and {Schindler}, R. and {Sevilla-Noarbe}, I. and {Smith}, M. and {Smith}, R.~C. and {Sobreira}, F. and {Suchyta}, E. and {Swanson}, M.~E.~C. and {Tarle}, G. and {Tucker}, D.~L. and {Vikram}, V. and {Walker}, A.~R. and {Weller}, J. and {DES Collaboration}},
        title = "{Dark Energy Survey Year 1 results: weak lensing mass calibration of redMaPPer galaxy clusters}",
      journal = {\mnras},
         year = 2019,
        month = jan,
       volume = {482},
       number = {1},
        pages = {1352-1378},
          doi = {10.1093/mnras/sty2711},
archivePrefix = {arXiv},
       eprint = {1805.00039},
 primaryClass = {astro-ph.CO},
       adsurl = {https://ui.adsabs.harvard.edu/abs/2019MNRAS.482.1352M}
}

@ARTICLE{Wang+2024,
       author = {{Wang}, Yirong and {Yang}, Xiaohu and {Gu}, Yizhou and {Xu}, Xiaoju and {Xu}, Haojie and {Wang}, Yuyu and {Katsianis}, Antonios and {Han}, Jiaxin and {He}, Min and {Zheng}, Yunliang and {Li}, Qingyang and {Wang}, Yaru and {Hong}, Wensheng and {Wang}, Jiaqi and {Tan}, Zhenlin and {Zou}, Hu and {Lange}, Johannes Ulf and {Hahn}, ChangHoon and {Behroozi}, Peter and {Aguilar}, Jessica Nicole and {Ahlen}, Steven and {Brooks}, David and {Claybaugh}, Todd and {Cole}, Shaun and {de la Macorra}, Axel and {Dey}, Biprateep and {Doel}, Peter and {Forero-Romero}, Jaime E. and {Honscheid}, Klaus and {Kehoe}, Robert and {Kisner}, Theodore and {Lambert}, Andrew and {Manera}, Marc and {Meisner}, Aaron and {Miquel}, Ramon and {Moustakas}, John and {Nie}, Jundan and {Poppett}, Claire and {Rezaie}, Mehdi and {Rossi}, Graziano and {Sanchez}, Eusebio and {Schubnell}, Michael and {Tarl{\'e}}, Gregory and {Weaver}, Benjamin Alan and {Zhou}, Zhimin},
        title = "{Measuring the Conditional Luminosity and Stellar Mass Functions of Galaxies by Combining the Dark Energy Spectroscopic Instrument Legacy Imaging Surveys Data Release 9, Survey Validation 3, and Year 1 Data}",
      journal = {\apj},
         year = 2024,
        month = aug,
       volume = {971},
       number = {1},
          eid = {119},
        pages = {119},
          doi = {10.3847/1538-4357/ad5294},
archivePrefix = {arXiv},
       eprint = {2312.17459},
 primaryClass = {astro-ph.GA},
       adsurl = {https://ui.adsabs.harvard.edu/abs/2024ApJ...971..119W}
}

@ARTICLE{Zhao+2025,
       author = {{Zhao}, Dingyi and {Peng}, Yingjie and {Jing}, Yipeng and {Yang}, Xiaohu and {Ho}, Luis C. and {Renzini}, Alvio and {Gallazzi}, Anna R. and {Lyu}, Cheqiu and {Maiolino}, Roberto and {Dou}, Jing and {Gao}, Zeyu and {Gu}, Qiusheng and {Mannucci}, Filippo and {Mo}, Houjun and {Wang}, Bitao and {Wang}, Enci and {Wang}, Kai and {Wang}, Yu-Chen and {Xu}, Bingxiao and {Yuan}, Feng and {Zhu}, Xingye},
        title = "{From Halos to Galaxies. VI. Improved Halo Mass Estimation for SDSS Groups and Measurement of the Halo Mass Function}",
      journal = {\apj},
         year = 2025,
        month = jan,
       volume = {979},
       number = {1},
          eid = {42},
        pages = {42},
          doi = {10.3847/1538-4357/ad991f},
archivePrefix = {arXiv},
       eprint = {2408.12442},
 primaryClass = {astro-ph.GA},
       adsurl = {https://ui.adsabs.harvard.edu/abs/2025ApJ...979...42Z}
}

@ARTICLE{Salcedo+2022,
       author = {{Salcedo}, Andr{\'e}s N. and {Zu}, Ying and {Zhang}, Youcai and {Wang}, Huiyuan and {Yang}, Xiaohu and {Wu}, Yiheng and {Jing}, Yipeng and {Mo}, Houjun and {Weinberg}, David H.},
        title = "{Elucidating galaxy assembly bias in SDSS}",
      journal = {Science China Physics, Mechanics, and Astronomy},
         year = 2022,
        month = oct,
       volume = {65},
       number = {10},
          eid = {109811},
        pages = {109811},
          doi = {10.1007/s11433-022-1955-7},
archivePrefix = {arXiv},
       eprint = {2010.04176},
 primaryClass = {astro-ph.CO},
       adsurl = {https://ui.adsabs.harvard.edu/abs/2022SCPMA..6509811S}
}

@ARTICLE{Findlay+2025,
       author = {{Findlay}, N. and {Nadathur}, S. and {Percival}, W.~J. and {de Mattia}, A. and {Zarrouk}, P. and {Gil-Mar{\'\i}n}, H. and {Alves}, O. and {Mena-Fern{\'a}ndez}, J. and {Garcia-Quintero}, C. and {Rocher}, A. and {Ahlen}, S. and {Bianchi}, D. and {Brooks}, D. and {Claybaugh}, T. and {Cole}, S. and {de la Macorra}, A. and {Dey}, A. and {Doel}, P. and {Fanning}, K. and {Font-Ribera}, A. and {Forero-Romero}, J.~E. and {Gazta{\~n}aga}, E. and {Gutierrez}, G. and {Hahn}, C. and {Honscheid}, K. and {Howlett}, C. and {Juneau}, S. and {Levi}, M.~E. and {Meisner}, A. and {Miquel}, R. and {Moustakas}, J. and {Palanque-Delabrouille}, N. and {P{\'e}rez-R{\`a}fols}, I. and {Rossi}, G. and {Sanchez}, E. and {Schlegel}, D. and {Schubnell}, M. and {Seo}, H. and {Sprayberry}, D. and {Tarl{\'e}}, G. and {Vargas-Maga{\~n}a}, M. and {Weaver}, B.~A.},
        title = "{Exploring HOD-dependent systematics for the DESI 2024 Full-Shape galaxy clustering analysis}",
      journal = {JCAP},
         year = 2025,
        month = sep,
       volume = {2025},
       number = {9},
          eid = {007},
        pages = {007},
          doi = {10.1088/1475-7516/2025/09/007},
archivePrefix = {arXiv},
       eprint = {2411.12023},
 primaryClass = {astro-ph.CO},
       adsurl = {https://ui.adsabs.harvard.edu/abs/2025JCAP...09..007F}
}

@ARTICLE{DonaldMcCann+2022,
       author = {{Donald-McCann}, Jamie and {Beutler}, Florian and {Koyama}, Kazuya and {Karamanis}, Minas},
        title = "{MATRYOSHKA: halo model emulator for the galaxy power spectrum}",
      journal = {\mnras},
         year = 2022,
        month = apr,
       volume = {511},
       number = {3},
        pages = {3768-3784},
          doi = {10.1093/mnras/stac239},
archivePrefix = {arXiv},
       eprint = {2109.15236},
 primaryClass = {astro-ph.CO},
       adsurl = {https://ui.adsabs.harvard.edu/abs/2022MNRAS.511.3768D}
}

@ARTICLE{Gao+2005,
       author = {{Gao}, Liang and {Springel}, Volker and {White}, Simon D.~M.},
        title = "{The age dependence of halo clustering}",
      journal = {\mnras},
         year = 2005,
        month = oct,
       volume = {363},
       number = {1},
        pages = {L66-L70},
          doi = {10.1111/j.1745-3933.2005.00084.x},
archivePrefix = {arXiv},
       eprint = {astro-ph/0506510},
 primaryClass = {astro-ph},
       adsurl = {https://ui.adsabs.harvard.edu/abs/2005MNRAS.363L..66G}
}

@ARTICLE{Wechsler+2006,
       author = {{Wechsler}, Risa H. and {Zentner}, Andrew R. and {Bullock}, James S. and {Kravtsov}, Andrey V. and {Allgood}, Brandon},
        title = "{The Dependence of Halo Clustering on Halo Formation History, Concentration, and Occupation}",
      journal = {\apj},
         year = 2006,
        month = nov,
       volume = {652},
       number = {1},
        pages = {71-84},
          doi = {10.1086/507120},
archivePrefix = {arXiv},
       eprint = {astro-ph/0512416},
 primaryClass = {astro-ph},
       adsurl = {https://ui.adsabs.harvard.edu/abs/2006ApJ...652...71W}
}

@ARTICLE{Croton+2007,
       author = {{Croton}, Darren J. and {Gao}, Liang and {White}, Simon D.~M.},
        title = "{Halo assembly bias and its effects on galaxy clustering}",
      journal = {\mnras},
         year = 2007,
        month = feb,
       volume = {374},
       number = {4},
        pages = {1303-1309},
          doi = {10.1111/j.1365-2966.2006.11230.x},
archivePrefix = {arXiv},
       eprint = {astro-ph/0605636},
 primaryClass = {astro-ph},
       adsurl = {https://ui.adsabs.harvard.edu/abs/2007MNRAS.374.1303C}
}

@ARTICLE{Vakili_Hahn2019,
       author = {{Vakili}, Mohammadjavad and {Hahn}, ChangHoon},
        title = "{How Are Galaxies Assigned to Halos? Searching for Assembly Bias in the SDSS Galaxy Clustering}",
      journal = {\apj},
         year = 2019,
        month = feb,
       volume = {872},
       number = {1},
          eid = {115},
        pages = {115},
          doi = {10.3847/1538-4357/aaf1a1},
archivePrefix = {arXiv},
       eprint = {1610.01991},
 primaryClass = {astro-ph.CO},
       adsurl = {https://ui.adsabs.harvard.edu/abs/2019ApJ...872..115V}
}

@ARTICLE{Walsh_Tinker2019,
       author = {{Walsh}, Kilian and {Tinker}, Jeremy},
        title = "{Probing Galaxy assembly bias in BOSS galaxies using void probabilities}",
      journal = {\mnras},
         year = 2019,
        month = sep,
       volume = {488},
       number = {1},
        pages = {470-479},
          doi = {10.1093/mnras/stz1351},
archivePrefix = {arXiv},
       eprint = {1905.07024},
 primaryClass = {astro-ph.CO},
       adsurl = {https://ui.adsabs.harvard.edu/abs/2019MNRAS.488..470W}
}

@ARTICLE{Zhai+2023,
       author = {{Zhai}, Zhongxu and {Tinker}, Jeremy L. and {Banerjee}, Arka and {DeRose}, Joseph and {Guo}, Hong and {Mao}, Yao-Yuan and {McLaughlin}, Sean and {Storey-Fisher}, Kate and {Wechsler}, Risa H.},
        title = "{The Aemulus Project. V. Cosmological Constraint from Small-scale Clustering of BOSS Galaxies}",
      journal = {\apj},
         year = 2023,
        month = may,
       volume = {948},
       number = {2},
          eid = {99},
        pages = {99},
          doi = {10.3847/1538-4357/acc65b},
archivePrefix = {arXiv},
       eprint = {2203.08999},
 primaryClass = {astro-ph.CO},
       adsurl = {https://ui.adsabs.harvard.edu/abs/2023ApJ...948...99Z}
}

@ARTICLE{Contreras+2021,
       author = {{Contreras}, S. and {Angulo}, R.~E. and {Zennaro}, M.},
        title = "{A flexible modelling of galaxy assembly bias}",
      journal = {\mnras},
         year = 2021,
        month = jul,
       volume = {504},
       number = {4},
        pages = {5205-5220},
          doi = {10.1093/mnras/stab1170},
archivePrefix = {arXiv},
       eprint = {2005.03672},
 primaryClass = {astro-ph.GA},
       adsurl = {https://ui.adsabs.harvard.edu/abs/2021MNRAS.504.5205C}
}

@ARTICLE{Xu+2021,
       author = {{Xu}, Xiaoju and {Zehavi}, Idit and {Contreras}, Sergio},
        title = "{Dissecting and modelling galaxy assembly bias}",
      journal = {\mnras},
         year = 2021,
        month = apr,
       volume = {502},
       number = {3},
        pages = {3242-3263},
          doi = {10.1093/mnras/stab100},
archivePrefix = {arXiv},
       eprint = {2007.05545},
 primaryClass = {astro-ph.GA},
       adsurl = {https://ui.adsabs.harvard.edu/abs/2021MNRAS.502.3242X}
}

@ARTICLE{Terasawa+2024,
       author = {{Terasawa}, Ryo and {Takahashi}, Ryuichi and {Nishimichi}, Takahiro and {Takada}, Masahiro},
        title = "{Flat to nonflat: Calculating nonlinear power spectra of biased tracers for a nonflat {\ensuremath{\Lambda}} CDM model}",
      journal = {\prd},
         year = 2024,
        month = mar,
       volume = {109},
       number = {6},
          eid = {063504},
        pages = {063504},
          doi = {10.1103/PhysRevD.109.063504},
archivePrefix = {arXiv},
       eprint = {2310.13330},
 primaryClass = {astro-ph.CO},
       adsurl = {https://ui.adsabs.harvard.edu/abs/2024PhRvD.109f3504T}
}

@ARTICLE{CuestaLazaro+2023,
       author = {{Cuesta-Lazaro}, Carolina and {Nishimichi}, Takahiro and {Kobayashi}, Yosuke and {Ruan}, Cheng-Zong and {Eggemeier}, Alexander and {Miyatake}, Hironao and {Takada}, Masahiro and {Yoshida}, Naoki and {Zarrouk}, Pauline and {Baugh}, Carlton M. and {Bose}, Sownak and {Li}, Baojiu},
        title = "{Galaxy clustering from the bottom up: a streaming model emulator I}",
      journal = {\mnras},
         year = 2023,
        month = aug,
       volume = {523},
       number = {3},
        pages = {3219-3238},
          doi = {10.1093/mnras/stad1207},
archivePrefix = {arXiv},
       eprint = {2208.05218},
 primaryClass = {astro-ph.CO},
       adsurl = {https://ui.adsabs.harvard.edu/abs/2023MNRAS.523.3219C}
}

@ARTICLE{Lange+2025,
       author = {{Lange}, Johannes U. and {Wells}, Alexandra and {Hearin}, Andrew and {Beltz-Mohrmann}, Gillian and {Leauthaud}, Alexie and {Heydenreich}, Sven and {Blake}, Chris and {Aguilar}, Jessica Nicole and {Ahlen}, Steven and {Anand}, Abhijeet and {Bianchi}, Davide and {Brooks}, David and {Castander}, Francisco Javier and {Claybaugh}, Todd and {Cole}, Shaun and {Cuceu}, Andrei and {Dawson}, Kyle and {de la Macorra}, Axel and {Dey}, Biprateep and {Doel}, Peter and {Elliott}, Ann and {Putu Audita Placida Emas}, Ni and {Ferraro}, Simone and {Font-Ribera}, Andreu and {Forero-Romero}, Jaime E. and {Garcia-Quintero}, Cristhian and {Gazta{\~n}aga}, Enrique and {Gontcho}, Satya Gontcho A and {Gutierrez}, Gaston and {Guy}, Julien and {Honscheid}, Klaus and {Huterer}, Dragan and {Ishak}, Mustapha and {Joudaki}, Shahab and {Joyce}, Dick and {Kehoe}, Robert and {Kirkby}, David and {Kisner}, Theodore and {Kremin}, Anthony and {Krolewski}, Alex and {Lahav}, Ofer and {Lamman}, Claire and {Landriau}, Martin and {Le Guillou}, Laurent and {Levi}, Michael and {Manera}, Marc and {Martini}, Paul and {Meisner}, Aaron and {Miquel}, Ramon and {Moustakas}, John and {Mueller}, Eva-Maria and {Nadathur}, Seshadri and {Newman}, Jeffrey A. and {Niz}, Gustavo and {Palanque-Delabrouille}, Nathalie and {Percival}, Will and {Poppett}, Claire and {Porredon}, Anna and {Prada}, Francisco and {P{\'e}rez-R{\`a}fols}, Ignasi and {Robertson}, Amy and {Rossi}, Graziano and {Ruggeri}, Rossana and {Sanchez}, Eusebio and {Saulder}, Christoph and {Schlegel}, David and {Schubnell}, Michael and {Semenaite}, Agne and {Seo}, Hee-Jong and {Silber}, Joseph Harry and {Sprayberry}, David and {Sun}, Zechang and {Tarl{\'e}}, Gregory and {Vargas Magana}, Mariana and {Weaver}, Benjamin Alan and {Wechsler}, Risa and {Zarrouk}, Pauline and {Zhou}, Rongpu and {Zou}, Hu},
        title = "{Cosmological Constraints from Full-Scale Clustering and Galaxy-Galaxy Lensing with DESI DR1}",
      journal = {arXiv e-prints},
         year = 2025,
        month = dec,
          eid = {arXiv:2512.15962},
        pages = {arXiv:2512.15962},
          doi = {10.48550/arXiv.2512.15962},
archivePrefix = {arXiv},
       eprint = {2512.15962},
 primaryClass = {astro-ph.CO},
       adsurl = {https://ui.adsabs.harvard.edu/abs/2025arXiv251215962L}
}

@ARTICLE{Yuan+2022,
       author = {{Yuan}, Sihan and {Garrison}, Lehman H. and {Hadzhiyska}, Boryana and {Bose}, Sownak and {Eisenstein}, Daniel J.},
        title = "{ABACUSHOD: a highly efficient extended multitracer HOD framework and its application to BOSS and eBOSS data}",
      journal = {\mnras},
         year = 2022,
        month = mar,
       volume = {510},
       number = {3},
        pages = {3301-3320},
          doi = {10.1093/mnras/stab3355},
archivePrefix = {arXiv},
       eprint = {2110.11412},
 primaryClass = {astro-ph.CO},
       adsurl = {https://ui.adsabs.harvard.edu/abs/2022MNRAS.510.3301Y}
}

@ARTICLE{Shao+2025,
       author = {{Shao}, Zhiwei and {Zu}, Ying and {Salcedo}, Andr{\'e}s N. and {Wang}, Jiaqi and {Yang}, Xiaohu and {Weinberg}, David H. and {Xu}, Xiaoju and {Zhai}, Zhongxu and {Zhang}, Zhuowen and {Aguilar}, J. and {Ahlen}, S. and {Bianchi}, D. and {Brooks}, D. and {Canning}, R. and {Castander}, F.~J. and {Claybaugh}, T. and {Cole}, S. and {Cuceu}, A. and {de la Macorra}, A. and {Dey}, Arjun and {Doel}, P. and {Ferraro}, S. and {Forero-Romero}, J.~E. and {Gazta{\~n}aga}, E. and {Gontcho}, S. Gontcho A and {Gutierrez}, G. and {Honscheid}, K. and {Howlett}, C. and {Huterer}, D. and {Ishak}, M. and {Joyce}, R. and {Kisner}, T. and {Kremin}, A. and {Lahav}, O. and {Lamman}, C. and {Landriau}, M. and {Le Guillou}, L. and {Levi}, M.~E. and {Manera}, M. and {Meisner}, A. and {Miquel}, R. and {Moustakas}, J. and {Nadathur}, S. and {Palanque-Delabrouille}, N. and {Percival}, W.~J. and {Prada}, F. and {P{\'e}rez-R{\`a}fols}, I. and {Rossi}, G. and {Samushia}, L. and {Sanchez}, E. and {Schlegel}, D. and {Silber}, J. and {Sprayberry}, D. and {Tarl{\'e}}, G. and {Weaver}, B.~A. and {Zhou}, R. and {Zou}, H.},
        title = "{Direct Measurement of Galaxy Assembly Bias using DESI DR1 Data}",
      journal = {arXiv e-prints},
         year = 2025,
        month = oct,
          eid = {arXiv:2510.20896},
        pages = {arXiv:2510.20896},
          doi = {10.48550/arXiv.2510.20896},
archivePrefix = {arXiv},
       eprint = {2510.20896},
 primaryClass = {astro-ph.GA},
       adsurl = {https://ui.adsabs.harvard.edu/abs/2025arXiv251020896S}
}

@ARTICLE{Kwan+2023,
       author = {{Kwan}, Juliana and {Saito}, Shun and {Leauthaud}, Alexie and {Heitmann}, Katrin and {Habib}, Salman and {Frontiere}, Nicholas and {Guo}, Hong and {Huang}, Song and {Pope}, Adrian and {Rodrigu{\'e}z-Torres}, Sergio},
        title = "{Galaxy Clustering in the Mira-Titan Universe. I. Emulators for the Redshift Space Galaxy Correlation Function and Galaxy-Galaxy Lensing}",
      journal = {\apj},
         year = 2023,
        month = jul,
       volume = {952},
       number = {1},
          eid = {80},
        pages = {80},
          doi = {10.3847/1538-4357/acd92f},
archivePrefix = {arXiv},
       eprint = {2302.12379},
 primaryClass = {astro-ph.CO},
       adsurl = {https://ui.adsabs.harvard.edu/abs/2023ApJ...952...80K}
}

@ARTICLE{Liu+2026,
       author = {{Liu}, Zhenjie and {Miyatake}, Hironao and {Schaye}, Joop and {Schaller}, Matthieu and {Ishikawa}, Keitaro and {Sunayama}, Tomomi},
        title = "{Luminosity-dependent assembly bias of brightest cluster galaxies from weak lensing and clustering}",
      journal = {\prd},
         year = 2026,
        month = jan,
       volume = {113},
       number = {2},
          eid = {023525},
        pages = {023525},
          doi = {10.1103/c5w1-qtx4},
archivePrefix = {arXiv},
       eprint = {2510.21377},
 primaryClass = {astro-ph.CO},
       adsurl = {https://ui.adsabs.harvard.edu/abs/2026PhRvD.113b3525L}
}

@ARTICLE{Lange+2023,
       author = {{Lange}, Johannes U. and {Hearin}, Andrew P. and {Leauthaud}, Alexie and {van den Bosch}, Frank C. and {Xhakaj}, Enia and {Guo}, Hong and {Wechsler}, Risa H. and {DeRose}, Joseph},
        title = "{Constraints on S$_{8}$ from a full-scale and full-shape analysis of redshift-space clustering and galaxy-galaxy lensing in BOSS}",
      journal = {\mnras},
         year = 2023,
        month = apr,
       volume = {520},
       number = {4},
        pages = {5373-5393},
          doi = {10.1093/mnras/stad473},
archivePrefix = {arXiv},
       eprint = {2301.08692},
 primaryClass = {astro-ph.CO},
       adsurl = {https://ui.adsabs.harvard.edu/abs/2023MNRAS.520.5373L}
}

@ARTICLE{Kobayashi+2022,
       author = {{Kobayashi}, Yosuke and {Nishimichi}, Takahiro and {Takada}, Masahiro and {Miyatake}, Hironao},
        title = "{Full-shape cosmology analysis of the SDSS-III BOSS galaxy power spectrum using an emulator-based halo model: A 5\% determination of {\ensuremath{\sigma}}$_{8}$}",
      journal = {\prd},
         year = 2022,
        month = apr,
       volume = {105},
       number = {8},
          eid = {083517},
        pages = {083517},
          doi = {10.1103/PhysRevD.105.083517},
archivePrefix = {arXiv},
       eprint = {2110.06969},
 primaryClass = {astro-ph.CO},
       adsurl = {https://ui.adsabs.harvard.edu/abs/2022PhRvD.105h3517K}
}

@ARTICLE{Contreras+2023b,
       author = {{Contreras}, Sergio and {Angulo}, Raul E. and {Springel}, Volker and {White}, Simon D.~M. and {Hadzhiyska}, Boryana and {Hernquist}, Lars and {Pakmor}, R{\"u}diger and {Kannan}, Rahul and {Hern{\'a}ndez-Aguayo}, C{\'e}sar and {Barrera}, Monica and {Ferlito}, Fulvio and {Delgado}, Ana Maria and {Bose}, Sownak and {Frenk}, Carlos},
        title = "{The MillenniumTNG Project: inferring cosmology from galaxy clustering with accelerated N-body scaling and subhalo abundance matching}",
      journal = {\mnras},
         year = 2023,
        month = sep,
       volume = {524},
       number = {2},
        pages = {2489-2506},
          doi = {10.1093/mnras/stac3699},
archivePrefix = {arXiv},
       eprint = {2210.10075},
 primaryClass = {astro-ph.GA},
       adsurl = {https://ui.adsabs.harvard.edu/abs/2023MNRAS.524.2489C}
}

@ARTICLE{Contreras+2021b,
       author = {{Contreras}, S. and {Chaves-Montero}, J. and {Zennaro}, M. and {Angulo}, R.~E.},
        title = "{The cosmological dependence of halo and galaxy assembly bias}",
      journal = {\mnras},
         year = 2021,
        month = nov,
       volume = {507},
       number = {3},
        pages = {3412-3422},
          doi = {10.1093/mnras/stab2367},
archivePrefix = {arXiv},
       eprint = {2105.05854},
 primaryClass = {astro-ph.CO},
       adsurl = {https://ui.adsabs.harvard.edu/abs/2021MNRAS.507.3412C}
}

@ARTICLE{StoreyFisher+2024,
       author = {{Storey-Fisher}, Kate and {Tinker}, Jeremy L. and {Zhai}, Zhongxu and {DeRose}, Joseph and {Wechsler}, Risa H. and {Banerjee}, Arka},
        title = "{The Aemulus Project. VI. Emulation of Beyond-standard Galaxy Clustering Statistics to Improve Cosmological Constraints}",
      journal = {\apj},
         year = 2024,
        month = feb,
       volume = {961},
       number = {2},
          eid = {208},
        pages = {208},
          doi = {10.3847/1538-4357/ad0ce8},
archivePrefix = {arXiv},
       eprint = {2210.03203},
 primaryClass = {astro-ph.CO},
       adsurl = {https://ui.adsabs.harvard.edu/abs/2024ApJ...961..208S}
}

@ARTICLE{Yuan+2022b,
       author = {{Yuan}, Sihan and {Garrison}, Lehman H. and {Eisenstein}, Daniel J. and {Wechsler}, Risa H.},
        title = "{Stringent {\ensuremath{\sigma}}$_{8}$ constraints from small-scale galaxy clustering using a hybrid MCMC + emulator framework}",
      journal = {\mnras},
         year = 2022,
        month = sep,
       volume = {515},
       number = {1},
        pages = {871-896},
          doi = {10.1093/mnras/stac1830},
archivePrefix = {arXiv},
       eprint = {2203.11963},
 primaryClass = {astro-ph.CO},
       adsurl = {https://ui.adsabs.harvard.edu/abs/2022MNRAS.515..871Y}
}

@ARTICLE{Sunayama_More2019,
       author = {{Sunayama}, Tomomi and {More}, Surhud},
        title = "{On the measurements of assembly bias and splashback radius using optically selected galaxy clusters}",
      journal = {\mnras},
         year = 2019,
        month = dec,
       volume = {490},
       number = {4},
        pages = {4945-4955},
          doi = {10.1093/mnras/stz2832},
archivePrefix = {arXiv},
       eprint = {1905.07557},
 primaryClass = {astro-ph.CO},
       adsurl = {https://ui.adsabs.harvard.edu/abs/2019MNRAS.490.4945S}
}

@ARTICLE{Wang+2022,
       author = {{Wang}, Kuan and {Mao}, Yao-Yuan and {Zentner}, Andrew R. and {Guo}, Hong and {Lange}, Johannes U. and {van den Bosch}, Frank C. and {Mezini}, Lorena},
        title = "{Evidence of galaxy assembly bias in SDSS DR7 galaxy samples from count statistics}",
      journal = {\mnras},
         year = 2022,
        month = nov,
       volume = {516},
       number = {3},
        pages = {4003-4024},
          doi = {10.1093/mnras/stac2465},
archivePrefix = {arXiv},
       eprint = {2204.05332},
 primaryClass = {astro-ph.GA},
       adsurl = {https://ui.adsabs.harvard.edu/abs/2022MNRAS.516.4003W}
}

@ARTICLE{Pearl+2024,
       author = {{Pearl}, Alan N. and {Zentner}, Andrew R. and {Newman}, Jeffrey A. and {Bezanson}, Rachel and {Wang}, Kuan and {Moustakas}, John and {Aguilar}, Jessica N. and {Ahlen}, Steven and {Brooks}, David and {Claybaugh}, Todd and {Cole}, Shaun and {Dawson}, Kyle and {de la Macorra}, Axel and {Doel}, Peter and {Forero-Romero}, Jamie E. and {Gontcho A Gontcho}, Satya and {Honscheid}, Klaus and {Landriau}, Martin and {Manera}, Marc and {Martini}, Paul and {Meisner}, Aaron and {Miquel}, Ramon and {Nie}, Jundan and {Percival}, Will and {Prada}, Francisco and {Rezaie}, Mehdi and {Rossi}, Graziano and {Sanchez}, Eusebio and {Schubnell}, Michael and {Tarl{\'e}}, Gregory and {Weaver}, Benjamin A. and {Zhou}, Zhimin},
        title = "{The DESI One-percent Survey: Evidence for Assembly Bias from Low-redshift Counts-in-cylinders Measurements}",
      journal = {\apj},
         year = 2024,
        month = mar,
       volume = {963},
       number = {2},
          eid = {116},
        pages = {116},
          doi = {10.3847/1538-4357/ad1ffd},
archivePrefix = {arXiv},
       eprint = {2309.08675},
 primaryClass = {astro-ph.CO},
       adsurl = {https://ui.adsabs.harvard.edu/abs/2024ApJ...963..116P}
}

@ARTICLE{Alam+2024,
       author = {{Alam}, Shadab and {Paranjape}, Aseem and {Peacock}, John A.},
        title = "{Impact of tidal environment on galaxy clustering in GAMA}",
      journal = {\mnras},
         year = 2024,
        month = jan,
       volume = {527},
       number = {2},
        pages = {3771-3787},
          doi = {10.1093/mnras/stad3423},
archivePrefix = {arXiv},
       eprint = {2305.01266},
 primaryClass = {astro-ph.CO},
       adsurl = {https://ui.adsabs.harvard.edu/abs/2024MNRAS.527.3771A}
}

@ARTICLE{Yuan+2024,
       author = {{Yuan}, Sihan and {Zhang}, Hanyu and {Ross}, Ashley J. and {Donald-McCann}, Jamie and {Hadzhiyska}, Boryana and {Wechsler}, Risa H. and {Zheng}, Zheng and {Alam}, Shadab and {Gonzalez-Perez}, Violeta and {Aguilar}, Jessica Nicole and {Ahlen}, Steven and {Bianchi}, Davide and {Brooks}, David and {de la Macorra}, Axel and {Fanning}, Kevin and {Forero-Romero}, Jaime E. and {Honscheid}, Klaus and {Ishak}, Mustapha and {Kehoe}, Robert and {Lasker}, James and {Landriau}, Martin and {Manera}, Marc and {Martini}, Paul and {Meisner}, Aaron and {Miquel}, Ramon and {Moustakas}, John and {Nadathur}, Seshadri and {Newman}, Jeffrey A. and {Nie}, Jundan and {Percival}, Will and {Poppett}, Claire and {Rocher}, Antoine and {Rossi}, Graziano and {Sanchez}, Eusebio and {Samushia}, Lado and {Schubnell}, Michael and {Seo}, Hee-Jong and {Tarl{\'e}}, Gregory and {Weaver}, Benjamin Alan and {Yu}, Jiaxi and {Zhou}, Zhimin and {Zou}, Hu},
        title = "{The DESI one-per cent survey: exploring the halo occupation distribution of luminous red galaxies and quasi-stellar objects with ABACUSSUMMIT}",
      journal = {\mnras},
         year = 2024,
        month = may,
       volume = {530},
       number = {1},
        pages = {947-965},
          doi = {10.1093/mnras/stae359},
archivePrefix = {arXiv},
       eprint = {2306.06314},
 primaryClass = {astro-ph.CO},
       adsurl = {https://ui.adsabs.harvard.edu/abs/2024MNRAS.530..947Y}
}

@ARTICLE{Pahwa_Paranjape2017,
       author = {{Pahwa}, Isha and {Paranjape}, Aseem},
        title = "{Analytical halo model of galactic conformity}",
      journal = {\mnras},
         year = 2017,
        month = sep,
       volume = {470},
       number = {2},
        pages = {1298-1313},
          doi = {10.1093/mnras/stx1325},
archivePrefix = {arXiv},
       eprint = {1612.00464},
 primaryClass = {astro-ph.GA},
       adsurl = {https://ui.adsabs.harvard.edu/abs/2017MNRAS.470.1298P}
}

@ARTICLE{Papamakarios+2017,
       author = {{Papamakarios}, George and {Pavlakou}, Theo and {Murray}, Iain},
        title = "{Masked Autoregressive Flow for Density Estimation}",
      journal = {arXiv e-prints},
         year = 2017,
        month = may,
          eid = {arXiv:1705.07057},
        pages = {arXiv:1705.07057},
          doi = {10.48550/arXiv.1705.07057},
archivePrefix = {arXiv},
       eprint = {1705.07057},
 primaryClass = {stat.ML},
       adsurl = {https://ui.adsabs.harvard.edu/abs/2017arXiv170507057P}
}

@ARTICLE{Akiba+2019,
       author = {{Akiba}, Takuya and {Sano}, Shotaro and {Yanase}, Toshihiko and {Ohta}, Takeru and {Koyama}, Masanori},
        title = "{Optuna: A Next-generation Hyperparameter Optimization Framework}",
      journal = {arXiv e-prints},
         year = 2019,
        month = jul,
          eid = {arXiv:1907.10902},
        pages = {arXiv:1907.10902},
          doi = {10.48550/arXiv.1907.10902},
archivePrefix = {arXiv},
       eprint = {1907.10902},
 primaryClass = {cs.LG},
       adsurl = {https://ui.adsabs.harvard.edu/abs/2019arXiv190710902A}
}

@ARTICLE{Hendrycks_Gimpel2016,
       author = {{Hendrycks}, Dan and {Gimpel}, Kevin},
        title = "{Gaussian Error Linear Units (GELUs)}",
      journal = {arXiv e-prints},
         year = 2016,
        month = jun,
          eid = {arXiv:1606.08415},
        pages = {arXiv:1606.08415},
          doi = {10.48550/arXiv.1606.08415},
archivePrefix = {arXiv},
       eprint = {1606.08415},
 primaryClass = {cs.LG},
       adsurl = {https://ui.adsabs.harvard.edu/abs/2016arXiv160608415H}
}

@ARTICLE{Paszke+2019,
       author = {{Paszke}, Adam and {Gross}, Sam and {Massa}, Francisco and {Lerer}, Adam and {Bradbury}, James and {Chanan}, Gregory and {Killeen}, Trevor and {Lin}, Zeming and {Gimelshein}, Natalia and {Antiga}, Luca and {Desmaison}, Alban and {K{\"o}pf}, Andreas and {Yang}, Edward and {DeVito}, Zach and {Raison}, Martin and {Tejani}, Alykhan and {Chilamkurthy}, Sasank and {Steiner}, Benoit and {Fang}, Lu and {Bai}, Junjie and {Chintala}, Soumith},
        title = "{PyTorch: An Imperative Style, High-Performance Deep Learning Library}",
      journal = {arXiv e-prints},
         year = 2019,
        month = dec,
          eid = {arXiv:1912.01703},
        pages = {arXiv:1912.01703},
          doi = {10.48550/arXiv.1912.01703},
archivePrefix = {arXiv},
       eprint = {1912.01703},
 primaryClass = {cs.LG},
       adsurl = {https://ui.adsabs.harvard.edu/abs/2019arXiv191201703P}
}

@article{Sobol1967,
title = {On the distribution of points in a cube and the approximate evaluation of integrals},
journal = {USSR Computational Mathematics and Mathematical Physics},
volume = {7},
number = {4},
pages = {86-112},
year = {1967},
issn = {0041-5553},
doi = {10.1016/0041-5553(67)90144-9},
url = {https://www.sciencedirect.com/science/article/pii/0041555367901449},
author = {Sobol', I. M.}
}

@ARTICLE{You+2019,
       author = {{You}, Yang and {Li}, Jing and {Reddi}, Sashank and {Hseu}, Jonathan and {Kumar}, Sanjiv and {Bhojanapalli}, Srinadh and {Song}, Xiaodan and {Demmel}, James and {Keutzer}, Kurt and {Hsieh}, Cho-Jui},
        title = "{Large Batch Optimization for Deep Learning: Training BERT in 76 minutes}",
      journal = {arXiv e-prints},
         year = 2019,
        month = apr,
          eid = {arXiv:1904.00962},
        pages = {arXiv:1904.00962},
          doi = {10.48550/arXiv.1904.00962},
archivePrefix = {arXiv},
       eprint = {1904.00962},
 primaryClass = {cs.LG},
       adsurl = {https://ui.adsabs.harvard.edu/abs/2019arXiv190400962Y}
}

@ARTICLE{ForemanMackey+2013,
       author = {{Foreman-Mackey}, Daniel and {Hogg}, David W. and {Lang}, Dustin and {Goodman}, Jonathan},
        title = "{emcee: The MCMC Hammer}",
      journal = {\pasp},
         year = 2013,
        month = mar,
       volume = {125},
       number = {925},
        pages = {306},
          doi = {10.1086/670067},
archivePrefix = {arXiv},
       eprint = {1202.3665},
 primaryClass = {astro-ph.IM},
       adsurl = {https://ui.adsabs.harvard.edu/abs/2013PASP..125..306F}
}

@ARTICLE{Grieb+2016,
       author = {{Grieb}, Jan Niklas and {S{\'a}nchez}, Ariel G. and {Salazar-Albornoz}, Salvador and {Dalla Vecchia}, Claudio},
        title = "{Gaussian covariance matrices for anisotropic galaxy clustering measurements}",
      journal = {\mnras},
         year = 2016,
        month = apr,
       volume = {457},
       number = {2},
        pages = {1577-1592},
          doi = {10.1093/mnras/stw065},
archivePrefix = {arXiv},
       eprint = {1509.04293},
 primaryClass = {astro-ph.CO},
       adsurl = {https://ui.adsabs.harvard.edu/abs/2016MNRAS.457.1577G}
}

@ARTICLE{vanDaalen+2011,
       author = {{van Daalen}, Marcel P. and {Schaye}, Joop and {Booth}, C.~M. and {Dalla Vecchia}, Claudio},
        title = "{The effects of galaxy formation on the matter power spectrum: a challenge for precision cosmology}",
      journal = {\mnras},
         year = 2011,
        month = aug,
       volume = {415},
       number = {4},
        pages = {3649-3665},
          doi = {10.1111/j.1365-2966.2011.18981.x},
archivePrefix = {arXiv},
       eprint = {1104.1174},
 primaryClass = {astro-ph.CO},
       adsurl = {https://ui.adsabs.harvard.edu/abs/2011MNRAS.415.3649V}
}

@ARTICLE{Miyatake+2016,
       author = {{Miyatake}, Hironao and {More}, Surhud and {Takada}, Masahiro and {Spergel}, David N. and {Mandelbaum}, Rachel and {Rykoff}, Eli S. and {Rozo}, Eduardo},
        title = "{Evidence of Halo Assembly Bias in Massive Clusters}",
      journal = {\prl},
         year = 2016,
        month = jan,
       volume = {116},
       number = {4},
          eid = {041301},
        pages = {041301},
          doi = {10.1103/PhysRevLett.116.041301},
archivePrefix = {arXiv},
       eprint = {1506.06135},
 primaryClass = {astro-ph.CO},
       adsurl = {https://ui.adsabs.harvard.edu/abs/2016PhRvL.116d1301M}
}

@ARTICLE{Zu+2017,
       author = {{Zu}, Ying and {Mandelbaum}, Rachel and {Simet}, Melanie and {Rozo}, Eduardo and {Rykoff}, Eli S.},
        title = "{On the level of cluster assembly bias in SDSS}",
      journal = {\mnras},
         year = 2017,
        month = may,
       volume = {470},
       number = {1},
        pages = {551-560},
          doi = {10.1093/mnras/stx1264},
archivePrefix = {arXiv},
       eprint = {1611.00366},
 primaryClass = {astro-ph.CO},
       adsurl = {https://ui.adsabs.harvard.edu/abs/2017MNRAS.470..551Z}
}

@ARTICLE{Busch_White2017,
       author = {{Busch}, Philipp and {White}, Simon D.~M.},
        title = "{Assembly bias and splashback in galaxy clusters}",
      journal = {\mnras},
         year = 2017,
        month = oct,
       volume = {470},
       number = {4},
        pages = {4767-4781},
          doi = {10.1093/mnras/stx1584},
archivePrefix = {arXiv},
       eprint = {1702.01682},
 primaryClass = {astro-ph.CO},
       adsurl = {https://ui.adsabs.harvard.edu/abs/2017MNRAS.470.4767B}
}

@ARTICLE{More+2016,
       author = {{More}, Surhud and {Miyatake}, Hironao and {Takada}, Masahiro and {Diemer}, Benedikt and {Kravtsov}, Andrey V. and {Dalal}, Neal K. and {More}, Anupreeta and {Murata}, Ryoma and {Mandelbaum}, Rachel and {Rozo}, Eduardo and {Rykoff}, Eli S. and {Oguri}, Masamune and {Spergel}, David N.},
        title = "{Detection of the Splashback Radius and Halo Assembly Bias of Massive Galaxy Clusters}",
      journal = {\apj},
         year = 2016,
        month = jul,
       volume = {825},
       number = {1},
          eid = {39},
        pages = {39},
          doi = {10.3847/0004-637X/825/1/39},
archivePrefix = {arXiv},
       eprint = {1601.06063},
 primaryClass = {astro-ph.CO},
       adsurl = {https://ui.adsabs.harvard.edu/abs/2016ApJ...825...39M}
}

@ARTICLE{Sunayama+2020,
       author = {{Sunayama}, Tomomi and {Park}, Youngsoo and {Takada}, Masahiro and {Kobayashi}, Yosuke and {Nishimichi}, Takahiro and {Kurita}, Toshiki and {More}, Surhud and {Oguri}, Masamune and {Osato}, Ken},
        title = "{The impact of projection effects on cluster observables: stacked lensing and projected clustering}",
      journal = {\mnras},
         year = 2020,
        month = aug,
       volume = {496},
       number = {4},
        pages = {4468-4487},
          doi = {10.1093/mnras/staa1646},
archivePrefix = {arXiv},
       eprint = {2002.03867},
 primaryClass = {astro-ph.CO},
       adsurl = {https://ui.adsabs.harvard.edu/abs/2020MNRAS.496.4468S}
}

@ARTICLE{Heitmann+2009,
       author = {{Heitmann}, Katrin and {Higdon}, David and {White}, Martin and {Habib}, Salman and {Williams}, Brian J. and {Lawrence}, Earl and {Wagner}, Christian},
        title = "{The Coyote Universe. II. Cosmological Models and Precision Emulation of the Nonlinear Matter Power Spectrum}",
      journal = {\apj},
         year = 2009,
        month = nov,
       volume = {705},
       number = {1},
        pages = {156-174},
          doi = {10.1088/0004-637X/705/1/156},
archivePrefix = {arXiv},
       eprint = {0902.0429},
 primaryClass = {astro-ph.CO},
       adsurl = {https://ui.adsabs.harvard.edu/abs/2009ApJ...705..156H}
}

@ARTICLE{Lawrence+2017,
       author = {{Lawrence}, Earl and {Heitmann}, Katrin and {Kwan}, Juliana and {Upadhye}, Amol and {Bingham}, Derek and {Habib}, Salman and {Higdon}, David and {Pope}, Adrian and {Finkel}, Hal and {Frontiere}, Nicholas},
        title = "{The Mira-Titan Universe. II. Matter Power Spectrum Emulation}",
      journal = {\apj},
         year = 2017,
        month = sep,
       volume = {847},
       number = {1},
          eid = {50},
        pages = {50},
          doi = {10.3847/1538-4357/aa86a9},
archivePrefix = {arXiv},
       eprint = {1705.03388},
 primaryClass = {astro-ph.CO},
       adsurl = {https://ui.adsabs.harvard.edu/abs/2017ApJ...847...50L}
}

@ARTICLE{Moran+2023,
       author = {{Moran}, Kelly R. and {Heitmann}, Katrin and {Lawrence}, Earl and {Habib}, Salman and {Bingham}, Derek and {Upadhye}, Amol and {Kwan}, Juliana and {Higdon}, David and {Payne}, Richard},
        title = "{The Mira-Titan Universe - IV. High-precision power spectrum emulation}",
      journal = {\mnras},
         year = 2023,
        month = apr,
       volume = {520},
       number = {3},
        pages = {3443-3458},
          doi = {10.1093/mnras/stac3452},
archivePrefix = {arXiv},
       eprint = {2207.12345},
 primaryClass = {astro-ph.CO},
       adsurl = {https://ui.adsabs.harvard.edu/abs/2023MNRAS.520.3443M}
}

@ARTICLE{EuclidCollaboration+2019,
       author = {{Euclid Collaboration} and {Knabenhans}, Mischa and {Stadel}, Joachim and {Marelli}, Stefano and {Potter}, Doug and {Teyssier}, Romain and {Legrand}, Laurent and {Schneider}, Aurel and {Sudret}, Bruno and {Blot}, Linda and {Awan}, Saeeda and {Burigana}, Carlo and {Carvalho}, Carla Sofia and {Kurki-Suonio}, Hannu and {Sirri}, Gabriele},
        title = "{Euclid preparation: II. The EUCLIDEMULATOR - a tool to compute the cosmology dependence of the nonlinear matter power spectrum}",
      journal = {\mnras},
         year = 2019,
        month = apr,
       volume = {484},
       number = {4},
        pages = {5509-5529},
          doi = {10.1093/mnras/stz197},
archivePrefix = {arXiv},
       eprint = {1809.04695},
 primaryClass = {astro-ph.CO},
       adsurl = {https://ui.adsabs.harvard.edu/abs/2019MNRAS.484.5509E}
}

@ARTICLE{EuclidCollaboration+2021,
       author = {{Euclid Collaboration} and {Knabenhans}, M. and {Stadel}, J. and {Potter}, D. and {Dakin}, J. and {Hannestad}, S. and {Tram}, T. and {Marelli}, S. and {Schneider}, A. and {Teyssier}, R. and {Fosalba}, P. and {Andreon}, S. and {Auricchio}, N. and {Baccigalupi}, C. and {Balaguera-Antol{\'\i}nez}, A. and {Baldi}, M. and {Bardelli}, S. and {Battaglia}, P. and {Bender}, R. and {Biviano}, A. and {Bodendorf}, C. and {Bozzo}, E. and {Branchini}, E. and {Brescia}, M. and {Burigana}, C. and {Cabanac}, R. and {Camera}, S. and {Capobianco}, V. and {Cappi}, A. and {Carbone}, C. and {Carretero}, J. and {Carvalho}, C.~S. and {Casas}, R. and {Casas}, S. and {Castellano}, M. and {Castignani}, G. and {Cavuoti}, S. and {Cledassou}, R. and {Colodro-Conde}, C. and {Congedo}, G. and {Conselice}, C.~J. and {Conversi}, L. and {Copin}, Y. and {Corcione}, L. and {Coupon}, J. and {Courtois}, H.~M. and {Da Silva}, A. and {de la Torre}, S. and {Di Ferdinando}, D. and {Duncan}, C.~A.~J. and {Dupac}, X. and {Fabbian}, G. and {Farrens}, S. and {Ferreira}, P.~G. and {Finelli}, F. and {Frailis}, M. and {Franceschi}, E. and {Galeotta}, S. and {Garilli}, B. and {Giocoli}, C. and {Gozaliasl}, G. and {Graci{\'a}-Carpio}, J. and {Grupp}, F. and {Guzzo}, L. and {Holmes}, W. and {Hormuth}, F. and {Israel}, H. and {Jahnke}, K. and {Keihanen}, E. and {Kermiche}, S. and {Kirkpatrick}, C.~C. and {Kubik}, B. and {Kunz}, M. and {Kurki-Suonio}, H. and {Ligori}, S. and {Lilje}, P.~B. and {Lloro}, I. and {Maino}, D. and {Marggraf}, O. and {Markovic}, K. and {Martinet}, N. and {Marulli}, F. and {Massey}, R. and {Mauri}, N. and {Maurogordato}, S. and {Medinaceli}, E. and {Meneghetti}, M. and {Metcalf}, B. and {Meylan}, G. and {Moresco}, M. and {Morin}, B. and {Moscardini}, L. and {Munari}, E. and {Neissner}, C. and {Niemi}, S.~M. and {Padilla}, C. and {Paltani}, S. and {Pasian}, F. and {Patrizii}, L. and {Pettorino}, V. and {Pires}, S. and {Polenta}, G. and {Poncet}, M. and {Raison}, F. and {Renzi}, A. and {Rhodes}, J. and {Riccio}, G. and {Romelli}, E. and {Roncarelli}, M. and {Saglia}, R. and {S{\'a}nchez}, A.~G. and {Sapone}, D. and {Schneider}, P. and {Scottez}, V. and {Secroun}, A. and {Serrano}, S. and {Sirignano}, C. and {Sirri}, G. and {Stanco}, L. and {Sureau}, F. and {Tallada Cresp{\'\i}}, P. and {Taylor}, A.~N. and {Tenti}, M. and {Tereno}, I. and {Toledo-Moreo}, R. and {Torradeflot}, F. and {Valenziano}, L. and {Valiviita}, J. and {Vassallo}, T. and {Viel}, M. and {Wang}, Y. and {Welikala}, N. and {Whittaker}, L. and {Zacchei}, A. and {Zucca}, E.},
        title = "{Euclid preparation: IX. EuclidEmulator2 - power spectrum emulation with massive neutrinos and self-consistent dark energy perturbations}",
      journal = {\mnras},
         year = 2021,
        month = aug,
       volume = {505},
       number = {2},
        pages = {2840-2869},
          doi = {10.1093/mnras/stab1366},
archivePrefix = {arXiv},
       eprint = {2010.11288},
 primaryClass = {astro-ph.CO},
       adsurl = {https://ui.adsabs.harvard.edu/abs/2021MNRAS.505.2840E}
}

@ARTICLE{Angulo+2021,
       author = {{Angulo}, Raul E. and {Zennaro}, Matteo and {Contreras}, Sergio and {Aric{\`o}}, Giovanni and {Pellejero-Iba{\~n}ez}, Marcos and {St{\"u}cker}, Jens},
        title = "{The BACCO simulation project: exploiting the full power of large-scale structure for cosmology}",
      journal = {\mnras},
         year = 2021,
        month = nov,
       volume = {507},
       number = {4},
        pages = {5869-5881},
          doi = {10.1093/mnras/stab2018},
archivePrefix = {arXiv},
       eprint = {2004.06245},
 primaryClass = {astro-ph.CO},
       adsurl = {https://ui.adsabs.harvard.edu/abs/2021MNRAS.507.5869A}
}

@ARTICLE{Alcock_Paczynski1979,
       author = {{Alcock}, C. and {Paczynski}, B.},
        title = "{An evolution free test for non-zero cosmological constant}",
      journal = {\nat},
         year = 1979,
        month = oct,
       volume = {281},
        pages = {358},
          doi = {10.1038/281358a0},
       adsurl = {https://scixplorer.org/abs/1979Natur.281..358A}
}
\end{document}